\documentclass[a4paper,11pt]{article}
\usepackage{jheppub}
\usepackage{amsmath}
\usepackage{amssymb}

\title{\boldmath Krylov Complexity of Wilson Loops: From Scalar Fields to Yang-Mills Theory}

\author{Tomer Hadad}
\affiliation{Racah Institute of Physics, The Hebrew University, Jerusalem 9190401, Israel}

\emailAdd{tomer.hadad1@mail.huji.ac.il}

\abstract{Krylov complexity is a leading probe of operator growth and quantum chaos. To learn what it reveals
about gauge theories, we compute it at finite temperature for Wilson loops and their scalar and Maxwell counterparts. This
is, to our knowledge, the first direct computation of Krylov complexity in Yang-Mills field theory and
its first study for Wilson loops, extended for a small loop to next-to-leading order, $g^{6}$. We find clear imprints of both the operator and the theory, while in every case the growth
rate tends to the universal value $2\pi/\beta$. Larger loops begin their exponential growth later, and
an oscillation of the Lanczos coefficients reveals their size. In the weakly coupled scalar theory the
even-odd splitting of the coefficients equals the thermal mass, which holds the growth rate below
$2\pi/\beta$ for a long time. The free Maxwell loop, a magnetic flux, also approaches $2\pi/\beta$ from
below, so slower growth need not signal weaker chaos. At leading order, a Yang-Mills loop always has
at least twice the complexity of this flux, and gluon interactions make small loops begin their growth
earlier. Finally, we propose an infinite-volume diagnostic of deconfinement: for local single-trace
operators at large $N$, the even-odd splitting should tend to the mass of the lightest glueball they
create in the confined phase, and to zero in the plasma.}

\begin{document}

\maketitle

\section{Introduction}
\label{sec:intro}

Chaos is the generic behaviour of interacting many-body systems. In quantum systems it underlies
thermalisation, the loss of memory of initial conditions and the scrambling of quantum information.
Classically it is defined by the exponential divergence of nearby trajectories, at a rate set by the
Lyapunov exponent; quantum mechanics has no trajectories, and the search for a characterisation of
quantum chaos has a long history. The earliest and most robust signatures are spectral: the energy
levels of chaotic systems repel one another and follow the statistics of random matrices
\cite{Bohigas:1983er}, and their eigenstates look thermal, as the eigenstate thermalisation
hypothesis formalises \cite{Deutsch:1991,Srednicki:1994,DAlessio:2016}. Over the past two decades
black holes and holography have given the subject a new centre. Black holes are conjectured to be the fastest scramblers
in nature \cite{Hayden:2007cs,Sekino:2008he}, and scrambling is captured by out-of-time-order
correlators \cite{Larkin:1969,Kitaev:2014,Shenker:2013pqa,Roberts:2014isa}, whose exponential growth
defines a quantum Lyapunov exponent $\lambda_{L}$. In a thermal state this exponent obeys the bound
$\lambda_{L}\le2\pi/\beta$ of Maldacena, Shenker and Stanford \cite{MSS2015}, which is saturated by
theories with Einstein gravity duals and by the Sachdev-Ye-Kitaev model at strong coupling
\cite{Sachdev:1992fk,Kitaev:2015,Maldacena:2016hyu}, while the spectral form factor ties black holes to
the universality of random matrices \cite{Cotler:2016fpe}. Chaos has thus become a meeting point of
quantum gravity, quantum field theory and quantum many-body physics.

No single diagnostic captures all of this. Out-of-time-order correlators can grow exponentially in
systems that are not chaotic, when the dynamics passes near an unstable saddle
\cite{Xu:2019lhc,Hashimoto:2020xfr}, and in weakly coupled field theories their exponent lies far
below the bound, set by collisions between quasiparticles \cite{Stanford:2016}. This has motivated
measures of how a simple operator grows into a complicated one under time evolution, from the size of
an operator \cite{Roberts:2018mnp,Qi:2018bje} to its computational complexity, which in holography is
tied to the growth of the black-hole interior \cite{Susskind:2014rva,Stanford:2014jda,Brown:2015bva}.

\paragraph{Krylov complexity.}
Krylov complexity is a measure of operator growth of this kind that requires only a two-point
function. Repeated commutators with the Hamiltonian generate a sequence of operators, which the
Lanczos algorithm \cite{Lanczos:1950} turns into an orthonormal basis, the Krylov basis. In it the evolving operator
performs a quantum walk on a half-line, with hopping amplitudes given by the Lanczos coefficients
$b_{n}$, and Krylov complexity is its mean position. The construction goes back to the recursion
method of many-body physics \cite{Mori:1965,Viswanath:1994}. Its use as a probe of chaos was proposed
by Parker, Cao, Avdoshkin, Scaffidi and Altman \cite{Parker2019}, whose universal operator growth
hypothesis states that in chaotic systems the Lanczos coefficients grow as fast as is allowed,
linearly in $n$, $b_{n}\simeq\alpha n$; Krylov complexity then grows exponentially with the exponent
$\lambda_{K}=2\alpha$, which bounds the Lyapunov exponent at infinite temperature and is conjectured
to bound it at finite temperature.

A rapid series of developments followed. The
evolution of complexity beyond scrambling and its saturation were described in
\cite{Barbon2019,Rabinovici2020}; integrable systems were found to suppress complexity through
localisation on the Krylov chain \cite{Rabinovici:2021qqt,Rabinovici:2022beu}, and chaos was
characterised as delocalisation in Krylov space \cite{Dymarsky2019}. At finite temperature the
analyticity of the thermal correlator limits the slope to $\alpha\le\pi/\beta$, so that the bound on
$\lambda_{K}$ coincides with that of Maldacena, Shenker and Stanford \cite{Avdoshkin2019}. The geometry
of Krylov complexity \cite{Caputa2021}, its extension to the spread of states
\cite{Balasubramanian:2022tpr}, its relation to orthogonal polynomials \cite{Muck:2022xfc} and to
Nielsen complexity \cite{Craps:2023ivc}, and the universal features of chaotic dynamics in Krylov
space \cite{Erdmenger:2023wjg,Hashimoto:2023swv} have since been developed, and holography has given
Krylov complexity a geometric meaning in low-dimensional gravity
\cite{Jian:2020qpp,Rabinovici:2023yex,Heller:2024ldz}: in double-scaled SYK it equals the length of
the wormhole \cite{Ambrosini:2024sre}. At the same time, exponential growth of Krylov complexity was
found in systems that are not chaotic \cite{Bhattacharjee:2022vlt}, which sharpened the question of
what exactly it measures. Reviews of the subject are \cite{Nandy:2024htc,Rabinovici:2025kc}, and of
complexity more broadly \cite{Baiguera:2025dkc}.

\paragraph{Krylov complexity in field theory.}
In quantum field theory the question of what it measures has an instructive answer. In large-$N$ gauge theories operator
growth is fixed at leading order by two-point functions alone, and comes with an emergent Poincar\'e
symmetry \cite{Magan:2020}. Dymarsky and Smolkin showed that in a
conformal field theory at finite temperature the Lanczos coefficients grow linearly with the maximal
slope, so that $\lambda_{K}=2\pi/\beta$ for free and interacting theories alike
\cite{Dymarsky:2021bjq}: the growth is fixed by the singularity of the thermal correlator at the edge
of its strip of analyticity rather than by the dynamics. Avdoshkin, Dymarsky and Smolkin traced this
to the behaviour of the spectral density at high frequency, and found that a mass splits the
coefficients into two branches and appears to slow the growth of complexity
\cite{Avdoshkin:2022xuw}; the same splitting arises from the thermal mass of an interaction, and
bounding the spectrum makes the coefficients saturate, which confirms the role of the ultraviolet
\cite{Camargo:2022rnt}.

A substantial literature has since mapped Krylov
complexity across field theories: operator growth in two-dimensional conformal field theories
\cite{Caputa:2021ori,Khetrapal:2022dzy,Kundu:2023hbk}, including deformed \cite{Chattopadhyay:2024pdj}
and $W_{3}$ \cite{Jatkar:2025} theories, in which the bound on operator growth can be violated; free
and interacting scalar fields \cite{Adhikari:2022oxr,He:2024} and the temperature dependence of their
chains \cite{Angelinos:2025}; Lifshitz-type scalar and Dirac theories \cite{Vasli:2023syq,Imani:2025};
non-relativistic Schr\"odinger fields \cite{He:2024hkw,He:2025}; and cosmological perturbations
\cite{Adhikari:2022whf,Li:2026}. Holographic computations have reached confining and quiver gauge
theories \cite{Fatemiabhari:2025,Fatemiabhari:2025b}, and spread complexity has been used to probe weak
chaos in $\mathcal{N}=4$ super Yang-Mills theory \cite{Caputa:2026}. Krylov complexity has also been
proposed as a probe of confinement: as an order parameter for the deconfinement transition at large
$N$, for theories on a compact space \cite{Anegawa:2024}; through the oscillations it shows in
confining holographic backgrounds \cite{Fatemiabhari:2026,Chatzis:2026,Nongmaithem:2026}; and in Ising
chains, where the confinement of the excitations into mesons makes the spread complexity after a quench
grow far more slowly and oscillate at the meson masses \cite{Jiang:2025}, and the Lanczos coefficients of
an operator stagger at low temperature \cite{Jiang:2026}. The emerging picture is that in a
thermal field theory the information about operators and theories lies in the structure of the chain
beneath its linear growth, whose slope is universal. It is therefore important to understand what,
beyond the exponent, Krylov complexity and the Lanczos coefficients can tell us about an operator and
its theory.

\paragraph{Nonlocal operators and Wilson loops.}
Krylov complexity is a property of an operator as well as of the theory: the chain is built from the
autocorrelation function of the operator, so different operators of the same theory have different
chains, and which features of a chain reflect the dynamics and which the operator can only be decided
by varying the operator. In field theory, however, Krylov complexity has been computed almost
exclusively for local operators, in scalar theories mostly for the field itself. Nonlocal operators have
appeared as operators smeared over a region of space in holographic conformal field theories
\cite{AguilarGutierrez:2025,Bhattacharyya:2026}, and, through the holographic proposal that relates the
growth of complexity to the momentum of a falling probe, as a string stretched along a boundary direction,
the holographic version of a line operator \cite{Nastase:2026}; nonlocal interactions have been studied in
spin chains \cite{Bhattacharya:2023}. The Krylov chain of an operator on a line or a closed loop has not
been computed from its correlator, and Wilson loops have not been studied, although Krylov
complexity for a plaquette Wilson loop, and for integrals of local operators over a finite region, was
suggested as a direction in \cite{Anegawa:2024}. The most important nonlocal operators are those of
gauge theories. There the
gauge field is not gauge invariant, and the basic gauge-invariant observables built from it are
nonlocal: the Wilson loop \cite{Wilson1974}, the Polyakov loop, whose expectation value is the order
parameter of deconfinement \cite{Polyakov:1978vu,Susskind:1979up}, and the 't~Hooft loop
\cite{tHooft:1977hy}. The local gauge-invariant operators, such as $\mathrm{tr}\,F^{2}$, are composite,
and the Wilson loop contains them: when it is small it reduces to a local operator built from two field
strengths. At high temperature spatial Wilson loops probe the non-perturbative magnetic sector of the
plasma \cite{Linde:1980ts,Bali:1993tz,Laine:2016hma}, and at strong coupling they are computed by
strings in the dual geometry \cite{Maldacena:1998im,Rey:1998ik,Brandhuber:1998bs}. Nonlocal operators
are also a natural probe of what Krylov complexity measures: an extended operator weighs the
wavelengths of a theory differently from a local one, which separates the properties of the operator
from those of the dynamics.

Yang-Mills theory, the home of the Wilson loop, has a history of chaos of its own. Classical
Yang-Mills mechanics is chaotic \cite{Matinyan:1981dj,Savvidy:1984}, the classical gauge field on a
lattice has a positive Lyapunov exponent of order $g^{2}T$ \cite{Muller:1992iw,Biro:1993qc,Kunihiro:2010tg},
and Yang-Mills matrix models are chaotic as well \cite{Gur-Ari:2015rcq}. Quantum signatures,
eigenstate thermalisation and random-matrix statistics, have been found in lattice gauge theories
\cite{Ebner:2023ixq,Muller:2024,Vaia:2026}, and the out-of-time-order correlator of a spatial Wilson
loop has been computed at weak coupling \cite{Skuratovsky:2026}. Krylov complexity, by contrast, has
reached Yang-Mills theory only indirectly: through the holographic and spin-chain studies cited above,
and through the reduction of the theory to quantum mechanics, in which the Lanczos coefficients of
nonlinearly coupled oscillators grow linearly before they saturate \cite{Guo:2022}.

\paragraph{This paper.}
In this paper we study Krylov complexity of spatial Wilson loops at finite temperature, and follow them from
scalar fields to Yang-Mills theory in three theories that add one ingredient at a time: a scalar
field integrated round a square contour, free and with a quartic self-interaction, which shows what
nonlocality and a mean-field interaction do; the magnetic flux through the same contour in free
Maxwell theory, the abelian Wilson loop at leading order in its charge, which replaces the scalar by a
gauge field; and the Wilson loop of $SU(N)$ Yang-Mills theory, which adds interacting gauge fields and
a non-abelian operator. In each case the local operator to which the loop reduces when it is small
serves as the reference that isolates the effect of nonlocality. For the Yang-Mills loop we compute
the correlator of a small loop through order $g^{6}$ and that of a loop of finite size at leading
order. The small loop is computed in Feynman gauge, and in a general covariant gauge we check that the
dependence of the individual diagrams on the gauge parameter is consistent with the gauge independence
of their sum. To our knowledge this is the first direct computation of Krylov complexity in
Yang-Mills field theory, perturbative and at finite temperature.

\paragraph{Results.}
Our central result is that Krylov complexity and the Lanczos coefficients carry a clear imprint of
both the operator and the theory, so that the dimension of an operator, its size and the interactions
of the theory can be read off from them, some exactly and others through their effect on the growth of
complexity. The dimension sets the intercept of the Lanczos coefficients, which for a local operator of
dimension $\Delta$ is $\Delta-\tfrac{1}{2}$. For the Wilson loop the deep chain also registers the
anomalous dimension, and its calculation shows that even an infinitesimal loop remembers its plane: it
is a fixed mixture of the trace anomaly, the traceless energy-momentum tensor and an operator with the
symmetries of the Weyl tensor, which flips the helicity of a gluon. The short-distance logarithm of its
correlator has the coefficient $-1/6$, in units in which the scalar~$F^{2}$ has $11/3$.
The size of an operator leaves three imprints. It erases the intercept of the local operator from the
deep chain; it produces an oscillation of the coefficients whose period, $\pi/\mathrm{gd}(\pi L/\beta)$
with $\mathrm{gd}$ the Gudermannian function, depends only on the size in units of the thermal wavelength, so that the size can be read off from the
period; and it delays the onset of the exponential growth of complexity, by an amount set by the same
ratio.

Interactions leave imprints that depend on how they act. A mean field, such as the thermal mass
of $\phi^{4}$ theory, opens a gap in the spectral density, which the coefficients record exactly, the
splitting of their two branches deep in the chain being equal to the mass; in the complexity it holds the growth rate on
a plateau below $2\pi/\beta$, followed by a slow return whose law we derive in a continuum description
of the chain, and which had appeared as a reduced exponent in numerical studies at finite times
\cite{Avdoshkin:2022xuw,Camargo:2022rnt}. Interactions between
the quanta that the operator creates act on the onset instead: in Yang-Mills theory, where the thermal
mass cancels in the correlator of the Wilson loop at the order we compute, they raise the first Lanczos
coefficient, by three per cent per unit of $g^{2}N$, so that the operator grows faster and its
exponential growth begins earlier.

Already at leading order the non-abelian loop differs from the
magnetic flux, its abelian counterpart: it is made of two gluons, its correlator is the square of that of
the flux, and its complexity is therefore at least twice that of the flux at every time
\cite{Murugan:2026}, so that its
exponential growth begins earlier, by at least $\beta\ln2/2\pi$.

These imprints follow from general rules for thermal correlators, which we derive in
Section~\ref{sec:general} under hypotheses stated there. The late-time form of the complexity shows that the onset is fixed by the
first few Lanczos coefficients, in every case we study essentially by the first; since the square of that
coefficient is the curvature of the Euclidean correlator at the midpoint of the thermal circle, the onset is a
Euclidean quantity, open to non-perturbative methods such as lattice simulations. The approach to
$2\pi/\beta$ is fixed by the spectral density at low frequency, and the chain tells apart the ways in
which that density can be suppressed: a gap gives a persistent alternation, whose splitting equals the
gap \cite{Angelinos:2025}, and a slow approach from below, as $t^{-2/3}$ in a continuum description of the chain if the
weight of its growing modes decays exponentially, while a quadratic zero gives an alternation that
decays as $1/\ln n$ and an approach as $t^{-2}$. The free Maxwell loop realises the second, because the flux
is the circulation of the gauge potential round the loop, and a potential of long wavelength, nearly
uniform across the loop, has almost none; for the local magnetic field we solve the chain exactly. The exponent itself stays at $2\pi/\beta$ in every case we study, a mass gap included, which extends
the universality found for conformal theories \cite{Dymarsky:2021bjq} to nonlocal operators,
gauge-invariant operators and interacting theories.

\paragraph{Deconfinement.}
These results give Krylov complexity a concrete role in field theory: the operator and the dynamics
are recorded in the coefficients, in the onset and in the approach, while the exponent reflects the
spreading of an operator over frequencies. Deconfinement suggests what this role can be, and we
propose the persistent even-odd alternation of the Lanczos coefficients of a local single-trace
operator at large $N$ as an infinite-volume diagnostic of deconfinement (Section~\ref{sec:sun-deconf}).
The confined side is motivated
by the leading large-$N$ description of the confined phase by glueballs: an operator that creates or
annihilates a glueball but scatters one only at order $1/N$ has a spectral density with a gap at the
mass of the lightest glueball it creates, so that by the general rules its coefficients alternate without
end, their two branches separated by that mass, about $1.7\,\pi T$ near the deconfinement temperature
$T_{c}$.
Our Wilson loops supply the
comparison at high temperature: in the plasma a loop can absorb one gluon and emit another of nearly the
same energy, so that its density does not vanish at zero frequency, whether or not the gluons acquire a
mass, and the alternation dies out. The
exponent, by contrast, is $2\pi/\beta$ in both phases, and in a solvable model of the gapped chain the
growth rate of the complexity near $T_{c}$ changes by less than ten per cent, without oscillation. In
infinite volume deconfinement would therefore be registered by the Lanczos coefficients rather than by
the growth of complexity, which marks it on a compact space through the discreteness of the spectrum
\cite{Anegawa:2024}. The chain of the confined phase itself, and that of the plasma close to $T_{c}$,
remain to be computed.

\paragraph{Outline.}
The paper is organised as follows. Section~\ref{sec:general} defines the Krylov chain of a thermal
correlator and derives the four general results used throughout, with the details in
Appendix~\ref{app:chains}. Section~\ref{sec:scalar} treats the scalar loop, free and with the thermal
mass of the quartic interaction, and Section~\ref{sec:maxwell} the Maxwell loop, including the exact
chain of the local magnetic field. Section~\ref{sec:sun} turns to the Wilson loop of $SU(N)$
Yang-Mills theory: its leading
order, the correction of order $g^{6}$ with the self-energy as the worked example, the thermal
correction and its cancellations, the Lanczos coefficients and Krylov complexity, the loop of
finite size at leading order, and the diagnostic of deconfinement. The other diagrams and the check of gauge independence are in
Appendix~\ref{app:sun-diagrams}, and the numerical methods in Appendix~\ref{app:sun-numerics}.
Section~\ref{sec:summary}, which can be read on its own, summarises the results and discusses their implications for chaos and for
deconfinement, and the directions they open.

\section{The Krylov chain of a thermal correlator}
\label{sec:general}

This section fixes the definitions and derives four general results, which apply to any thermal
correlator with the properties stated below and organise the rest of the paper: the rule that ties the
intercept of the Lanczos coefficients to the spectral density; the late-time form of Krylov complexity; the
effect of an alternation of the coefficients; and their response to a ripple in the density, which is how the
size of an operator enters. Their derivations are given in Appendix~\ref{app:chains}.

\subsection{Definitions and the late-time form}
\label{sec:krylov-def}
\label{sec:norm}
\label{sec:general-late}

Krylov complexity refers to an inner product on the space of operators. In a thermal state
$\rho=e^{-\beta H}/Z$ we use the one in which the density matrix is split evenly between the two
operators \cite{Parker2019},
\begin{equation}
  (A|B)=\mathrm{Tr}\bigl(\rho^{1/2}A^{\dagger}\rho^{1/2}B\bigr).
  \label{eq:inner}
\end{equation}
The Liouvillian $\mathcal{L}=[H,\,\cdot\,]$ is Hermitian in this product, and the autocorrelation
function of an operator $O$ is the Euclidean correlator
$\mathcal{C}(\tau)=\langle O^{\dagger}(\tau)O(0)\rangle_{\beta}$ continued from the midpoint of the
thermal circle,
\begin{equation}
  C(t)=\frac{(O|O(t))}{(O|O)}=\frac{\mathcal{C}(\beta/2+it)}{\mathcal{C}(\beta/2)}
  =\frac{\int d\omega\,f(\omega)\,e^{i\omega t}}{\int d\omega\,f(\omega)},
  \label{eq:Cnorm}
\end{equation}
with $f\ge0$ the spectral density, which for all operators of this paper is even in $\omega$. It is
the density of the correlator at the midpoint, related to the commutator spectral function $\rho_{O}$,
which is odd, by $f(\omega)\propto\rho_{O}(\omega)/\sinh(\beta\omega/2)$. The
Lanczos algorithm \cite{Lanczos:1950} orthonormalises $O,\mathcal{L}O,\mathcal{L}^{2}O,\dots$ in the product
\eqref{eq:inner}. The resulting basis $|O_{n})$ obeys
\begin{equation}
  \mathcal{L}|O_{n})=b_{n+1}|O_{n+1})+b_{n}|O_{n-1}),\qquad b_{0}=0,
  \label{eq:lanczos}
\end{equation}
with positive Lanczos coefficients $b_{n}$ and no diagonal term, because $f$ is even. The
coefficients are functions of the moments of the density, which are the Taylor coefficients of the
Euclidean correlator at the midpoint,
\begin{equation}
  \mu_{2k}=\frac{\int d\omega\,\omega^{2k}f(\omega)}{\int d\omega\,f(\omega)}
  =\frac{d^{2k}}{d\tau^{2k}}\,\frac{\mathcal{C}(\beta/2+\tau)}{\mathcal{C}(\beta/2)}\bigg|_{\tau=0},
  \label{eq:moments}
\end{equation}
through the recursion method: $b_{1}^{2}=\mu_{2}$, $b_{2}^{2}=\mu_{4}/\mu_{2}-\mu_{2}$, and so on. They
are equally the recurrence coefficients of the polynomials orthogonal with respect to $f$
\cite{Chihara}, which is how we compute long chains. The map from the moments to the coefficients is
exponentially ill-conditioned, so we either carry the moments through the modified Chebyshev algorithm
at a working precision of several hundred digits, or discretise $f$ and apply the Stieltjes procedure
\cite{Gautschi:2004}; where both routes are available they agree to machine precision
(Sections~\ref{sec:scalar}-\ref{sec:sun} and Appendix~\ref{app:sun-numerics}). Only the normalised
correlator enters, so a constant factor in $\mathcal{C}$ is immaterial. An additive constant is not:
it is a point mass at $\omega=0$, which changes the chain. An operator with a thermal expectation
value, such as the Wilson loop, contributes $|\langle O\rangle_{\beta}|^{2}$ in this way, and
throughout we use the connected correlator, which has no such term. Writing
$O(t)=\sum_{n}i^{n}\varphi_{n}(t)\,|O_{n})$, the amplitudes obey
\begin{equation}
  \partial_{t}\varphi_{n}=b_{n}\varphi_{n-1}-b_{n+1}\varphi_{n+1},\qquad\varphi_{n}(0)=\delta_{n0},
  \label{eq:chain}
\end{equation}
which describes a particle hopping on a half-line, the Krylov chain; $\varphi_{0}(t)=C(t)$ and
$\sum_{n}\varphi_{n}^{2}=1$. Krylov complexity is the mean position on the chain
\cite{Parker2019,Barbon2019,Rabinovici2020},
\begin{equation}
  K(t)=\sum_{n}n\,\varphi_{n}(t)^{2}.
  \label{eq:Kdef}
\end{equation}
When the coefficients grow linearly, $b_{n}\simeq\alpha n$, complexity grows exponentially, with
exponent $\lambda_{K}=2\alpha$ \cite{Parker2019}. A thermal correlator is analytic in the strip
$|\mathrm{Im}\,t|<\beta/2$, which gives $\alpha\le\pi/\beta$, and hence a bound on $\lambda_{K}$ that
coincides with the bound on chaos \cite{MSS2015,Parker2019,Avdoshkin2019,Dymarsky2019}. In a field
theory the correlator is singular at $t=\pm i\beta/2$ and the bound is saturated whatever the
dynamics \cite{Dymarsky:2021bjq,Avdoshkin:2022xuw}. In a free theory this growth involves no growth
in the number of quanta: the Liouvillian maps an operator linear in the field to another such
operator, and the complexity grows because the operator spreads over a continuum of frequencies,
whose thermal weighting fixes the exponent. Throughout the paper
\begin{equation*}
  \alpha=\frac{\pi}{\beta}.
\end{equation*}
What distinguishes one operator from another, and one theory from another, is therefore carried by
the structure of the chain beneath the linear growth, and the results of this section show how to
read it. The reference case is the
chain with $SL(2,\mathbb{R})$ symmetry \cite{Parker2019,Caputa2021,Dymarsky:2021bjq},
\begin{equation}
\begin{gathered}
  b_{n}=\alpha\sqrt{n(n+2h-1)},\qquad C(t)=\mathrm{sech}^{2h}\alpha t,\\
  f(\omega)\propto\Bigl|\Gamma\Bigl(h+\frac{i\omega}{2\alpha}\Bigr)\Bigr|^{2},\qquad
  K(t)=2h\sinh^{2}\alpha t,
\end{gathered}
  \label{eq:sl2r}
\end{equation}
with $\varphi_{n}=[\Gamma(2h+n)/n!\,\Gamma(2h)]^{1/2}\tanh^{n}\alpha t\;\mathrm{sech}^{2h}\alpha t$; its
polynomials are those of Meixner and Pollaczek \cite{KLS}. The local free scalar field in four
dimensions is the case $h=1$.

The exponential decay of the density at large frequency fixes the slope of the coefficients, and
the power that multiplies it fixes their intercept. If
$f(\omega)\sim|\omega|^{a}e^{-\beta|\omega|/2}$ at large $|\omega|$, and $f$ is otherwise smooth and
positive, then
\begin{equation}
  \beta b_{n}\to\pi\Bigl(n+\frac{a}{2}\Bigr),
  \label{eq:tail}
\end{equation}
that is, the chain approaches \eqref{eq:sl2r} with $h=(a+1)/2$. Equivalently the intercept is fixed
by the singularity of the correlator at the edge of the strip, $C(t)\sim(t-i\beta/2)^{-(a+1)}$, and
so by its short-distance behaviour in Euclidean time. This singularity is what makes the slope
universal: operators at a point, on a line or on a loop have it, whereas smearing an operator with a
smooth profile can remove it, as it does for a free field, and the density then decays faster. A gap
or an echo in $f$ adds an alternation or an oscillation to the coefficients
(Section~\ref{sec:general-alt}), and \eqref{eq:tail} then describes their smooth part. For a local
operator of dimension $\Delta$ the
Euclidean correlator is singular as $\tau^{-2\Delta}$ at short distance, so that $a=2\Delta-1$ and the
intercept is $\Delta-\tfrac{1}{2}$: $\tfrac{1}{2}$ for the scalar field, $\tfrac{3}{2}$ for the
magnetic field and $\tfrac{7}{2}$ for $F^{a}_{xy}F^{a}_{xy}$. The coefficients thus measure the
dimension of the operator, up to logarithms when it is anomalous (Section~\ref{sec:sun}). We use \eqref{eq:tail} repeatedly, and write
$\gamma=a/2$ for the intercept in units of $\alpha$.

The growth of complexity is controlled by an exact identity, obtained by differentiating
\eqref{eq:Kdef} twice with \eqref{eq:chain},
\begin{equation}
  \frac{d^{2}K}{dt^{2}}=2\sum_{n}\bigl(b_{n+1}^{2}-b_{n}^{2}\bigr)\,\varphi_{n}^{2}.
  \label{eq:Kddot}
\end{equation}
At $t=0$ it gives $K\simeq b_{1}^{2}t^{2}$. For a smooth chain, $b_{n}=\alpha(n+\gamma)+c/n+r_{n}$ with
$r_{n}=O(n^{-2})$ and no alternating part, the difference of squares is $\alpha^{2}(2n+2\gamma+1)$ up to
terms that vanish as $n\to\infty$, of order $1/n$ in general and of order $n^{-2}$ if also
$r_{n+1}-r_{n}=O(n^{-3})$. They do not matter once the particle has left every finite set of sites, and
\eqref{eq:Kddot} becomes
$\ddot{K}=4\alpha^{2}(K+\gamma+\tfrac{1}{2})+o(1)$. Hence
\begin{equation}
  K(t)=A\,e^{2\alpha t}-\Bigl(\gamma+\frac{1}{2}\Bigr)+o(1),\qquad t\to\infty.
  \label{eq:Klate}
\end{equation}
The exponent and the constant are fixed by the slope and the intercept. The amplitude $A$, or
equivalently the offset $t_{0}=-\ln A/2\alpha$ in $K\simeq e^{2\alpha(t-t_{0})}$, depends on the whole
chain; for \eqref{eq:sl2r} it is $h/2$. With the exponent fixed, the offset says when the
exponential growth sets in rather than how fast it proceeds, much as the scrambling time does for
out-of-time-order correlators. The response of $\ln A$ to a small change of the coefficients is
linear,
\begin{equation}
  \delta\ln A=\sum_{n\ge1}W_{n}\,\delta b_{n},\qquad W_{n}\to\frac{1}{\alpha n^{2}}\quad(n\to\infty),
  \label{eq:kernel}
\end{equation}
with a kernel that we obtain in closed form for the reference chain, for instance
$b_{n}W_{n}=8n(n+1)/(2n-1)(2n+1)(2n+3)$ for $h=1$, and numerically otherwise
(Appendix~\ref{app:chains-late}). The kernel decays, so for changes that leave the slope unchanged
the amplitude is governed by the beginning of the chain. Two consequences will be used. For two chains with the same slope, with amplitudes
$A$, $A_{0}$ and intercepts $\gamma$, $\gamma_{0}$, \eqref{eq:Klate} gives
\begin{equation}
  K=(1+\delta_{A})\,K^{(0)}+\delta_{0}+o(1),\qquad
  \delta_{A}=\frac{A}{A_{0}}-1,\qquad
  \delta_{0}=\delta_{A}\Bigl(\gamma_{0}+\frac{1}{2}\Bigr)-(\gamma-\gamma_{0}),
  \label{eq:Kab}
\end{equation}
so that the relative change of complexity tends to the constant $\delta_{A}$ and the growth rates
of the two chains differ only by a term of order $\delta_{0}/K^{(0)}$, which decays exponentially.
And at early times the relative change is $2\,\delta b_{1}/b_{1}$, while at late times it is
$\delta_{A}=\sum_{n}W_{n}\delta b_{n}$.

\subsection{Alternating coefficients and ripples}
\label{sec:general-alt}
\label{sec:general-ripple}

The statement $\lambda_{K}=2\alpha$ for $b_{n}\simeq\alpha n$ presupposes that the coefficients are
smooth in $n$. In several cases of interest they are not: the coefficients of odd and even index
approach the straight line from different sides,
\begin{equation}
  b_{n}=\alpha\,(n+\gamma)+(-1)^{n+1}\alpha\,s_{n},
  \label{eq:altchain}
\end{equation}
with an alternation $s_{n}$ that varies slowly with $n$. Two sources of alternation occur in this
paper. A gap in the density, $f=0$ for $|\omega|<m$, gives an alternation that persists, with
\begin{equation}
  s_{n}\to s=\frac{\beta m}{2\pi},\qquad\text{that is}\qquad b_{2k+1}-b_{2k}-\alpha\to m,
  \label{eq:sgap}
\end{equation}
so that the difference between the two branches of the coefficients is the gap. For a density on a
pair of bounded intervals this is a classical property of orthogonal polynomials \cite{Chihara}; for
thermal correlators, whose density is unbounded, it was observed in
\cite{Avdoshkin:2022xuw,Camargo:2022rnt} and stated in this form in \cite{Angelinos:2025}, and it
holds exactly for the solvable family \eqref{eq:gapchainh} below and to high accuracy for the massive
scalar of Section~\ref{sec:scalar}. A zero of the density at the origin, $f\propto|\omega|^{2q}$, gives an
alternation that decays logarithmically,
\begin{equation}
  s_{n}\simeq\frac{q}{\ln n+\mathrm{const}}.
  \label{eq:szero}
\end{equation}
We derive this for $q=1$ in Section~\ref{sec:maxwell-lanczos} and find it numerically for $q=1/2$.

For free massive fields it was found that with a persistent alternation $\ln K$ grows with a slope
below $2\alpha$ \cite{Avdoshkin:2022xuw,Camargo:2022rnt}, which has been read as a reduction of the
exponent $\lambda_{K}$ by the mass \cite{Avdoshkin:2022xuw}, while \cite{Camargo:2022rnt} noted that the
rate at $t\to\infty$ might still be $2\alpha$. We show, in a continuum description of the chain, that the exponent is not reduced, and derive what
the alternation does instead: it delays the approach to the exponent, and for a gap the approach is so
slow that over any range of times accessible numerically the slope appears to have settled at a lower
value.

The argument uses the continuum description of the chain \cite{Dymarsky:2021bjq,Avdoshkin:2022xuw}.
At large $n$ the amplitudes on the even and on the odd sites are two smooth functions. With
$y=\ln(n+\gamma+\tfrac{1}{2})$ and $u=e^{y/2}\varphi_{n}$ on even sites, $v=e^{y/2}\varphi_{n}$ on odd
sites, \eqref{eq:chain} becomes, up to terms of relative order $e^{-2y}$,
\begin{equation}
  \partial_{t}u=-2\alpha\,(\partial_{y}+s)\,v,\qquad\partial_{t}v=-2\alpha\,(\partial_{y}-s)\,u,
  \qquad K+\gamma+\frac{1}{2}=\int dy\,e^{y}\,\frac{u^{2}+v^{2}}{2}.
  \label{eq:dirac}
\end{equation}
This is a Dirac equation in $1+1$ dimensions in the variable $y$, with velocity $2\alpha$ and a mass
$2\alpha s(y)$ given by the alternation. Without alternation, $u=v=F(y-2\alpha t)$: the wave packet
moves rigidly in $\ln n$ and $K\propto e^{2\alpha t}$. The mass couples the right-moving to the
left-moving component, but the complexity is the average of $e^{y}$ and is dominated by the front of
the packet, which is made of short wavelengths and is the least affected by the mass.

For a constant alternation this can be made precise. Solutions of \eqref{eq:dirac} in which
$e^{y/2}(u,v)$ has wavenumber $k$ grow as $e^{\Omega(k)t}$, with
\begin{equation}
  \Omega(k)=\alpha\sqrt{(1-2ik)^{2}-4s^{2}},\qquad
  \mathrm{Re}\,\Omega(k)=\alpha\Bigl[1-\frac{2s^{2}}{1+4k^{2}}+O(s^{4})\Bigr]<\alpha,
  \label{eq:Omega}
\end{equation}
and once the decaying modes have died out complexity is, in this continuum description, a sum over
the growing ones,
\begin{equation}
  K(t)+\gamma+\frac{1}{2}\simeq\int dk\,S(k)\,e^{2\,\mathrm{Re}\,\Omega(k)\,t},\qquad
  S(k)\sim|k|^{2h}e^{-\pi|k|}\quad(|k|\to\infty),
  \label{eq:Kgap}
\end{equation}
with a positive weight $S(k)$ of the growing mode of wavenumber $k$, distinct from the density $f$ and
determined by the beginning of the chain; $h=\gamma+\tfrac{1}{2}$.
Without alternation the weight is known exactly, $S(k)\propto|\Gamma(h+\tfrac{1}{2}+ik)|^{2}$, which has
the form of the density of the chain with $k$ in place of $\omega/2\alpha$ and $h$ raised by a half
(Appendix~\ref{app:chains-alt}); its decay rate $\pi$ is that of the factor $e^{-\beta|\omega|/2}$. A gap
leaves this factor unchanged, and we assume that $S(k)$ keeps the same decay with alternation; the
weight measured from the exact evolution of the chain below bears this out as far as it can be
resolved. Every component grows more slowly than $e^{2\alpha t}$, but
the rate approaches $2\alpha$ as $k\to\infty$, and at late times the integral is dominated by ever
larger $k$. Two regimes follow. For $\alpha t\ll1/s^{2}$ all components contribute and the local
growth rate $\lambda(t)=d\ln K/dt$ is
\begin{equation}
  \frac{\lambda(t)}{2\alpha}\simeq1-2s^{2}\,\Bigl\langle\frac{1}{1+4k^{2}}\Bigr\rangle,
  \label{eq:plateau}
\end{equation}
where the average is taken with the weight $S(k)\propto|\Gamma(h+\tfrac{1}{2}+ik)|^{2}$ of the
chain without alternation; it equals $\tfrac{1}{2}$ for $h=1$ and $\tfrac{\pi}{2}-1$ for
$h=\tfrac{1}{2}$. The rate appears constant and reduced, by $(\beta m/2\pi)^{2}$ for the local
massive field. For $\alpha t\gg1/s^{2}$ the integral is dominated by a saddle at
$k\simeq(2s^{2}\alpha t/\pi)^{1/3}$, and
\begin{equation}
  \ln K=2\alpha t-\frac{3}{2}\bigl(2\pi^{2}s^{2}\alpha t\bigr)^{1/3}+O(\ln t),\qquad
  \frac{\lambda(t)}{2\alpha}=1-\frac{(2\pi^{2}s^{2})^{1/3}}{4\,(\alpha t)^{2/3}}+\dots.
  \label{eq:stretched}
\end{equation}
In this description the exponent is exactly $\lambda_{K}=2\alpha$. A persistent alternation suppresses the complexity by
a stretched exponential and makes the growth rate approach its limit from below as $t^{-2/3}$. For a
gap $m$ the suppression factor is $\exp[-\tfrac{3}{2}(\pi\beta m^{2}t/2)^{1/3}]$.
The power $t^{-2/3}$ rests on the exponential decay of $S(k)$: a decay as $e^{-c|k|^{\nu}}$ would give
$t^{-2/(\nu+2)}$, and a different rate $c$ only a different coefficient. And since $Ke^{-2\alpha t}$ tends
to zero, the offset $t_{0}$ of \eqref{eq:Klate} does not exist under a persistent alternation: the
effective offset $t-\ln K/2\alpha$ grows, as $2s^{2}\langle(1+4k^{2})^{-1}\rangle\,t$ on the plateau and
as $t^{1/3}$ beyond, so that an offset can be quoted only at a stated time.

\begin{figure}[htbp]
  \centering
  \includegraphics[width=\linewidth]{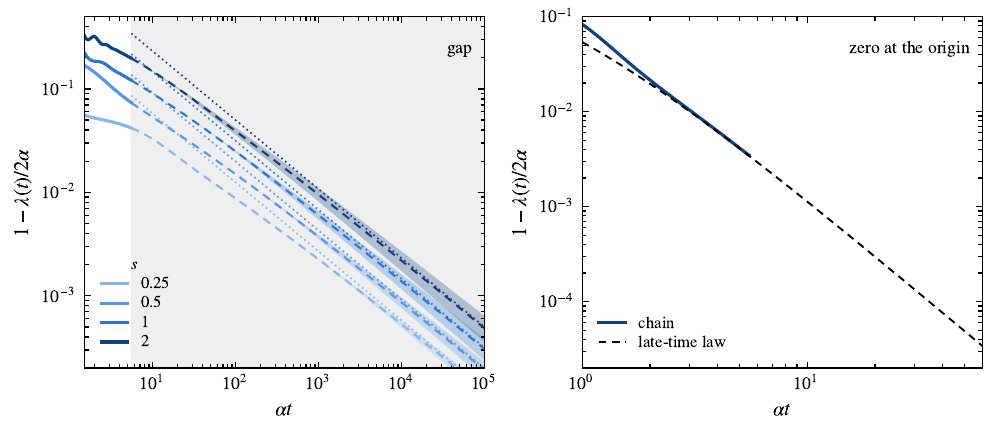}
  \caption{Deficit of the growth rate $\lambda(t)=d\ln K/dt$ relative to $2\alpha=2\pi/\beta$. Left:
  the chain \eqref{eq:gapchain} with a gap, for four values of $s=\beta m/2\pi$; exact evolution of
  the chain (solid, up to $\alpha t=5.5$), its continuation by \eqref{eq:dirac} (dashed, on the grey
  background) and the asymptotic law \eqref{eq:stretched} (dotted). The continuation uses the weight
  $S(k)$ of \eqref{eq:Kgap} measured at $\alpha t=5.5$ for $|k|\le4.5$ and the tail $k^{P}e^{-\pi k}$
  beyond; the bands show the range obtained when the rate of the tail is changed by 20 per cent either
  way, when its form is changed to $e^{-ck^{\nu}}$ with $\nu=0.85$ or $1.15$, and when its rate and
  power are both fitted. Right: the local magnetic operator, whose density
  vanishes quadratically at the origin; exact evolution (solid) and the law that follows from
  \eqref{eq:KB} (dashed).}
  \label{fig:rate}
\end{figure}

We have tested these statements on a chain with a gap that is known in closed form to all depths.
The polynomials orthogonal with respect to
\begin{equation}
  f(\omega)\propto|\omega|\,p\,\Bigl|\Gamma\Bigl(\frac{m+ip}{2\alpha}\Bigr)\Bigr|^{2}\theta(|\omega|-m),
  \qquad p=\sqrt{\omega^{2}-m^{2}},
  \label{eq:gapdensity}
\end{equation}
are continuous dual Hahn polynomials \cite{KLS} of the variable $p^{2}$, and
\begin{equation}
  b_{n}^{2}=\alpha^{2}n(n+1)\quad(n\ \text{even}),\qquad
  b_{n}^{2}=(\alpha n+m)(\alpha n+\alpha+m)\quad(n\ \text{odd}).
  \label{eq:gapchain}
\end{equation}
For $m=0$ this is the local scalar field; for $m>0$ the density has a gap with a square-root edge,
as for a massive field in four dimensions, and the coefficients obey \eqref{eq:sgap} with
$s=m/2\alpha$. The left panel of Fig.~\ref{fig:rate} shows the growth rate of this chain. We
integrate \eqref{eq:chain} exactly up to $\alpha t=5.5$, where the packet has reached
$n\sim10^{5}$; the rate rises throughout. From there on we continue with \eqref{eq:dirac}, which
reproduces the complexity of the exact chain to a few parts in $10^{5}$ from $\alpha t\approx4.5$ on
(Appendix~\ref{app:chains-alt}), and the rate approaches the law \eqref{eq:stretched}.
The continuation uses the weight $S(k)$ measured at $\alpha t=5.5$, which fixes it until the weight
that dominates \eqref{eq:Kgap} moves beyond the measured range, at $\alpha t\approx1800$, $400$, $100$
and $25$ for $s=\tfrac{1}{4}$, $\tfrac{1}{2}$, $1$ and $2$. Beyond, it depends on the tail assumed for
$S(k)$: changing its rate by 20 per cent, or its form to $e^{-c|k|^{\nu}}$ with $\nu=0.85$ or $1.15$,
changes the deficit of the rate at $\alpha t=10^{5}$ by at most a third (bands in Fig.~\ref{fig:rate}),
and leaves its decay intact.

The chain \eqref{eq:gapchain} belongs to a family in which a gap can be opened at any intercept. The
coefficients
\begin{equation}
  b_{2k}^{2}=4\alpha^{2}k\Bigl(k+h-\frac{1}{2}-s\Bigr),\qquad
  b_{2k+1}^{2}=4\alpha^{2}\Bigl(k+s+\frac{1}{2}\Bigr)(k+h),\qquad0\le s<h,
  \label{eq:gapchainh}
\end{equation}
are those of the density
\begin{equation*}
  f(\omega)\propto|\omega|\,\sinh\frac{\pi p}{2\alpha}\,\Bigl|\Gamma\Bigl(\frac{m+ip}{2\alpha}\Bigr)\,
  \Gamma\Bigl(h-\frac{m-ip}{2\alpha}\Bigr)\Bigr|^{2}\theta(|\omega|-m),\qquad m=2\alpha s,
\end{equation*}
whose polynomials are again continuous dual Hahn polynomials of $p^{2}$. The edge is the same, and the
density decays as $|\omega|^{2h-1}e^{-\beta|\omega|/2}$ whatever the gap; \eqref{eq:gapchain} is the
case $h=1+s$, and $s=0$ gives the chain \eqref{eq:sl2r}. The gap leaves the intercept at
$h-\tfrac{1}{2}$, the value set by the high-frequency tail, and acts only through the alternation. In
Section~\ref{sec:sun-deconf} we use these results to propose a diagnostic of deconfinement.

An alternation that decays as in \eqref{eq:szero} is milder. With $s=q/Y$, $Y=y+y_{0}$, the two
components obey wave equations with inverse-square potentials,
\begin{equation}
  \partial_{t}^{2}u=4\alpha^{2}\Bigl[\partial_{y}^{2}-\frac{q(q-1)}{Y^{2}}\Bigr]u,\qquad
  \partial_{t}^{2}v=4\alpha^{2}\Bigl[\partial_{y}^{2}-\frac{q(q+1)}{Y^{2}}\Bigr]v,
  \label{eq:susy}
\end{equation}
which do not attenuate an outgoing front. For $q=1$ the even sites are free, $u=F(y-2\alpha t)$, and
the odd sites carry $v=F+Y^{-1}\!\int_{y}^{\infty}\!F$, so that
\begin{equation}
  K(t)=e^{2\alpha t}\Bigl[C_{0}+\frac{C_{1}}{2\alpha t+c}+O(t^{-3})\Bigr]-\Bigl(\gamma+\frac{1}{2}\Bigr),
  \qquad\frac{\lambda(t)}{2\alpha}=1-\frac{C_{1}/C_{0}}{(2\alpha t+c)^{2}}+\dots,
  \label{eq:Kzero}
\end{equation}
with positive constants $C_{0}$, $C_{1}$ fixed by the shape $F$ of the front. The exponent is again
$2\alpha$, now approached from below as $t^{-2}$. Section~\ref{sec:maxwell-lanczos} gives the
constants for the local magnetic field in closed form (right panel of Fig.~\ref{fig:rate}).

An operator of finite extent correlates points a distance $\ell$ apart, and its correlator has an
echo at $t\simeq\ell$. In the density this is a ripple: $f=f_{\rm s}\,(1+\eta)$ with $f_{\rm s}$
smooth and
\begin{equation}
  \eta(\omega)=\eta_{0}(\omega)\,\sin\bigl(|\omega|\ell+\theta\bigr),
  \label{eq:ripple}
\end{equation}
with an amplitude $\eta_{0}$ that varies slowly and decays as a power of $\omega$. To first order in
$\eta$ the coefficients change by $\delta\ln b_{n}^{2}=\langle\eta\rangle_{n}-\langle\eta\rangle_{n-1}$,
where $\langle\eta\rangle_{n}$ is the average of $\eta$ in the $n$-th orthonormal polynomial of
$f_{\rm s}$. At large $n$ that polynomial oscillates in $\omega$ with a local wavelength that depends
on $\omega/n$, and the average is dominated by the frequency at which it matches the ripple,
\begin{equation}
  \omega_{n}=\frac{2\alpha n}{\cosh\alpha\ell}.
  \label{eq:omegastar}
\end{equation}
The result is an oscillation of the coefficients,
\begin{equation}
  \delta b_{n}=\alpha\,\frac{\sqrt{n\sinh\alpha\ell}}{\sqrt{\pi}\,\cosh\alpha\ell}\;\eta_{0}(\omega_{n})\,
  \cos\Bigl[(2n+2h-1)\,\mathrm{gd}(\alpha\ell)+\theta-\frac{\pi}{4}\Bigr],\qquad
  \mathrm{gd}(x)=2\arctan\tanh\frac{x}{2},
  \label{eq:rippledb}
\end{equation}
with $h=\gamma+\tfrac{1}{2}$ for the chain of $f_{\rm s}$ and $\mathrm{gd}$ the Gudermannian
function. The wavenumber of the oscillation, $2\,\mathrm{gd}(\pi\ell/\beta)$, depends only on the delay
of the echo in units of the thermal time. It is $2\pi\ell/\beta$ for a short delay and tends to $\pi$,
exponentially fast, for a long one, so that the period in $n$ is
\begin{equation}
  \Delta_{\ell}=\frac{\pi}{\mathrm{gd}(\pi\ell/\beta)},
  \label{eq:period}
\end{equation}
between $\beta/\ell$ and two: the chain records the delay of the echo, and with it the size of the
operator, in units of the thermal time. Inverting, $\pi\ell/\beta=\mathrm{artanh}\,\sin(\pi/\Delta_{\ell})$,
with a resolution that degrades as $\cosh(\pi\ell/\beta)$ for long delays; for the square $\ell$ is the
side, and for a general contour the separation of the points that produce the echo. The amplitude
follows the ripple: a ripple that decays as
$\omega^{-1/2}$ gives an oscillation of constant amplitude, and one that decays as $\omega^{-1}$ an
oscillation that falls off as $n^{-1/2}$. Corrections to \eqref{eq:rippledb} are of relative order
$n^{-1/2}$ when $\eta_{0}$ has an expansion in powers of $\omega^{-1/2}$, as it has for the loops
considered below. Since $\omega_{n}$ grows with $n$, the deep coefficients sample the ripple only at
high frequency, where the density is fixed by its tail. The wavenumber has a simple geometric
meaning. The map $w=\tanh(\alpha t/2)$ takes
the strip $|\mathrm{Im}\,t|<\beta/2$ to the unit disk, the singularity at $t=i\beta/2$ to $w=i$, and
the echo at $t=\ell+i\beta/2$ to the point of the unit circle at angle $\mathrm{gd}(\alpha\ell)$ from
it, and the phase of the oscillation advances by twice that angle per step.

These are the rules with which the following sections read the Krylov data. The
decay of the density at high frequency fixes the slope of the coefficients and the exponent of the
complexity, $\lambda_{K}=2\pi/\beta$ for every chain in this paper; the power that multiplies the decay
fixes the intercept, $\Delta-\tfrac{1}{2}$ for a local operator, and the constant in the late-time
complexity. The first moments fix the first coefficients and so the onset of the exponential growth.
The density at low frequency fixes how the exponent is approached: from above, exponentially fast,
when the chain is smooth, as \eqref{eq:sl2r} shows; from below when the coefficients alternate with a
fixed sign: for a gap, whose alternation persists with a splitting equal to the gap, as $t^{-2/3}$ if
the weight of the growing modes decays exponentially, and for a zero, whose alternation decays as
$1/\ln n$, as $t^{-2}$. An echo at delay $\ell$, finally, makes
the coefficients oscillate with period $\pi/\mathrm{gd}(\pi\ell/\beta)$.

\section{The scalar line operator in $\phi^{4}$ theory}
\label{sec:scalar}

The scalar loop is the simplest nonlocal operator, the analogue of a Wilson loop for a scalar field,
and it already shows the division of roles that runs through the paper. The contour acts on the beginning of
the chain and on when the complexity begins to grow; the self-interaction, through the thermal mass, acts on
how the growth rate approaches $2\pi/\beta$.

\subsection{The operator and its correlator}
\label{sec:scalar-op}

We take one real scalar in four dimensions with a quartic self-interaction,
\begin{equation}
S=\int_{0}^{\beta}\!d\tau\int\!d^{3}x\left[\frac{1}{2}(\partial_{\tau}\phi)^{2}+\frac{1}{2}(\nabla\phi)^{2}+\frac{\lambda}{4!}\phi^{4}\right],\qquad\phi(\tau,\vec{x})=\phi(\tau+\beta,\vec{x}),\label{eq:action}
\end{equation}
with no bare mass, so that the field is massless at $\lambda=0$ and $\lambda$ is dimensionless. The
operator is the field integrated once round the contour,
\begin{equation}
\Phi(\tau)=\oint_{C}d\ell\,\phi=\int_{-L/2}^{L/2}\!ds\,\Bigl[\phi\bigl(\tau,s,-\tfrac{L}{2},0\bigr)+\phi\bigl(\tau,\tfrac{L}{2},s,0\bigr)+\phi\bigl(\tau,s,\tfrac{L}{2},0\bigr)+\phi\bigl(\tau,-\tfrac{L}{2},s,0\bigr)\Bigr],\label{eq:Phi}
\end{equation}
with $d\ell$ arc length. Being linear in $\phi$, $\Phi$ has two external legs and no others, so
\begin{equation}
\mathcal{C}(\tau)=\bigl\langle\Phi(\tau)\Phi(0)\bigr\rangle_{\beta}=\oint_{C}\!d\ell\oint_{C}\!d\ell'\,G\bigl(\tau,r\bigr),\label{eq:Cscalar}
\end{equation}
with $G$ the full propagator and $r$ the spatial separation of the two line elements. The entire
interaction enters through $G$ alone, and since $G$ depends on the two points only through $r$ the
double line integral collapses to a single one. Let $\rho(r)dr$ be the measure of ordered pairs of
points of $C$ with separation in $[r,r+dr]$, so that $\oint\oint
h(r)=\int_{0}^{\sqrt{2}L}dr\,\rho(r)h(r)$. An ordered pair of sides is of one of three kinds, with
multiplicities four, eight and four: both points on the same side, giving $r=|s-s'|$ with density
$2(L-r)$; points on sides meeting at a corner, giving $r=\sqrt{s^{2}+s'^{2}}$ with density $r$ times
the angle subtended inside the square; and points on opposite sides, giving
$r=\sqrt{L^{2}+(s-s')^{2}}\ge L$. Adding the three,
\begin{equation}
\rho(r)=\begin{cases}
8(L-r)+4\pi r, & 0<r<L,\\[2mm]
{\displaystyle 4\pi r-16r\arccos\frac{L}{r}+\frac{8r\bigl(L-\sqrt{r^{2}-L^{2}}\bigr)}{\sqrt{r^{2}-L^{2}}}}, & L<r<\sqrt{2}L,
\end{cases}\label{eq:rho}
\end{equation}
whose integral is $\int dr\,\rho=16L^{2}$.
The inverse square root of $\rho$ at $r=L$ is the pile-up of pairs on opposite sides at their
minimum separation. It is integrable, and is removed identically by the substitution $r=L\cosh y$ on
$L<r<\sqrt{2}L$, under which the opposite-side part of the measure becomes $8rL(1-\sinh y)\,dy$ on
$0<y<\mathrm{arccosh}\sqrt{2}$. The same three classes of pairs reappear in Section
\ref{sec:maxwell} with different weights.

At $\lambda=0$ there is one diagram, the free propagator, and its Matsubara sum, or equivalently its
sum over the thermal images, is
\begin{equation}
D_{\beta}(\tau,r)=\sum_{n=-\infty}^{\infty}\frac{1}{4\pi^{2}\bigl[(\tau+n\beta)^{2}+r^{2}\bigr]}=\frac{1}{4\pi\beta r}\,\frac{\sinh\frac{2\pi r}{\beta}}{\cosh\frac{2\pi r}{\beta}-\cos\frac{2\pi\tau}{\beta}},\label{eq:Dbeta}
\end{equation}
so
\begin{equation}
\mathcal{C}_{0}(\tau)=\int_{0}^{\sqrt{2}L}\!\!dr\,\rho(r)\,\frac{1}{4\pi\beta r}\,\frac{\sinh\frac{2\pi r}{\beta}}{\cosh\frac{2\pi r}{\beta}-\cos\frac{2\pi\tau}{\beta}},\label{eq:C0}
\end{equation}
exact in $L$ and $\tau$. We note for later use that $D_{\beta}$ is harmonic away from its images,
$(\partial_{\tau}^{2}+\nabla^{2})D_{\beta}=0$, and since it depends on $\vec{x}$ only through $r$,
its expansion about $r=0$ obeys
\begin{equation}
\partial_{r}^{2}D_{\beta}\Big|_{r=0}=-\frac{1}{3}\,\partial_{\tau}^{2}D_{0},\qquad D_{0}(\tau)\equiv D_{\beta}(\tau,0)=\frac{1}{4\beta^{2}\sin^{2}(\pi\tau/\beta)}.\label{eq:Dharm}
\end{equation}
Because $\Phi$ is linear in $\phi$, the only diagrams at higher order are self-energy insertions on
the exchanged line. At one loop the insertion is momentum independent,
\begin{equation}
\Pi=\frac{\lambda}{2}\bigl\langle\phi^{2}\bigr\rangle,\qquad\bigl\langle\phi^{2}\bigr\rangle\Big|_{m=0}=\frac{1}{2\pi^{2}}\int_{0}^{\infty}\!dp\,\frac{p}{e^{\beta p}-1}=\frac{1}{12\beta^{2}},\qquad\Pi=\frac{\lambda}{24\beta^{2}},\label{eq:Pi}
\end{equation}
the zero-temperature part being scaleless and vanishing in dimensional regularisation. The resulting
mass squared is of order $\lambda$, so the mass is of order $\sqrt{\lambda}$. The half-integer power
is infrared in origin: inserting the tadpole $k$ times on the $n=0$ line gives $(-\Pi)^{k}\int
d^{3}p\,e^{i\vec{p}\cdot\vec{r}}/p^{2k+2}$, divergent for every $k\ge1$, so that no individual
diagram beyond the first is finite and only the daisy sum is \cite{Kapusta,Laine:2016hma}. Summing it replaces $1/p^{2}$ by
$1/(p^{2}+\Pi)$, and the static line becomes $e^{-mr}/4\pi\beta r$. The same argument applies inside
the tadpole, whose internal line must also carry the mass; using
$\langle\phi^{2}\rangle_{m}-\langle\phi^{2}\rangle_{0}=-m/4\pi\beta$ gives the gap equation and its
solution,
\begin{equation}
m^{2}=\frac{\lambda}{2}\left[\frac{1}{12\beta^{2}}-\frac{m}{4\pi\beta}\right],\qquad m=\frac{1}{\beta}\sqrt{\frac{\lambda}{24}}-\frac{\lambda}{16\pi\beta}+O\bigl(\lambda^{3/2}\bigr).\label{eq:gap}
\end{equation}
Three contributions then arise beyond $\lambda^{0}$. The resummed static line contributes
$(e^{-mr}-1)/4\pi\beta r=-m/4\pi\beta+m^{2}r/8\pi\beta+O(m^{3})$, whose first term is a constant of
order $\sqrt{\lambda}$. One tadpole on the non-static lines gives, after the elementary transform
$\int\!\frac{d^{3}p}{(2\pi)^{3}}\,e^{i\vec{p}\cdot\vec{r}}/(p^{2}+\omega^{2})^{2}=e^{-|\omega|r}/8\pi|\omega|$ and the
resulting logarithmic sum, a term $\tfrac{m^{2}}{16\pi^{2}}\ln(1-2e^{-x}\cos\theta+e^{-2x})$ with
$x=2\pi r/\beta$ and $\theta=2\pi\tau/\beta$. Using
$1-2e^{-x}\cos\theta+e^{-2x}=4e^{-x}(\sin^{2}\tfrac{\theta}{2}+\sinh^{2}\tfrac{x}{2})$, the factor
$e^{-x}$ cancels the leftover $m^{2}r/8\pi\beta$ identically, leaving a result even in $r$ as it
must be,
\begin{equation}
\delta G(\tau,r)\Big|_{\lambda}=\frac{m^{2}}{16\pi^{2}}\ln\left[4\left(\sin^{2}\frac{\pi\tau}{\beta}+\sinh^{2}\frac{\pi r}{\beta}\right)\right],\qquad m^{2}=\frac{\lambda}{24\beta^{2}},\label{eq:dGlog}
\end{equation}
which at $r=0$ reduces to the known one-loop correction
$\tfrac{m^{2}}{8\pi^{2}}\ln(2\sin\tfrac{\pi\tau}{\beta})$. Finally the second term of \eqref{eq:gap}
shifts the mass by $\delta m=-\lambda/16\pi\beta$, contributing a further constant $+\lambda
L^{2}/4\pi^{2}\beta^{2}$. Collecting,
\begin{equation}
\begin{split}
\mathcal{C}(\tau)={}&\int_{0}^{\sqrt{2}L}\!\!dr\,\rho(r)\left\{ \frac{1}{4\pi\beta r}\frac{\sinh\frac{2\pi r}{\beta}}{\cosh\frac{2\pi r}{\beta}-\cos\frac{2\pi\tau}{\beta}}+\frac{\lambda\,\ln\left[4\left(\sin^{2}\frac{\pi\tau}{\beta}+\sinh^{2}\frac{\pi r}{\beta}\right)\right]}{384\pi^{2}\beta^{2}}\right\}\\
&+\kappa+O\bigl(\lambda^{3/2}\bigr),
\end{split}
\label{eq:Cfull}
\end{equation}
where the entire $\tau$-independent part is the single constant
\begin{equation}
\kappa=-\frac{m}{4\pi\beta}\int_{0}^{\sqrt{2}L}\!\!dr\,\rho(r)=-\frac{4L^{2}m}{\pi\beta}=a\sqrt{\lambda}+\kappa_{1}\lambda+O\bigl(\lambda^{3/2}\bigr),\label{eq:kappa}
\end{equation}
with
\begin{equation}
a=-\frac{\sqrt{6}L^{2}}{3\pi\beta^{2}},\qquad\kappa_{1}=+\frac{L^{2}}{4\pi^{2}\beta^{2}}.\label{eq:akappa1}
\end{equation}

At this order the theory is a free field of thermal mass $m$: \eqref{eq:Cfull} is the small-$m$
expansion of the daisy-resummed propagator through $O(m^{2})$. The corresponding spectral density is
therefore available exactly. It describes a gas of free quasiparticles; at order $\lambda^{2}$
scattering in the plasma gives them a width and the density a small weight below $m$, so that the gap,
and what follows from it for the deepest coefficients and the latest times, belongs to this
quasiparticle description. With the angular average of the form factor
\begin{equation}
\widehat{J}(k)=\int_{0}^{\sqrt{2}L}\!\!dr\,\rho(r)\,\frac{\sin kr}{kr},\qquad f(\omega)=\frac{\sqrt{\omega^{2}-m^{2}}\;\widehat{J}\bigl(\sqrt{\omega^{2}-m^{2}}\bigr)}{8\pi^{2}\sinh\bigl(\beta|\omega|/2\bigr)}\;\theta\bigl(|\omega|-m\bigr),\label{eq:fscalar}
\end{equation}
which is manifestly non-negative and exact in $L$ and $m$. Two features of $\widehat{J}$ control
everything below: $\widehat{J}(0)=16L^{2}$, while at large $k$ the integral is dominated by short
separations on a common side, where $\rho\to8L$, so that $\widehat{J}\to4\pi L/k$. A contour of any
nonzero size therefore softens the tail of $f$ by one power of $\omega$ relative to a point. Since
$f$ is in all cases a power times $1/\sinh(\beta|\omega|/2)$, the nearest singularities of $C(t)$
remain at $t=\pm i\beta/2$ and
\begin{equation}
b_{n}\simeq\frac{\pi}{\beta}\,n\qquad\text{for every }L\text{ and every }\lambda.\label{eq:lambdaK}
\end{equation}
Neither the size of the loop nor the interaction can change this slope, and by
Section~\ref{sec:general-alt} neither changes the exponent $\lambda_{K}=2\pi/\beta$. Everything that
follows concerns the structure beneath the linear growth.

\subsection{Lanczos coefficients and Krylov complexity}
\label{sec:scalar-lanczos}
\label{sec:scalar-krylov}

\begin{figure}[htbp]
  \centering
  \includegraphics[width=\linewidth]{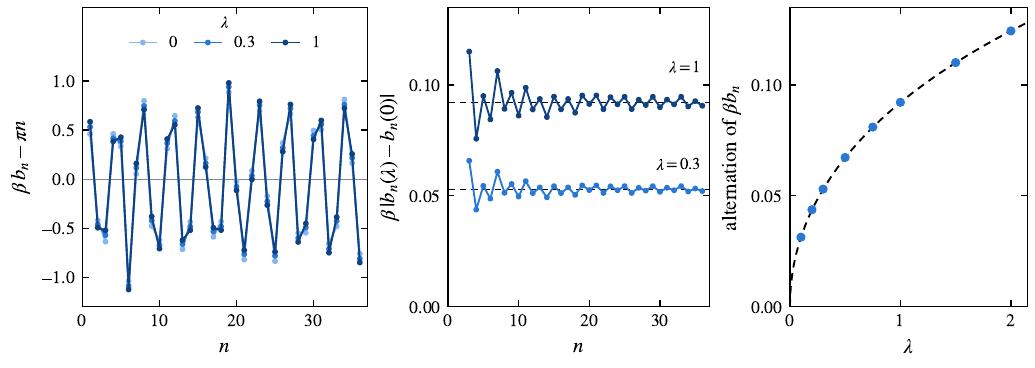}
  \caption{The interaction at $L=0.3\,\beta$. Left: $\beta b_{n}-\pi n$ for $\lambda=0$,
  $0.3$ and $1$. Middle: the magnitude of the shift relative to the free chain of the same
  contour, which oscillates about $m\beta/2$ (dashed) and approaches it with depth; the first two
  coefficients are omitted. Right: amplitude of the shift, of order $\sqrt{\lambda}$, averaged over
  $20\le n\le36$, against the coupling, with $m(\lambda)\beta/2$ from \eqref{eq:gap} (dashed).}
  \label{fig:lanczos-lambda}
\end{figure}

\begin{figure}[htbp]
  \centering
  \includegraphics[width=\linewidth]{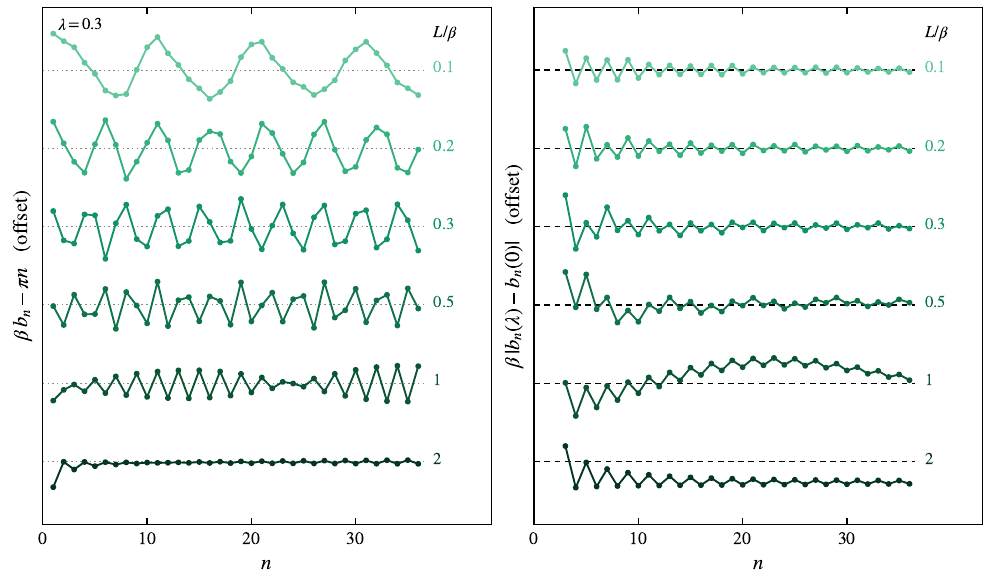}
  \caption{The contour at $\lambda=0.3$, traces offset vertically. Left:
  $\beta b_{n}-\pi n$; the period of the oscillation falls towards two as the contour
  grows, and its amplitude decreases, the largest contour appearing flat because the range
  shown ends near a node of the beat described in the text. Right: the magnitude of the shift
  caused by the interaction, of order $\sqrt{\lambda}$, each trace against its own reference
  $m\beta/2$ (dashed); the first two coefficients are omitted.}
  \label{fig:lanczos-L}
\end{figure}

The moments \eqref{eq:moments} follow from \eqref{eq:Cfull} by differentiating under the integral sign,
and the Lanczos coefficients from the moments by the recursion method. For the free loop we have also
computed them from the spectral density \eqref{eq:fscalar} by the discretised Stieltjes procedure
(Section~\ref{sec:krylov-def}), which extends the chain to several hundred coefficients; the two routes
agree to machine precision where they overlap. At finite
coupling the chains of the loop (Figs.~\ref{fig:lanczos-lambda}, \ref{fig:lanczos-L} and~\ref{fig:krylov})
come from the moments of \eqref{eq:fscalar} expanded through $O(m^{2})$, with $m$ the mass of
\eqref{eq:gap} through order $\lambda$: these are the moments of \eqref{eq:Cfull} with
$\lambda/384\pi^{2}\beta^{2}$ replaced by $m^{2}/16\pi^{2}$, and the recursion is run on them as they
stand, without re-expanding the coefficients in the coupling. They agree with the chains computed from
\eqref{eq:fscalar} itself to $3\times10^{-4}$ of the shift produced by the interaction at $\lambda=0.3$
and to $1.2\times10^{-3}$ at $\lambda=1$, whereas \eqref{eq:Cfull} taken literally, with
$m^{2}=\lambda/24\beta^{2}$ in the logarithm, departs from them by about four per cent at $\lambda=1$.
The long chains of the local field in Fig.~\ref{fig:scalar-gap} come from \eqref{eq:fscalar} itself.
The effects of $L$ and $\lambda$ are small beside the common linear growth \eqref{eq:lambdaK}, and the figures
therefore display $\beta b_{n}-\pi n$.

We find
\begin{equation}
  \beta b_{n}=\pi n+A_{L}\cos\Bigl(\frac{2\pi n}{\Delta_{L}}\Bigr)
  +(-1)^{n+1}\frac{m\beta}{2}
  \label{eq:anatomy}
\end{equation}
up to corrections that vanish at large $n$: three terms that are separately visible in the figures
below, a common linear growth, an oscillation of period $\Delta_{L}$ in $n$ set by the contour, and an
even-odd alternation of amplitude $m\beta/2$ set by the coupling. The absence of a constant is
itself a consequence of nonlocality. For the local field the density decays as
$\omega e^{-\beta\omega/2}$ and, by \eqref{eq:tail}, $\beta b_{n}\to\pi(n+\tfrac{1}{2})$; a contour of
any nonzero size replaces $\widehat{J}(0)$ by the $4\pi L/k$ tail, lowers the power of $\omega$ to
zero and removes the constant.
The effect is discontinuous at $L=0$ rather than gradual, and it is the dominant consequence of
smearing the operator. Operators smeared by bulk reconstruction in holographic conformal field theories
behave in the same way \cite{AguilarGutierrez:2025}: at any finite smearing their deep chains trade the
intercept $\Delta-\tfrac{1}{2}$ of the local operator for $(d-2)/2$, one in four dimensions, the value
that \eqref{eq:tail} assigns to the singularity of order $d-1$ that remains at $t=i\beta/2$ whatever
$\Delta$, while the exponent is unchanged.

The alternating term is the entire effect of the interaction, and it is the factor
$\theta(|\omega|-m)$ of \eqref{eq:fscalar} that produces it: the thermal mass forbids the operator
from radiating below $\omega=m$, so $f$ acquires a gap. Such behaviour was identified for free
massive fields in \cite{Avdoshkin:2022xuw,Camargo:2022rnt}, and in \cite{Camargo:2022rnt} also for the
one-loop thermal mass of an interacting scalar; it was named persistent staggering, the even
and odd branches of $b_{n}$ growing with the common slope $\pi/\beta$ but with different intercepts,
$\beta b_{n}=\pi(n+c_{e})$ and $\pi(n+c_{o})$, which for a loop we read off after removing the
contour's oscillation, since the raw splitting $b_{2k+1}-b_{2k}-\alpha$ then oscillates about $m$ with
the contour's period and has no limit. Here
\begin{equation}
  c_{o}-c_{e}=\frac{m\beta}{\pi},\qquad
  \frac{c_{e}+c_{o}}{2}=\begin{cases}\tfrac{1}{2}, & L=0,\\[1mm] 0, & L>0.\end{cases}
  \label{eq:intercepts}
\end{equation}
The mean intercept is fixed by the singularity of $C$ at $t=i\beta/2$, and so by the dimension and
the extent of the operator. The splitting is the gap, the rule \eqref{eq:sgap}, which is exact for the
family \eqref{eq:gapchainh} and was found in \cite{Angelinos:2025} for $\beta m\gtrsim1$. The thermal mass is small,
$\beta m\simeq\sqrt{\lambda/24}$, and the left panel of Fig.~\ref{fig:scalar-gap} shows that the
relation holds there as well: for every mass from $\beta m=0.02$ to $5$ the ratio of the splitting to
the gap, at the odd site $n$, differs from one by at most $3\times10^{-3}$ at $n\approx20$ and by at most
$1.3\times10^{-4}$ beyond $n\approx60$, the largest deviations occurring at the smallest mass (chains
computed from \eqref{eq:fscalar} by the discretised Stieltjes procedure, with frequencies up to
$\beta\omega=2700$). It does so because the massless density does not vanish at the origin. For a massive
field in five dimensions, whose massless density vanishes linearly there, the chain alternates
already at $m=0$, as in \eqref{eq:szero} with $q=1/2$, and over the same range of $n$ the splitting
approaches the gap only for $\beta m\gtrsim2$; this is the case studied in \cite{He:2024}, where
deviations from proportionality were reported at small $\beta m$.

Figure~\ref{fig:lanczos-lambda} exhibits this. In the left panel the three couplings lie on one
another, the visible structure being the oscillation of the contour, which the interaction leaves
alone; the middle panel removes the free chain of the same contour, and since the difference
alternates strictly in sign, its magnitude oscillates about $m\beta/2$ and approaches it with depth.
For $\lambda=0.3$, where $m\beta/2=0.05292$, the plotted values are $0.06586$, $0.05261$ and $0.05181$
at $n=3$, $20$ and $30$; for $\lambda=1$, where $m\beta/2=0.09211$, they are $0.11512$, $0.09145$ and
$0.09001$, the third coefficient lying about 25 per cent above $m\beta/2$ at both couplings. The mass
itself is isolated by a centred combination of the shift: with $d_{n}=b_{n}(m)-b_{n}(0)$, the quantity
$[d_{n}-\tfrac{1}{2}(d_{n-1}+d_{n+1})]/m$ at odd $n$, computed from \eqref{eq:fscalar} at $\lambda=0.3$,
is $1.008$, $0.999$ and $1.001$ at $n=21$, $61$ and $121$. As $m\sim\sqrt{\lambda}$ the
splitting grows as the square root of the coupling, as the right panel shows over the whole range of
couplings considered.

\begin{figure}[!tb]
  \centering
  \includegraphics[width=\linewidth]{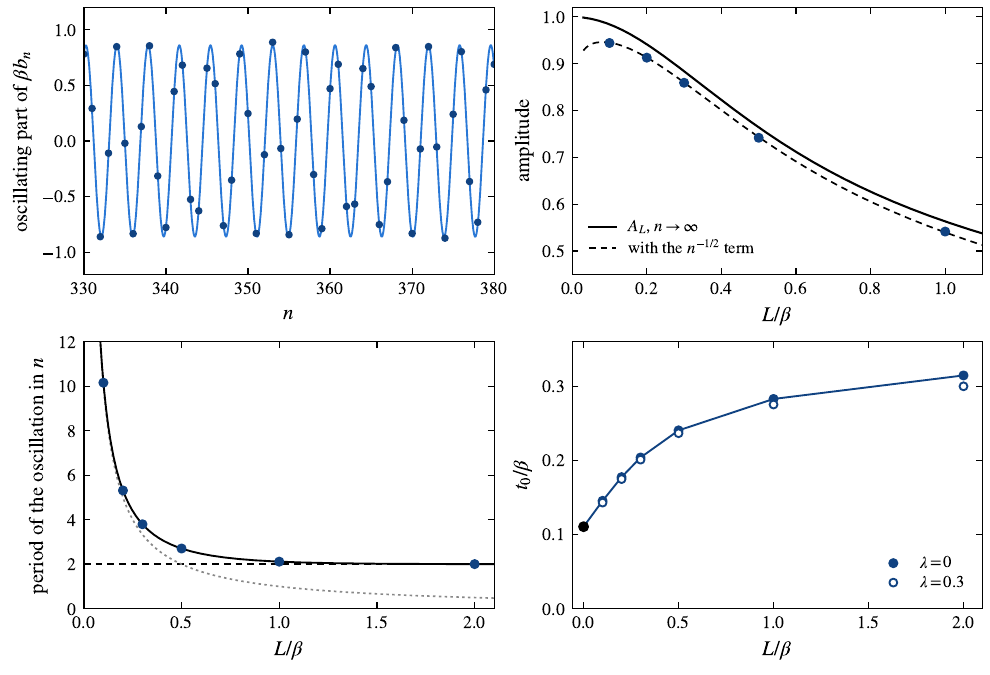}
  \caption{The imprint of the contour on the scalar loop, at $\lambda=0$ unless stated otherwise. Top left:
  oscillating part of $\beta b_{n}$ (the coefficients minus $\pi n$ and a fitted smooth background) at
  $L=0.3\,\beta$; the curve is $A_{L}\cos(2n\,\mathrm{gd}(\pi L/\beta))$ with the correction of relative order
  $n^{-1/2}$. Top right: amplitude of the oscillation, fitted for $300\le n\le380$, with \eqref{eq:AL} (solid)
  and with its correction at $n=340$ (dashed). Bottom left: its period, read off from chains of several hundred
  coefficients, with \eqref{eq:period} (solid), the small-contour limit $\beta/L$ (dotted) and the floor at two
  (dashed). Bottom right: the offset $t_{0}=t-(\beta/2\pi)\ln K$ of the exponential growth of $K$, read at
  $t=1.1\,\beta$, for $\lambda=0$ (filled) and $\lambda=0.3$ (open); the black symbol at $L=0$ is the local
  field.}
  \label{fig:oscillation}
\end{figure}

\begin{figure}[htbp]
  \centering
  \includegraphics[width=\linewidth]{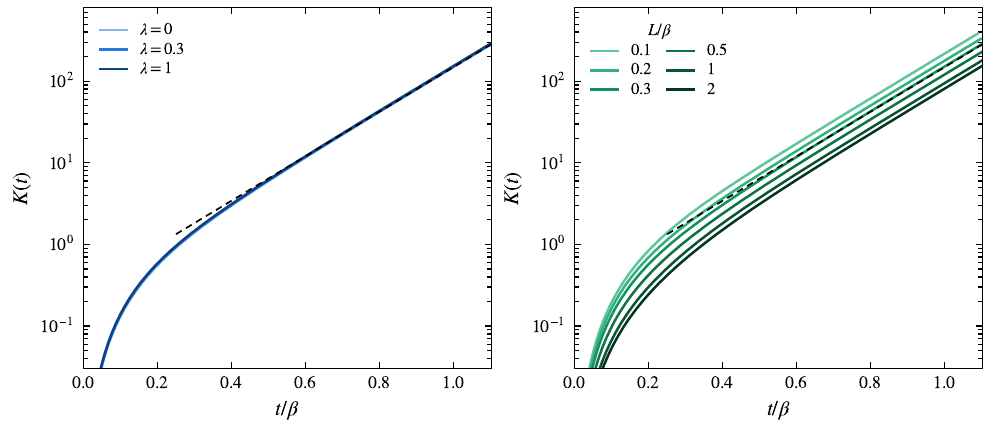}
  \caption{Krylov complexity. Left: $L=0.3\,\beta$ with $\lambda=0$, $0.3$ and $1$.
  Right: $\lambda=0.3$ with contours from $L=0.1\,\beta$ to $2\,\beta$. Dashed:
  $e^{2\pi t/\beta}$.}
  \label{fig:krylov}
\end{figure}

\begin{figure}[htbp]
  \centering
  \includegraphics[width=\linewidth]{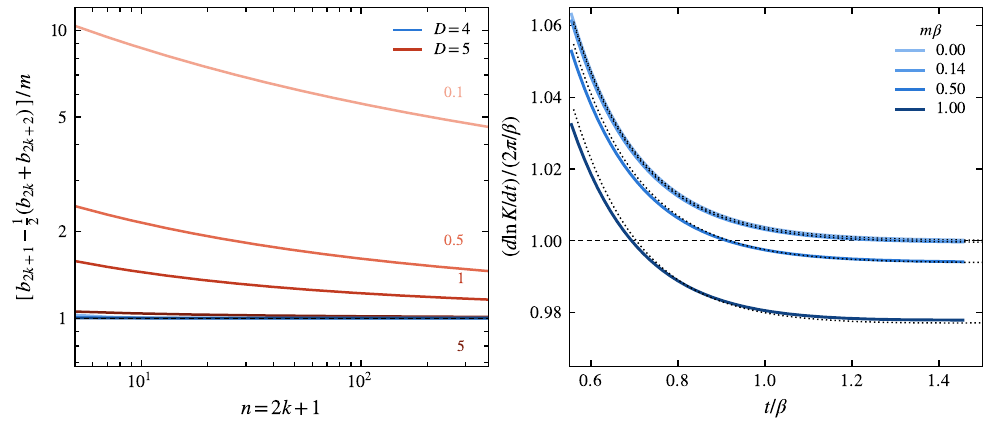}
  \caption{The thermal mass. Left: splitting of the two branches of the coefficients of the local
  field, $b_{2k+1}-\tfrac{1}{2}(b_{2k}+b_{2k+2})$, relative to the gap $m$, for $\beta m=0.1$, $0.5$,
  $1$ and $5$ (light to dark): in four dimensions (blue, on the dashed line for every mass) and, for
  comparison, in five (red). Right: growth rate of $\ln K$ for the local field at several thermal
  masses, with the prediction \eqref{eq:Kgap} of the continuum description (dotted).}
  \label{fig:scalar-gap}
\end{figure}

The oscillating term is the imprint of the contour. Its source is the accumulation of pairs of
points at $r=L$ already visible in \eqref{eq:rho}: the inverse square root there is the leading
non-smoothness of the measure and endows the form factor with an oscillatory subleading term,
\begin{equation}
  \widehat{J}(k)=\frac{4\pi L}{k}
  +4\sqrt{2\pi L}\,\frac{\sin\bigl(kL+\pi/4\bigr)}{k^{3/2}}+\dots,
  \label{eq:Jripple}
\end{equation}
suppressed relative to the tail only by $(kL)^{-1/2}$ and hence of the same exponential order.
Equivalently, pairs a distance $L$ apart place a light-cone feature in $C(t)$ at $t\simeq L$, and it
is this echo that the recursion turns into an oscillation of $b_{n}$. Relative to the smooth part of
the density the ripple is $\eta=\sqrt{2/\pi L\omega}\,\sin(\omega L+\pi/4)$, the situation of
Section~\ref{sec:general-ripple} with $\ell=L$, and \eqref{eq:rippledb}, with $h=\tfrac{1}{2}$ for a
chain without intercept, gives
\begin{equation}
  \beta b_{n}-\pi n\to A_{L}\cos\bigl(2n\,\mathrm{gd}(\pi L/\beta)\bigr),\qquad
  A_{L}=\sqrt{\frac{\tanh(\pi L/\beta)}{\pi L/\beta}},
  \label{eq:AL}
\end{equation}
with the period \eqref{eq:period}. The phase is zero and the amplitude depends on $L/\beta$ alone. The
next term of the form factor, $-8\cos(kL)/k^{2}$, which comes from the jump of $\rho$ at $r=L$,
corrects \eqref{eq:AL} at relative order $n^{-1/2}$. On the long chains the wavenumber agrees with
$2\,\mathrm{gd}(\pi L/\beta)$ to $2\times10^{-4}$ and, with that correction, the amplitude agrees with
\eqref{eq:AL} to better than one per cent for every contour up to $L=\beta$
(top panels of Fig.~\ref{fig:oscillation}). For small contours $\Delta_{L}\to\beta/L$ and $A_{L}\to1$, so that the
oscillation slows without bound as the operator becomes local, while for large contours $\Delta_{L}$
falls to two, exponentially fast, since nothing in $b_{n}$ can alternate faster, and $A_{L}$
decreases as $(\pi L/\beta)^{-1/2}$. The bottom left panel of Fig.~\ref{fig:oscillation} shows the crossover
of the period between the two limits, and Fig.~\ref{fig:lanczos-L} the oscillation itself for six contours.

Large contours need some care, because the alternation has period exactly two and the period of the
oscillation approaches it. The period-two part of the oscillation then drifts only slowly against the
lattice, changing sign once in several hundred coefficients. At $L=2\,\beta$ one of the nodes of this beat
falls near the end of the range shown in Fig.~\ref{fig:lanczos-L}, where the oscillation appears to collapse;
the long chains show it growing back beyond, with the amplitude \eqref{eq:AL}. For the same reason the
alternation read off from the range shown (right panel) gives the thermal mass accurately for small and
moderate contours, but is biased high at $L=\beta$ and low at $L=2\,\beta$, although it looks the cleanest of
the set there: a large contour can return a tidy alternation with the wrong value.

Krylov complexity follows from the coefficients above, continued beyond the computed range by their
asymptotic form, and is shown in Fig.~\ref{fig:krylov} logarithmically, so that exponential growth appears as
a straight line. The two parameters act on the growth in quite different ways. The contour displaces the
curves without tilting them: the offset $t_{0}$ in $K\simeq e^{\lambda_{K}(t-t_{0})}$ grows with $L$, rapidly
for contours smaller than the thermal wavelength and more slowly beyond (bottom right panel of
Fig.~\ref{fig:oscillation}). It is carried almost entirely by the first coefficient, $b_{1}^{2}$ being the
mean squared frequency the operator carries. The form factor $\widehat{J}$ suppresses wavenumbers above $1/L$,
so a larger contour weights low frequencies more heavily and the wavefront leaves the origin more slowly.
Smearing an operator over a region comparable with the thermal wavelength therefore delays the growth of its
complexity. This is so already in the free theory, so it reflects how the operator distributes its weight
over frequencies rather than the dynamics: a nonlocal operator begins to spread later, but the system is no
less chaotic for it. The coupling shifts $t_{0}$ far less: at $L=0.3\,\beta$ (left panel of
Fig.~\ref{fig:krylov}) the three curves are superposed, and although its effect grows with the size of the
contour it remains small beside that of the contour itself (open symbols in Fig.~\ref{fig:oscillation}). With the thermal mass the offset is not strictly constant
(Section~\ref{sec:general-alt}), but at $\lambda=0.3$ it drifts by less than $10^{-3}\beta$ over the times
computed.

The growth rate requires more care. Reading it off the slope of $b_{n}$ is legitimate only when
$b_{n}$ is smooth in $n$; under persistent staggering it is not, and \cite{Avdoshkin:2022xuw}
observed that $\ln K$ then grows with a slope below $2\pi/\beta$. We find the same over the range of
times the chains reach, as the right panel of Fig.~\ref{fig:scalar-gap} shows for the local operator,
where the contour contributes no oscillation of its own. At $m=0$ the rate approaches $2\pi/\beta$
from above, as it must since there $K=2\sinh^{2}(\pi t/\beta)$ exactly; with the interaction it levels
off below, the more so the larger the mass. This is the plateau \eqref{eq:plateau} of
Section~\ref{sec:general-alt}: with $h=1$ and $s=\beta m/2\pi$ the deficit is $(\beta m/2\pi)^{2}$,
and \eqref{eq:Kgap} reproduces the curves. The plateau is a transient: by \eqref{eq:stretched} the
rate returns to $2\pi/\beta$, but only after times of order $(2\pi/\beta m)^{2}\beta/\pi$, some
$10^{3}\beta$ at $\lambda=0.3$, and in the meantime the complexity falls behind the free one by the
factor $\exp[-\frac{3}{2}(\pi\beta m^{2}t/2)^{1/3}]$. The interaction therefore leaves the
exponent intact and acts instead on the approach to it, which becomes one from below and algebraic
rather than exponential.

The oscillation of the contour holds the rate below $2\pi/\beta$ at most transiently: at $\lambda=0$ the
rate approaches its limit from above, except for the largest contour, whose period-two component keeps one sign over
hundreds of coefficients, so that the rate dips slightly below for a while and then recovers. It
is a period-two component of fixed sign that delays the growth, and only the mass supplies one permanently.

The scalar loop thus shows a clean division of roles between its two parameters. The contour acts on
when the growth begins: it removes the constant $\pi/2$ from $\beta b_{n}$ for any $L>0$, superposes an
oscillation of period $\Delta_{L}$ and amplitude $A_{L}$, and moves $t_{0}$, by much more than the interaction
does. The interaction acts on how the growth approaches its asymptotic rate: it opens a gap in $f$ equal to
the thermal mass, and with it a persistent staggering of the coefficients whose splitting is the gap, and
makes the rate approach the Maldacena-Shenker-Stanford value from below, and only algebraically. Neither
changes the exponent.

\section{The Maxwell loop}
\label{sec:maxwell}

The Maxwell loop, the magnetic flux through the contour, replaces the scalar by a gauge field and keeps
the theory free, and it shows that the operator alone can change how complexity approaches its
asymptotic growth. The flux is the abelian Wilson loop at leading order in its charge, and its square
is the leading order of the $SU(N)$ loop of Section~\ref{sec:sun}. It is also the circulation
of the gauge potential round the loop, which vanishes for a potential that is uniform across the loop: what
such a potential adds along one side it takes back along the opposite side, traversed in the opposite
direction. The potential of a quantum of low frequency, whose wavelength is long, is nearly uniform across
the loop, so the loop hardly responds to it, and the spectral density of the flux vanishes at zero
frequency for every size of the loop. We show that this makes the Lanczos
coefficients alternate, with an amplitude that decays only as $1/\ln n$, and the growth rate approach
$2\pi/\beta$ from below, an effect that in the scalar theory required an interaction. For the local
magnetic field we solve the chain and the late-time complexity in closed form.

We consider a free thermal Maxwell theory in 3+1 dimensions, with inverse temperature $\beta$.
Its Euclidean action is
\begin{equation*}
  S=\int_{0}^{\beta}\!d\tau\int\!d^{3}x\,\frac{1}{4}F_{\mu\nu}F_{\mu\nu},\qquad
  F_{\mu\nu}=\partial_{\mu}A_{\nu}-\partial_{\nu}A_{\mu},\qquad
  A_{\mu}(\tau,\vec{x})=A_{\mu}(\tau+\beta,\vec{x}).
\end{equation*}
In free Maxwell theory in Feynman gauge each Cartesian component of the gauge-field propagator is
the scalar one, $\langle
A_{i}(\tau,\vec{x})A_{j}(0,\vec{y})\rangle_{\beta}=\delta_{ij}D_{\beta}(\tau,|\vec{x}-\vec{y}|)$. On
the same square the operator is
\begin{equation}
\Phi_{\square}(\tau)=\oint_{C}A_{i}(\tau,\vec{x})\,dx^{i},\label{eq:Phisq}
\end{equation}
gauge invariant, since a gauge transformation shifts $A_{i}$ by a gradient, whose integral round a
closed curve vanishes, and equal to the magnetic flux through the loop. The contrast with Section
\ref{sec:scalar} is a single sign: there the two line elements entered through arc length
$d\ell\,d\ell'$, positive for every pair, whereas here they enter through the tangent vectors
$dx_{1}\!\cdot\!dx_{2}$, which for a square takes the values $+1$ on a common side, $-1$ on opposite
sides and $0$ at a corner. The three classes of pairs of Section~\ref{sec:scalar-op} are unchanged;
only their weights change, from $(4,8,4)$ to $(4,0,-4)$. Hence
\begin{equation}
\mathcal{C}_{A}(\tau)=\oint_{C}\!\!\oint_{C}dx_{1}\!\cdot\!dx_{2}\,D_{\beta}(\tau,r)=\int_{0}^{\sqrt{2}L}\!\!dr\,\rho_{A}(r)D_{\beta}(\tau,r),\label{eq:CA}
\end{equation}

\begin{equation}
\rho_{A}(r)=\begin{cases}
8(L-r), & 0<r<L,\\[2mm]
{\displaystyle -\frac{8r\bigl(L-\sqrt{r^{2}-L^{2}}\bigr)}{\sqrt{r^{2}-L^{2}}}}, & L<r<\sqrt{2}L,
\end{cases}\qquad\begin{aligned}\int\!\rho_{A} & =0,\\
\int\!\rho_{A}r^{2} & =-4L^{4},\\
\int\!\rho_{A}r^{4} & =-\tfrac{16}{3}L^{6}.
\end{aligned}
\label{eq:rhoA}
\end{equation}
The zeroth moment vanishes identically, because it equals $\bigl|\oint_{C}dx\bigr|^{2}$, and
$\oint_{C}dx=0$ says that a uniform potential has no circulation round the loop.

The zero belongs to the flux, which is linear in the field. The abelian Wilson loop of charge $q$,
$W_{q}=e^{iq\Phi_{\square}}$, contains every power of it, and since the free field is Gaussian its
connected autocorrelation is
\begin{equation}
  \bigl\langle W_{q}^{\dagger}(\tau)W_{q}(0)\bigr\rangle-\bigl|\langle W_{q}\rangle\bigr|^{2}
  =e^{-q^{2}\langle\Phi_{\square}^{2}\rangle}\Bigl[e^{q^{2}\mathcal{C}_{A}(\tau)}-1\Bigr],
  \label{eq:Wabelian}
\end{equation}
with $\mathcal{C}_{A}$ the correlator \eqref{eq:CA} of the flux; the divergent self-contraction is a
constant factor and drops out of the normalised correlator. The density of \eqref{eq:Wabelian} is the
sum of the convolution powers of that of the flux, which from the second on do not vanish at zero
frequency, and its first coefficient exceeds that of the flux, $b_{1}^{2}=b_{1,\Phi}^{2}\,x/(1-e^{-x})$
with $x=q^{2}\mathcal{C}_{A}(\beta/2)$. The zero, and the alternation and the approach from below that
follow from it, are therefore properties of the flux, the loop at leading order in $q$: an operator
that creates two quanta fills the zero, as the $SU(N)$ loop does already at its leading order
(Section~\ref{sec:sun-LO}).

\subsection{Correlator and spectral density}

The theory is free, so \eqref{eq:CA} is complete. It is most conveniently written not against
$\rho_{A}$ but in the parametrisation that produced it, in which the two surviving classes appear as
one integral over the separation along a side,
\begin{equation}
\mathcal{C}_{A}(\tau)=\frac{2}{\pi\beta}\int_{0}^{L}\!\!du\,(L-u)\left[\frac{1}{u}\frac{\sinh\frac{2\pi u}{\beta}}{\cosh\frac{2\pi u}{\beta}-\cos\frac{2\pi\tau}{\beta}}-\frac{1}{v}\frac{\sinh\frac{2\pi v}{\beta}}{\cosh\frac{2\pi v}{\beta}-\cos\frac{2\pi\tau}{\beta}}\right],\label{eq:CAu}
\end{equation}
with $v=\sqrt{u^{2}+L^{2}}$. This is exact for any loop size and any $\tau$, and is the form for
numerical work: the integrand is smooth on the whole interval, with no inverse square root, because
the opposite-side class is parametrised by $u$ rather than by $r$, and both brackets are finite at
$u=0$. At the midpoint the denominators become $\cosh(2\pi u/\beta)+\cos(2\pi\sigma/\beta)$ and
$\cosh(2\pi v/\beta)+\cos(2\pi\sigma/\beta)$, and the moments follow by expanding in $\sigma$ as in
Section \ref{sec:norm}. A closed form is also available, simpler than its scalar counterpart since
the corner class is absent,
\begin{equation}
\mathcal{C}_{A}(\tau)=\frac{1}{\pi^{2}}\sum_{n=-\infty}^{\infty}\left[\Sigma\bigl(a_{n}\bigr)-\Sigma\Bigl(\sqrt{a_{n}^{2}+L^{2}}\Bigr)\right],\qquad\Sigma(a)=\frac{2L}{a}\arctan\frac{L}{a}-\ln\Bigl(1+\frac{L^{2}}{a^{2}}\Bigr),\label{eq:CAimage}
\end{equation}
with $a_{n}=|\tau+n\beta|$. Since $\Sigma(a)=L^{2}/a^{2}-L^{4}/6a^{4}+O(a^{-6})$ the summand falls
as $L^{4}/a^{4}$ and the sum converges as $\sum n^{-4}$, two powers faster than the scalar analogue;
this is again the vanishing of the zeroth moment. It is used as a check rather than as the working
form.

Because $\int\rho_{A}=0$, the small-loop expansion starts at the second moment. Expanding
$D_{\beta}$ in $r$ and using
$\partial_{r}^{2}D_{\beta}|_{r=0}=-\tfrac{1}{3}\partial_{\tau}^{2}D_{0}$, which follows from
harmonicity, \eqref{eq:Dharm},
\begin{equation}
\mathcal{C}_{A}(\tau)=-2L^{4}\,\partial_{r}^{2}D_{\beta}\Big|_{r=0}+O\bigl(L^{6}\bigr)=\frac{2L^{4}}{3}\partial_{\tau}^{2}D_{0}(\tau)+O\bigl(L^{6}\bigr)=L^{4}G_{F}(\tau)+O\bigl(L^{6}\bigr).\label{eq:CAsmall}
\end{equation}
This is Stokes' theorem: for a small loop $\Phi_{\square}\simeq L^{2}B_{z}(\tau,\vec{0})$, so the
correlator is $L^{4}$ times the coincident-point magnetic two-point function,
$G_{F}(\tau)=\frac{2}{3}\partial_{\tau}^{2}D_{0}(\tau)$. In momentum space the
same statement is that the form factor
\begin{equation}
J_{i}(k)=\oint_{C}e^{i\vec{k}\cdot\vec{x}}dx_{i},\qquad\bigl|J(k)\bigr|^{2}=16\sin^{2}\frac{k_{x}L}{2}\sin^{2}\frac{k_{y}L}{2}\left(\frac{1}{k_{x}^{2}}+\frac{1}{k_{y}^{2}}\right)=L^{4}\bigl(k_{x}^{2}+k_{y}^{2}\bigr)+O\bigl(k^{4}\bigr)\label{eq:Jmaxwell}
\end{equation}
vanishes quadratically at the origin, where the scalar form factor tends to $16L^{2}$. Continued to
the midpoint, the normalised small-loop autocorrelation is
\begin{equation}
C_{\Phi}(t)=\frac{\mathcal{C}_{A}\bigl(\tfrac{\beta}{2}+it\bigr)}{\mathcal{C}_{A}\bigl(\tfrac{\beta}{2}\bigr)}=3\,\mathrm{sech}^{4}\frac{\pi t}{\beta}-2\,\mathrm{sech}^{2}\frac{\pi t}{\beta}=-\frac{1}{2}\frac{d^{2}}{du^{2}}\mathrm{sech}^{2}u\bigg|_{u=\pi t/\beta}:\label{eq:CPhi}
\end{equation}
the Maxwell loop correlator is the second derivative of the scalar one. By \eqref{eq:tail} this
raises the tail exponent from $a=1$ to $a=3$, so that the local magnetic operator has intercept
$3/2$ rather than $1/2$. Its chain is given exactly in Section~\ref{sec:maxwell-lanczos}, where we
also find that a loop of finite size lowers the intercept by three halves, to zero. The square of
\eqref{eq:CPhi} is the leading order of the small $SU(N)$ loop (Section~\ref{sec:sun-LO}).

The spectral density follows from the mode decomposition as in the scalar case, with the scalar form
factor replaced by the angular average of $|J|^{2}$,
\begin{equation}
\widehat{J}_{A}(k)=\bigl\langle|J(k)|^{2}\bigr\rangle_{\hat{k}}=\int_{0}^{\sqrt{2}L}\!\!dr\,\rho_{A}(r)\frac{\sin kr}{kr},\qquad f_{A}(\omega)=\frac{|\omega|\widehat{J}_{A}(|\omega|)}{8\pi^{2}\sinh(\beta|\omega|/2)},\label{eq:fA}
\end{equation}
the two expressions for $\widehat{J}_{A}$ agreeing because the angular average of
$e^{i\vec{k}\cdot\vec{r}}$ is $\sin(kr)/kr$ and the tangent-vector contraction is already absorbed
into $\rho_{A}$. Since $\widehat{J}_{A}(0)=0$ and $\widehat{J}_{A}$ starts at order $k^{2}$, the
density vanishes at zero frequency, which will make the coefficients alternate. The intercept is fixed
instead by the tail: for the local magnetic operator the power $k^{2}$ extends to all frequencies and
gives the intercept $3/2$, while for a loop of finite size the tail at $k\gg1/L$ is that of the scalar
loop.

\subsection{Lanczos coefficients and Krylov complexity}
\label{sec:maxwell-lanczos}

Our starting point is the correlator \eqref{eq:CAu} (as it stands, exact in the loop size; no
small-loop expansion is made, and the local magnetic operator \eqref{eq:CPhi} enters only as the
limit $L\to0$). The moments are the Euclidean derivatives of \eqref{eq:CAu} at $\tau=\beta/2$, taken
under the integral sign as in Section~\ref{sec:norm}. As for the scalar loop, we have also obtained
them from the spectral density \eqref{eq:fA} by the Stieltjes procedure, which extends the chain to
several hundred coefficients; the two routes share nothing but the geometry of the square and agree
to machine precision where they overlap. Maxwell theory has no coupling, so the side $L$ is the only
parameter. The density decays as $e^{-\beta|\omega|/2}$, the slope is $\pi/\beta$ as in
\eqref{eq:lambdaK}, and as for the scalar loop we display $\beta b_{n}-\pi n$.

The coefficients take the form
\begin{equation}
  \beta b_{n}=\pi n+A_{L}\cos\Bigl(\frac{2\pi n}{\Delta_{L}}+\varphi_{L}\Bigr)
  +(-1)^{n+1}s_{n},\qquad
  s_{n}\simeq\frac{\pi}{\ln 2n+\gamma_{E}+\xi_{L}},
  \label{eq:maxwell-anatomy}
\end{equation}
with $\Delta_{L}$ the period \eqref{eq:period}, $\gamma_{E}$ Euler's constant, and $s_{n}$ measured
in units of $1/\beta$, so that it is $\pi$ times the $s_{n}$ of \eqref{eq:altchain}. The first two
terms are those of the free scalar loop, \eqref{eq:anatomy} at $\lambda=0$, with the oscillation
reversed, $\varphi_{L}=\pi$; the third has no
counterpart there. We take them in turn.

\emph{There is no constant.} The large-$k$ tail of the form factor comes from pairs of nearby points
on a common side, which enter with $dx_{1}\!\cdot\!dx_{2}=+1$ and hence identically in the two
theories: $\rho_{A}(0)=\rho(0)=8L$ and $\widehat{J}_{A}(k)\to4\pi L/k$. By \eqref{eq:tail} the tail
exponent is $a=0$ for both loops, and the intercept vanishes for every contour. What differs is what
is removed. The local magnetic operator has $a=3$ and intercept $3/2$, so the contour lowers the
intercept by three halves, and not by the one half it removes from the scalar field.

\begin{figure}[htbp]
  \centering
  \includegraphics[width=\linewidth]{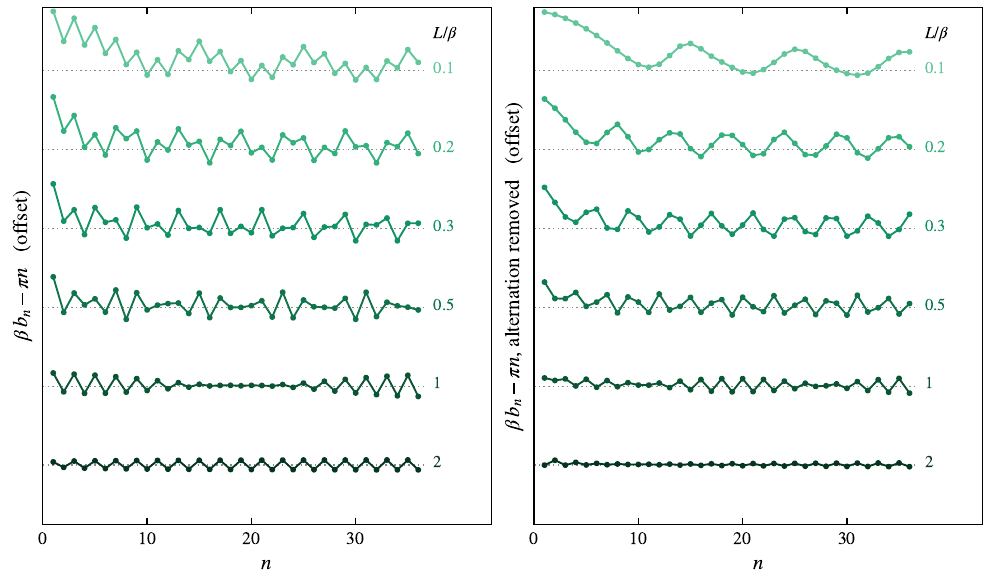}
  \caption{Lanczos coefficients of the Maxwell loop, traces offset vertically. Left:
  $\beta b_{n}-\pi n$ for six contours; the alternation of \eqref{eq:maxwell-anatomy}
  dominates at large $L$. Right: the same with the alternation removed,
  $\beta b^{g}_{n+1}-\pi n$ in the notation of \eqref{eq:christoffel}, which leaves the
  oscillation of the contour.}
  \label{fig:maxwell-lanczos}
\end{figure}

\begin{figure}[!tb]
  \centering
  \includegraphics[width=\linewidth]{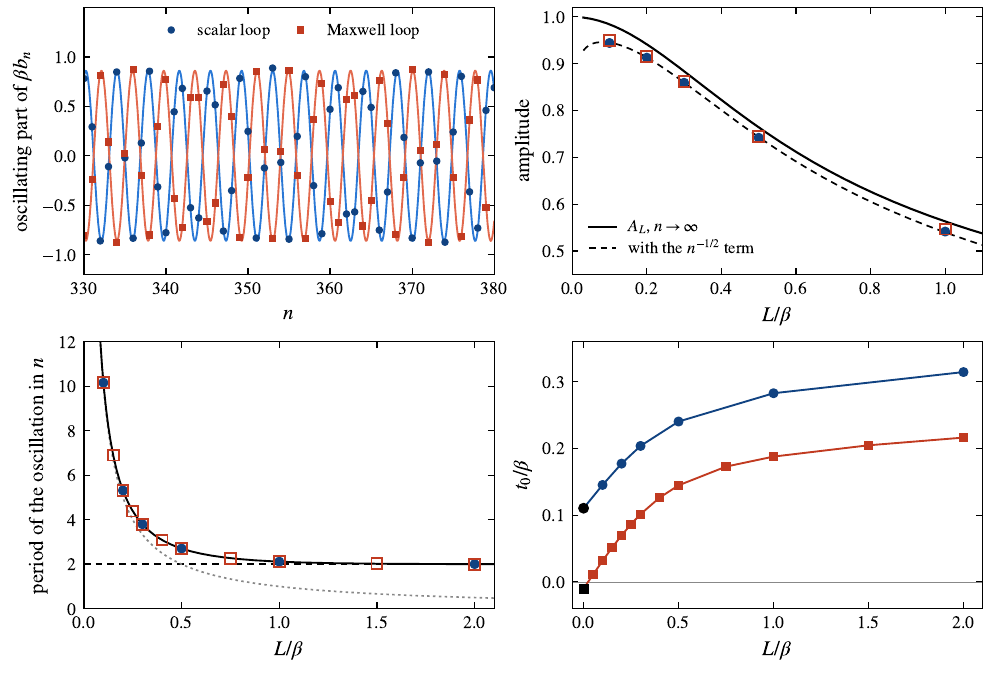}
  \caption{The imprint of the contour on the Maxwell loop (red squares), beside that on the scalar loop at
  $\lambda=0$ (blue circles). Top left: oscillating part of $\beta b_{n}$ (the coefficients minus $\pi n$ and a
  fitted smooth background) at $L=0.3\,\beta$, for the Maxwell loop with its alternation removed by
  \eqref{eq:christoffel}; the curves are $\pm A_{L}\cos(2n\,\mathrm{gd}(\pi L/\beta))$ with the correction of
  relative order $n^{-1/2}$. Top right: amplitude of the oscillation, fitted for $300\le n\le380$, with
  \eqref{eq:AL} (solid) and with its correction at $n=340$ (dashed). Bottom left: its period, with
  \eqref{eq:period} (solid), the small-contour limit $\beta/L$ (dotted) and the floor at two (dashed). Bottom
  right: the offset $t_{0}$ of the exponential growth of $K$, read at $t=1.1\,\beta$; the black symbols at
  $L=0$ are the local scalar field and the local magnetic field.}
  \label{fig:maxwell-contour}
\end{figure}

\emph{The oscillation is the scalar one, reversed.} The ripple of \eqref{eq:Jripple} comes from the
inverse square root of the density at $r=L$, which is carried by pairs on \emph{opposite} sides, and
by \eqref{eq:rhoA} these enter the Maxwell loop with $dx_{1}\!\cdot\!dx_{2}=-1$:
\begin{equation}
  \widehat{J}_{A}(k)=\frac{4\pi L}{k}
  -4\sqrt{2\pi L}\,\frac{\sin\bigl(kL+\pi/4\bigr)}{k^{3/2}}+O\bigl(k^{-2}\bigr).
  \label{eq:JrippleA}
\end{equation}
The echo of the contour is inverted and the coefficients follow it. By \eqref{eq:rippledb}, applied
to the chain of $g_{A}=f_{A}/\omega^{2}$ introduced below, which carries the same relative ripple, the
Maxwell loop oscillates as $-A_{L}\cos(2n\,\mathrm{gd}(\pi L/\beta))$: with the period
\eqref{eq:period} and the amplitude \eqref{eq:AL} of the scalar loop, in antiphase with it; for large
contours it beats slowly against the lattice, as there. Figure~\ref{fig:maxwell-lanczos} shows the
coefficients, and the oscillation alone; that of the scalar loop is in Fig.~\ref{fig:lanczos-L}, and
Fig.~\ref{fig:maxwell-contour} compares the two.

\emph{The alternation comes from the blindness to uniform potentials.} Because $\int\rho_{A}=0$ the form factor vanishes at
the origin and the spectral density vanishes quadratically there, $f_{A}=\omega^{2}g_{A}$ with
$g_{A}(0)$ finite and positive. For a symmetric measure, multiplication by $\omega^{2}$ exchanges
the even and odd parts of the orthogonal polynomials, and this fixes the coefficients of $f_{A}$ in
terms of those of $g_{A}$, which we denote $b^{g}_{n}$, exactly:
\begin{equation}
  b_{2k-1}=b^{g}_{2k}\sqrt{1+w_{k}^{-1}},\qquad
  b_{2k}=\frac{b^{g}_{2k+1}}{\sqrt{1+w_{k}^{-1}}},\qquad
  w_{k}=\frac{K_{2k}(0,0)}{p_{2k}(0)^{2}},
  \label{eq:christoffel}
\end{equation}
where $p_{n}$ are the orthonormal polynomials of $g_{A}$ and $K_{2k}(0,0)=\sum_{j<k}p_{2j}(0)^{2}$
is its Christoffel-Darboux kernel at $\omega=0$; equivalently $w_{1}=(b^{g}_{2}/b^{g}_{1})^{2}$ and
$w_{k+1}=(b^{g}_{2k+2}/b^{g}_{2k+1})^{2}(1+w_{k})$. The measure $g_{A}$ has no zero and its
coefficients do not alternate; \eqref{eq:christoffel} shifts them by one site, which raises the
intercept by one ($\pi$ in $\beta b_{n}$), and multiplies them alternately up and down. The
intercept of $g_{A}$ is $-1$, from its tail $\omega^{-2}e^{-\beta\omega/2}$, and that of $f_{A}$ is
therefore zero, as found above. Since $b^{g}_{n}$ grows as $\pi n/\beta$, $p_{2k}(0)^{2}$ falls as
$1/k$ while the kernel grows as $\ln k$, so that $w_{k}$ grows as $k\ln k$ and the alternation
decays as $1/\ln n$.

\begin{figure}[htbp]
  \centering
  \includegraphics[width=\linewidth]{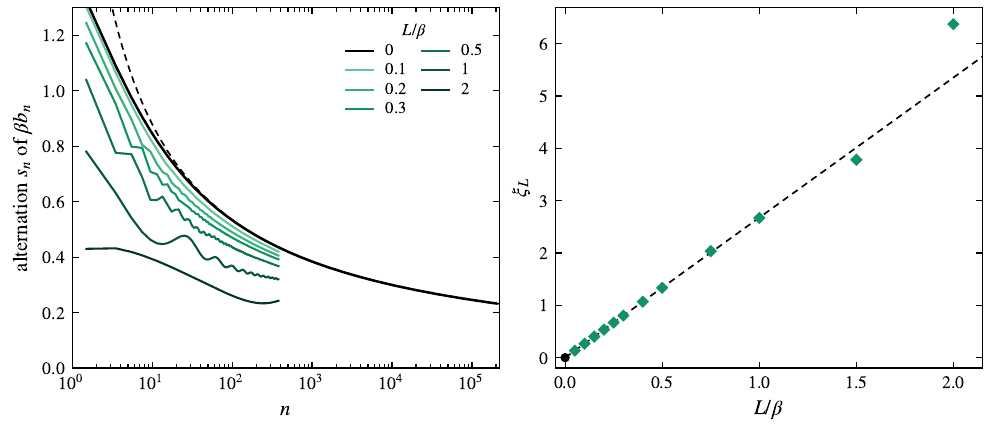}
  \caption{The alternation. Left: $s_{n}$, averaged over consecutive pairs, for the local
  magnetic operator (black) and for six contours, with the asymptotic form
  $\pi/(\ln2n+\gamma_{E})$ of \eqref{eq:localB-asym} (dashed). Right: the offset
  $\xi_{L}$ of \eqref{eq:maxwell-anatomy} against the size of the contour, with a linear
  fit (dashed).}
  \label{fig:maxwell-alternation}
\end{figure}

For the local magnetic operator everything is explicit. Its density $\omega^{3}/\sinh$ is
$\omega^{2}$ times that of the local scalar field, so that $b^{g}_{n}=(\pi/\beta)\sqrt{n(n+1)}$ and
$w_{k}=(2k+1)\sum_{j=0}^{k-1}(2j+1)^{-1}$, whence
\begin{equation}
  \beta b_{2k-1}=\pi\sqrt{2k(2k+1)\bigl(1+w_{k}^{-1}\bigr)},\qquad
  \beta b_{2k}=\pi\sqrt{\frac{(2k+1)(2k+2)}{1+w_{k}^{-1}}},
  \label{eq:localB}
\end{equation}
that is $\beta^{2}b_{n}^{2}/\pi^{2}=8,\,9,\,23,\,600/23,\dots$, and asymptotically
\begin{equation}
  \beta b_{n}=\pi\Bigl(n+\frac{3}{2}\Bigr)+(-1)^{n+1}\frac{\pi}{\ln 2n+\gamma_{E}}
  +O\bigl(n^{-1}\bigr).
  \label{eq:localB-asym}
\end{equation}
It is not the chain $(\pi/\beta)\sqrt{n(n+3)}$ of $\mathrm{sech}^{4}$, with which it shares only the
intercept $3/2$; the two differ already at $b_{1}$. For a contour of finite size $g_{A}$ departs
from the local density at $\omega\gtrsim1/L$, and the alternation keeps the form of
\eqref{eq:localB-asym} with an offset $\xi_{L}$ in the logarithm, which grows linearly with the size
of the contour (Fig.~\ref{fig:maxwell-alternation}). A larger contour therefore weakens the
alternation, its value at depth $n$ being that of the local operator at the greater depth
$e^{\xi_{L}}n$; for large contours, whose own oscillation is nearly of period two, the offset can
only be read off approximately.

For the local magnetic operator the Krylov wavefunction is explicit as well. On the even sites
\begin{equation}
  \varphi_{2j}(t)=\frac{1}{2\alpha^{2}\sqrt{j+1}}\,\frac{d^{2}}{dt^{2}}\tanh^{2j+2}(\alpha t),\qquad
  \alpha=\frac{\pi}{\beta},
  \label{eq:phiB}
\end{equation}
which for $j=0$ is \eqref{eq:CPhi}; it follows because the even orthogonal polynomials of
$\omega^{2}g$ are the kernel polynomials of $g$ at the origin (Appendix~\ref{app:chains-alt}). In the
continuum description of Section~\ref{sec:general-alt} the alternation \eqref{eq:localB-asym} is
$q/(\ln n+\mathrm{const})$ with $q=1$, for which the even sites feel no potential: they carry a wave
packet that moves rigidly in $\ln n$, and the odd sites trail it by a term of relative order
$1/\ln n$. This gives
\begin{equation}
  K(t)=e^{2\pi t/\beta}\Bigl[1+\frac{1}{2\,(2\pi t/\beta+\tfrac{3}{2}-\ln2)}+O\bigl(t^{-3}\bigr)\Bigr]-2,
  \label{eq:KB}
\end{equation}
which the exact evolution of the chain confirms to the order shown. The complexity of the local
magnetic operator thus tends to twice that of the local field, $K=2\sinh^{2}(\pi t/\beta)$, and its
growth rate approaches $2\pi/\beta$ from below, as $1-\tfrac{1}{2}(2\pi t/\beta)^{-2}$.

The alternation differs in one respect from the persistent staggering of the interacting scalar,
\eqref{eq:intercepts}. There the density vanishes on the whole interval $|\omega|<m$ and the alternation is
constant; here it vanishes at a single point and the alternation decays, but so slowly that over the range we
compute it is considerably larger than the one that the thermal mass produces at the couplings of
Section~\ref{sec:scalar-lanczos}, and its sign never changes, the odd branch lying above the even one. It is produced by the
closed contour, which gauge invariance requires, together with the linearity of the flux: a uniform potential
has no circulation round a closed curve, so the loop cannot emit or absorb a single quantum of vanishing
frequency, whereas the scalar loop, which adds up the field along the contour, can. For large contours, whose
oscillation has nearly the same wavenumber, the two beat, as the left panel of
Fig.~\ref{fig:maxwell-lanczos} shows at $L=\beta$; \eqref{eq:christoffel} separates them exactly.

\begin{figure}[htbp]
  \centering
  \includegraphics[width=\linewidth]{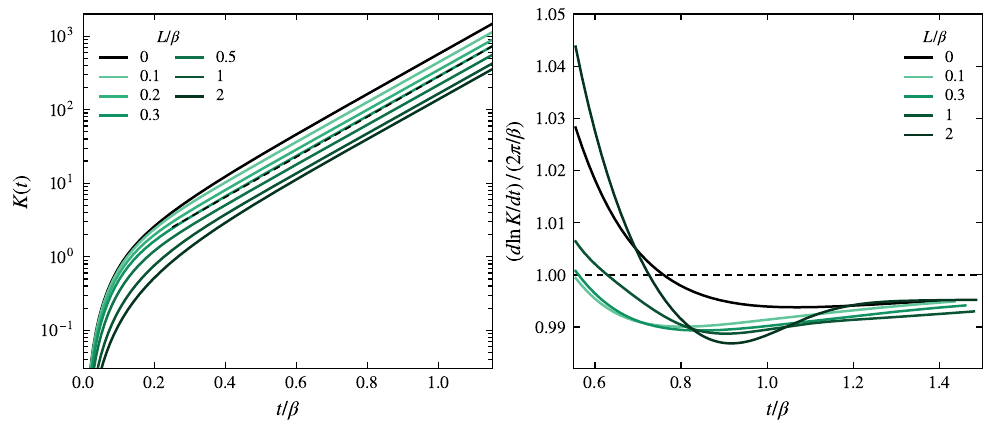}
  \caption{Krylov complexity of the Maxwell loop, for six contours and the local magnetic
  operator ($L=0$). Left: $K(t)$, with $e^{2\pi t/\beta}$ (dashed). Right: its growth rate
  $d\ln K/dt$ in units of $2\pi/\beta$; every chain settles below the bound (dashed) and
  approaches it as $t^{-2}$.}
  \label{fig:maxwell-krylov}
\end{figure}

To compute Krylov complexity we continue the chain of $g_{A}$ beyond the computed range by its linear
asymptotics and transform it by \eqref{eq:christoffel}, so that the alternation need not be fitted;
continuing instead with
the fitted form \eqref{eq:maxwell-anatomy} leaves $K$ unchanged on the scale of the figures. The
left panel of Fig.~\ref{fig:maxwell-krylov} shows the result.

As for the scalar loop, the contour displaces the curves without tilting them. $K$ decreases
monotonically with the size of the contour, which is to say that the offset $t_{0}$ in $K\simeq
e^{\lambda_{K}(t-t_{0})}$ grows with $L$, rising steeply for contours smaller than the thermal
length and levelling off beyond it, and tends to the local magnetic operator's value as $L\to0$
(bottom right panel of Fig.~\ref{fig:maxwell-contour}). Against the free scalar loop of the same size the
Maxwell loop is ahead, by an amount that hardly depends on $L$ and is about the same as the lead of
the local magnetic operator over the local field, which by \eqref{eq:KB} tends to
$(\beta/2\pi)\ln2\approx0.11\,\beta$. The lead is carried by the first coefficient:
$b_{1}^{2}$, the mean squared frequency, is several times larger for the Maxwell loop, whose form
factor suppresses long wavelengths ($\widehat{J}_{A}\propto k^{2}$ below $k\sim1/L$) while matching
the scalar one at short wavelengths.

The growth rate is where the Maxwell loop differs in kind (right panel of
Fig.~\ref{fig:maxwell-krylov}). Every chain settles \emph{below} $2\pi/\beta$ and stays there, the local
magnetic operator included, for which the chain \eqref{eq:localB} is exact and no continuation is involved at
all, whereas the free scalar loop and the local field, computed in the same way, approach the bound from
above, apart from the transient dip of the largest scalar loop (Section~\ref{sec:scalar-krylov}). The
mechanism is that of Section~\ref{sec:general-alt}. The alternation of \eqref{eq:maxwell-anatomy}
never changes sign, and in the continuum description of the chain it is a mass for the Krylov wavefront that
decays as $1/\ln n$, which delays the front without slowing it: by \eqref{eq:Kzero} the rate differs from
$2\pi/\beta$ by a deficit that falls as $t^{-2}$, with constants that depend on the contour and are those of
\eqref{eq:KB} for the local operator (right panel of Fig.~\ref{fig:rate}). The Maxwell loop thus approaches
the bound from below although it is free: a zero of $f$ at $\omega=0$ suffices, and here it is imposed by the
closed contour of an operator linear in the field rather than by an interaction.

The contour thus acts on the Maxwell loop much as on the scalar one. It removes the intercept, three times
larger here, superposes the same oscillation with the opposite sign, and delays the growth, the more so the
larger it is, while leaving the Maxwell loop ahead of the scalar one by a nearly constant margin. What is
particular to the flux is its blindness to uniform potentials, which makes the coefficients alternate and the
growth rate approach $2\pi/\beta$ from below.

\section{The $SU(N)$ Wilson loop}
\label{sec:sun}

We now turn to the case that motivates the study, the Wilson loop of a non-abelian gauge theory. Two things change compared with
the scalar and Maxwell loops of the previous sections. The gluons interact already at tree
level, through their cubic and quartic couplings. And the operator is no longer linear in the
field: the gauge-invariant object, the trace of the holonomy, contains every power of the
field, so that even the leading term of its correlator is a four-point function.

We concentrate on loops that are small compared with the thermal wavelength, return to loops of finite
size at leading order in Section~\ref{sec:sun-finite}, and end with a diagnostic of deconfinement that
these results suggest (Section~\ref{sec:sun-deconf}). In the small-loop limit the
Wilson loop becomes a local operator built from two field strengths, and its correlator can be
computed systematically in the coupling. We carry the calculation to order $g^{6}$, the first
order at which the gluons interact, and follow its effect on the Lanczos coefficients and on
Krylov complexity. We find that the interaction plays the reverse of its role in the scalar theory.
The thermal mass, which dominated the scalar loop, cancels in this correlator at this order; what
remains of the interaction raises the first Lanczos coefficient, so that the complexity begins its
exponential growth earlier. Even a small loop remembers its plane, which gives its vacuum logarithm
the coefficient $-1/6$, a near cancellation between the trace anomaly and an operator with the
symmetries of the Weyl tensor. Of the
diagrams that contribute at this order we work out the self-energy in the text
(Section~\ref{sec:sun-B}): it is the one diagram fixed by the gluon two-point function and the most
familiar, and it shows how a diagram splits into a vacuum logarithm and thermal terms. The others,
among them the kite, which is the largest and the most difficult, are evaluated in
Appendix~\ref{app:sun-diagrams}, and the numerical methods are described in
Appendix~\ref{app:sun-numerics}.

\subsection{Set-up and leading order}
\label{sec:sun-LO}

We consider pure $SU(N)$ Yang-Mills theory in four Euclidean dimensions at temperature
$T=1/\beta$, with the action
\begin{equation}
  S=\int_{0}^{\beta}\!d\tau\int\!d^{3}x\,\Bigl[\frac{1}{4}F^{a}_{\mu\nu}F^{a}_{\mu\nu}
  +\frac{1}{2}\bigl(\partial_{\mu}A^{a}_{\mu}\bigr)^{2}+\partial_{\mu}\bar{c}^{a}D^{ab}_{\mu}c^{b}\Bigr],\qquad
  F^{a}_{\mu\nu}=\partial_{\mu}A^{a}_{\nu}-\partial_{\nu}A^{a}_{\mu}+gf^{abc}A^{b}_{\mu}A^{c}_{\nu},
  \label{eq:YMaction}
\end{equation}
in Feynman gauge, and write $d_{A}=N^{2}-1$ for the dimension of the adjoint representation and
$C_{A}=N$ for its Casimir. By $g$ we mean the $\overline{\rm MS}$ coupling at the thermal scale,
$g\equiv g(2\pi T)$. We have in mind temperatures far above the deconfinement transition, where
the plasma is weakly coupled at the hard scale $\pi T$. This is the scale our correlators probe,
since the two operators sit at the same point of space and are separated by at most half of the
thermal circle. The softer scales, the Debye scale $gT$ and the magnetic scale $g^{2}T$ at which
perturbation theory breaks down \cite{Linde:1980ts}, enter only at higher orders, through the
resummation of the static Matsubara mode \cite{Laine:2016hma}.

In Feynman gauge every component of the free gluon propagator is $\delta^{ab}\delta_{\mu\nu}$
times the massless thermal propagator $D_{\beta}(\tau,r)$ of \eqref{eq:Dbeta}. At coincident
spatial points we need
\begin{equation}
  D_{0}(\tau)=D_{\beta}(\tau,0)=\frac{1}{4\beta^{2}\sin^{2}(\pi\tau/\beta)},\qquad
  G_{F}(\tau)=\frac{2}{3}\,\partial_{\tau}^{2}D_{0}(\tau)=16\pi^{2}D_{0}^{2}-\frac{8\pi^{2}}{3\beta^{2}}\,D_{0}.
  \label{eq:D0GF}
\end{equation}
The second, the function that governs the small Maxwell loop of Section~\ref{sec:maxwell}, is the free
correlator of one component of the magnetic field,
$\langle F^{a}_{xy}(\tau,\vec{0})F^{b}_{xy}(0,\vec{0})\rangle=\delta^{ab}G_{F}(\tau)$.

For a closed curve $C$ in the time slice $\tau$ the Wilson loop \cite{Wilson1974} is
\begin{equation}
  W_{C}(\tau)=\frac{1}{d_{R}}\,\mathrm{tr}_{R}\,\mathcal{P}\exp\Bigl(ig\oint_{C}A^{a}_{i}(\tau,\vec{x})\,T^{a}dx^{i}\Bigr),
  \label{eq:WC}
\end{equation}
with generators $T^{a}$ in a representation $R$ of dimension $d_{R}$ and quadratic Casimir
$C_{R}$, which for the fundamental representation is $C_{F}=(N^{2}-1)/2N$. As for the other
operators, $C$ is a square of side $L$. Since $W_{C}$ is not Hermitian, the autocorrelation
function that enters the Krylov construction of Section~\ref{sec:norm} is
\begin{equation}
  \mathcal{C}_{W}(\tau)=\bigl\langle W_{C}^{\dagger}(\tau)\,W_{C}(0)\bigr\rangle-\bigl|\langle W_{C}\rangle\bigr|^{2}.
  \label{eq:CW}
\end{equation}
Charge conjugation, a symmetry of the theory, exchanges $W_{C}$ and $W_{C}^{\dagger}$, so that
$\mathcal{C}_{W}(\beta-\tau)=\mathcal{C}_{W}(\tau)$ and the density is even. Expanding the exponential, $W_{C}=1+W^{(1)}+W^{(2)}+\dots$ with $W^{(k)}$ of order $g^{k}$, the
linear term vanishes because the generators are traceless, and for any contour
\begin{equation}
  W^{(2)}=-\frac{g^{2}C_{R}}{2d_{A}}\,\Phi^{a}\Phi^{a},\qquad\Phi^{a}=\oint_{C}A^{a}_{i}\,dx^{i}.
  \label{eq:W2}
\end{equation}
The colour factor is symmetric, so path ordering plays no role at this order. The correlator
therefore begins at order $g^{4}$, with the exchange of two gluons in a colour singlet, and at
that order the $SU(N)$ loop is simply the square of the Maxwell loop. Beyond it, the operator
contributes higher powers of the field and the gluons interact.

When the loop is small, $L\ll\beta$, the holonomy can be expanded about the centre of the
square. To leading order it is $\exp(igL^{2}F_{xy})$, and
\begin{equation}
  W_{C}-1=-\frac{g^{2}C_{R}}{2d_{A}}\,L^{4}F^{a}_{xy}F^{a}_{xy}+\dots,
  \label{eq:Wsmall}
\end{equation}
with corrections suppressed by powers of $L/\beta$. At weak coupling the loop is then also small
compared with the magnetic length $1/g^{2}T$.

The field strength in \eqref{eq:Wsmall} is the full non-abelian one, commutator term included.
Counted in powers of the gauge field the commutator belongs to the next order, but counted in
powers of the loop size it is of the same order as the abelian part, and without it the operator
would not be gauge invariant. Writing $F^{a}_{xy}=F^{a}_{0,xy}+gF^{a}_{1,xy}$, with $F_{0}$ the
abelian part and $F^{a}_{1,xy}=f^{abc}A^{b}_{x}A^{c}_{y}$,
\begin{equation}
  F^{a}_{xy}F^{a}_{xy}=O_{0}+gO_{1}+g^{2}O_{2},\qquad
  O_{0}=F_{0}F_{0},\quad O_{1}=2F_{0}F_{1},\quad O_{2}=F_{1}F_{1}.
  \label{eq:O012}
\end{equation}
At this order in $L$ the operator is Hermitian and
\begin{equation}
  \mathcal{C}_{W}(\tau)=\Bigl(\frac{g^{2}C_{R}L^{4}}{2d_{A}}\Bigr)^{2}\mathfrak{G}(\tau),\qquad
  \mathfrak{G}(\tau)=\bigl\langle F^{a}_{xy}F^{a}_{xy}(\tau,\vec{0})\,F^{b}_{xy}F^{b}_{xy}(0,\vec{0})\bigr\rangle_{c}.
  \label{eq:Gsmall}
\end{equation}
The prefactor drops out of the Lanczos coefficients, and the size of the loop with it: in this
limit the Wilson loop is a local operator of dimension four, a single component of
$F_{\mu\nu}F_{\rho\sigma}$, and its chain depends on the coupling alone. For a loop of finite size
this local chain is only the beginning of the true one, since the extent of the loop takes over
once the coefficients probe separations comparable with $L$, for $n$ of order $\beta/L$, which is
the period \eqref{eq:period} of the oscillation that a small contour imprints on the chains of the
scalar and Maxwell loops (Section~\ref{sec:sun-finite}). We write
$\mathfrak{G}=\mathfrak{G}_{0}+g^{2}\mathfrak{G}_{1}+\dots$, where at finite temperature the omitted
terms may include odd powers of $g$ from the soft scales.

At order $g^{4}$ only $O_{0}$ contributes. Its correlator consists of two free magnetic
exchanges, each field strength at $\tau$ can be paired with either one at $0$, and the colour sum
gives $d_{A}$:
\begin{equation}
  \mathfrak{G}_{0}(\tau)=2d_{A}\,G_{F}(\tau)^{2}.
  \label{eq:G0}
\end{equation}
On the line $\tau=\beta/2+it$ this is
\begin{equation}
  C_{0}(t)\equiv\frac{\mathfrak{G}_{0}(\beta/2+it)}{\mathfrak{G}_{0}(\beta/2)}
  =\Bigl[3\,\mathrm{sech}^{4}\frac{\pi t}{\beta}-2\,\mathrm{sech}^{2}\frac{\pi t}{\beta}\Bigr]^{2},
  \label{eq:C0sun}
\end{equation}
the square of the autocorrelation \eqref{eq:CPhi} of the local magnetic field, and the spectral
density is the convolution of two magnetic densities,
\begin{equation}
  f_{0}=f_{B}*f_{B},\qquad f_{B}(\omega)\propto\frac{\omega^{3}}{\sinh(\beta\omega/2)}.
  \label{eq:f0}
\end{equation}
Two properties of the chain follow. The tail of $f_{0}$ is $\omega^{7}e^{-\beta\omega/2}$, so that
by \eqref{eq:tail}
\begin{equation}
  \beta b_{n}=\pi n+\frac{7\pi}{2}+O\bigl(n^{-1}\bigr),
  \label{eq:LOasym}
\end{equation}
with the universal slope and $\lambda_{K}=2\pi/\beta$. And $f_{0}$ does not vanish at the origin.
The density of a single magnetic field vanishes quadratically there, which for the Maxwell loop
produced an alternation of the Lanczos coefficients that decays only logarithmically. A colour
singlet needs two gluons, and when one is absorbed from the plasma and the other emitted the net
energy can be arbitrarily small. This is a property of the two quanta, not of the non-abelian theory:
in free Maxwell theory the operator $\Phi_{\square}^{2}-\langle\Phi_{\square}^{2}\rangle$ has the connected
correlator $2\mathcal{C}_{A}^{2}$ and hence the same chain, for any contour (Section~\ref{sec:sun-finite}),
so that the Yang-Mills dynamics enters through the correction of order $g^{6}$. The leading-order
chain still has a small period-two component,
which changes sign after the first fifteen or so coefficients and then dies away. This chain, and
the complexity that follows from it, are drawn in black in the figures below and serve as the
reference for the effect of the interaction.

\subsection{The correction of order $g^{6}$}
\label{sec:sun-g6}
\label{sec:sun-vaclog}

\begin{figure}[htbp]
  \centering
  \includegraphics[width=0.86\linewidth]{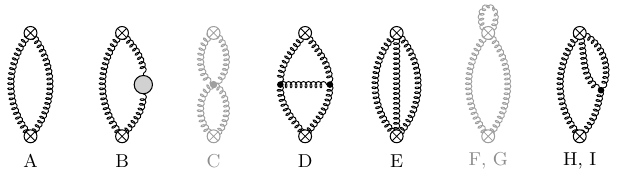}
  \caption{The connected correlator \eqref{eq:Gsmall} of the small loop through order $g^{6}$.
  Crossed circles are the insertions of $F^{a}_{xy}F^{a}_{xy}$ at imaginary times $\tau$ and $0$
  and at the same spatial point, curly lines are free gluon propagators, dots are vertices of
  the action, and the shaded blob is the one-loop self-energy (gluon loop, ghost loop and
  tadpole). A is the leading order, \eqref{eq:G0}. In E, F and H the upper operator supplies
  three, four and three gluon fields, through the commutator term of $F$. G and I are the
  mirror images of F and H. The classes drawn in grey, C and F, G, vanish identically when the
  two operators sit at the same point.}
  \label{fig:sunsmall-diagrams}
\end{figure}

The corrections of relative order $g^{2}$ fall into the classes of
Fig.~\ref{fig:sunsmall-diagrams}. They differ in whether they keep the structure of the leading
order, the independent exchange of two gluons. The self-energy (B) does: one of the two gluons is
dressed by the one-loop self-energy, so that B is \eqref{eq:G0} with one free correlator $G_{F}$
replaced by its first-order correction, and it is fixed by the gluon two-point function alone. None of
the others reduces to the two-point function. In the kite (D) the two gluons interact by exchanging a
third through two cubic vertices, and in C they meet at the four-gluon vertex. In the remaining
classes the operator itself supplies further gluons, through the commutator term of the field
strength: at both operators, $\langle O_{1}O_{1}\rangle$ (E); at one operator, together with a cubic
vertex of the action (H, and its mirror image I); or squared, against the abelian part of the other
operator, $\langle O_{2}O_{0}\rangle$ (F and G). B, C and D thus come from the interactions of the
gluons, and E, F, G, H and I from the non-abelian structure of the operator. Every Wick contraction at
this order falls into one of these classes (Appendix~\ref{app:sun-diagrams}), and all of them carry
the colour factor $C_{A}d_{A}=Nd_{A}$, so that the correction relative to \eqref{eq:G0} is a series in
$g^{2}N$.

Three classes vanish, for a reason that also simplifies the others. Every diagram is built from
the free correlator of $F_{0,xy}$ at one of the operators with the gauge field elsewhere. For the
operator at the origin and a field at $u=(s,\vec{u})$,
\begin{equation}
  \bigl\langle F^{a}_{0,xy}(0)\,A^{b}_{\mu}(u)\bigr\rangle=-\delta^{ab}\,\phi(s,\rho)\,\varepsilon_{\mu}(u),\qquad
  \phi=\frac{1}{\rho}\,\partial_{\rho}D_{\beta}(s,\rho),\qquad
  \varepsilon(u)=(0,-u_{y},u_{x},0),
  \label{eq:Kvec}
\end{equation}
with $\rho=|\vec{u}|$ and components ordered as $(\tau,x,y,z)$. For the operator at
$x=(\tau,\vec{0})$ the same formula holds with $s\to s-\tau$ and with the same vector
$\varepsilon(u)$, the generator of rotations in the $xy$-plane at $u$, because the two operators sit
at the same point of space and differ only in time. Two lines that run from the two operators to a
common vertex are therefore parallel. The contact term contains the Gram determinant of two such
pairs and vanishes, and F and G need the correlator of the gauge field with $F_{0,xy}$ at zero
spatial separation, which is odd under a reflection of the plane (Appendix~\ref{app:sun-simple}).

The surviving diagrams are ultraviolet divergent and individually depend on the gauge. At this
order the divergences, and with them the dependence on the renormalisation scale, are proportional
to the leading-order correlator. The counterterms of $F_{xy}F_{xy}$ are again bilinear in the field
strength, up to operators that vanish by the equations of motion or are BRST exact and do not
contribute at separated points, and at coincident spatial points every free correlator of two field
strengths is a multiple of $G_{F}$, because $\partial_{i}\partial_{j}D_{\beta}=-\frac{1}{3}\delta_{ij}\partial_{\tau}^{2}D_{\beta}$
at $r=0$. The same holds for the finite parts of the matching of the small loop onto operators of
dimension four, which may differ between the parts of \eqref{eq:irreps} below, while the perimeter and
cusp renormalisation of the loop multiplies the whole operator. A term $\lambda\,\mathfrak{G}_{0}$ in
$\mathfrak{G}_{1}$ only changes the normalisation of the
operator, and it does not reach the Lanczos coefficients (Section~\ref{sec:sun-method}); we write
``mod $\mathfrak{G}_{0}$'' where such terms have been dropped, and in particular the ultraviolet
subtractions are arbitrary. The gauge dependence is not of this form, but it cancels in the sum
(Appendix~\ref{app:sun-gauge}). What the chain sees of the correction is therefore the ratio
\begin{equation}
  r(\tau)=\frac{\mathfrak{G}_{1}(\tau)}{\mathfrak{G}_{0}(\tau)},
  \label{eq:rdef}
\end{equation}
up to an additive constant. It has a vacuum part, which controls short distances and hence the
asymptotics of the chain, and a thermal part. We first determine the vacuum part, from the
decomposition of the operator under rotations. Section~\ref{sec:sun-B} then works out the self-energy
and diagram E, and Section~\ref{sec:sun-thermal} assembles the thermal part.

At zero temperature the only scale is the separation. At leading order the operator has
dimension four and $\mathfrak{G}_{0}\propto\tau^{-8}$; for an operator of definite dimension
$4+\gamma$ the interaction would turn this into $\mu^{-2\gamma}\tau^{-8-2\gamma}$, which at fixed order
appears as a logarithm. We write the first-order result as
\begin{equation}
  \mathfrak{G}=\mathfrak{G}_{0}\Bigl[1+c\,\frac{g^{2}N}{4\pi^{2}}\ln\mu\tau+\mathrm{const}+O(g^{4})\Bigr],
  \label{eq:vaclog}
\end{equation}
where for an eigen-operator $c=-8\pi^{2}\gamma/g^{2}N$. The index $c$ is all that the vacuum part
of the correction contributes to the asymptotics of the chain.

A first guess comes from $F^{2}=F^{a}_{\mu\nu}F^{a}_{\mu\nu}$. Up to normalisation, $g^{2}F^{2}$ is
the trace of the energy-momentum tensor and is not renormalised at one loop, so its correlator
depends on $\tau$ only through the running coupling,
$\langle g^{2}F^{2}(\tau)\,g^{2}F^{2}(0)\rangle\propto g^{4}(1/\tau)/\tau^{8}$. With
$g^{2}(1/\tau)=g^{2}(\mu)\,[1+(b_{0}g^{2}/8\pi^{2})\ln\mu\tau]$ and $b_{0}=11N/3$ this is
\eqref{eq:vaclog} with $c=b_{0}/N=11/3$. The small loop enters as $g^{2}F_{xy}F_{xy}$, and if it
behaved like $g^{2}F^{2}$ it would have $c=11/3$ as well.

It does not, because $F_{xy}F_{xy}$ is a single component of $F_{\mu\nu}F_{\rho\sigma}$ and not a
scalar under rotations of Euclidean space. The product $F^{a}_{\mu\nu}F^{a}_{\rho\sigma}$ has the
symmetries of a Riemann tensor, apart from a totally antisymmetric part proportional to
$F\tilde{F}$, and decomposes like one: into the scalar $F^{2}$, the traceless energy-momentum
tensor $\Theta_{\mu\nu}=F^{a}_{\mu\lambda}F^{a}_{\nu\lambda}-\frac{1}{4}\delta_{\mu\nu}F^{2}$, and a part
$\mathcal{W}_{\mu\nu\rho\sigma}$ with the symmetries of the Weyl tensor. For the
component measured by the loop
\begin{equation}
  F^{a}_{xy}F^{a}_{xy}=\frac{1}{12}\,F^{2}+\frac{1}{2}\bigl(\Theta_{xx}+\Theta_{yy}\bigr)+\mathcal{W}_{xyxy}.
  \label{eq:irreps}
\end{equation}
The three operators on the right have different scaling dimensions, so $F_{xy}F_{xy}$ has no
anomalous dimension of its own, and its correlator is a mixture of three power laws.

Rotation symmetry fixes the mixture. At leading order the theory is free and conformal, operators
in different representations of the rotation group have no two-point function with each other, and the free correlator of
\eqref{eq:irreps} is the sum of three separate correlators, in proportions $1/6$ from $F^{2}$, $1/2$
from $\Theta$ and $1/3$ from $\mathcal{W}$. Each part is renormalised on its own, so at first order
the logarithms add with the same weights. For $F^{2}$ we have $c=11/3$. The energy-momentum
tensor is conserved and not renormalised, and its trace is the $F^{2}$ part already accounted for, so
its traceless part has $c=0$. The operator $\mathcal{W}$ counts
linearly polarised gluons, and its one-loop anomalous dimension is known from the second moment of
the gluon helicity-flip splitting function \cite{Jaffe:1989xy,Hoodbhoy:1998vm}; it corresponds to
$c=-7/3$. Altogether
\begin{equation}
  c=\frac{1}{6}\cdot\frac{11}{3}+\frac{1}{2}\cdot0-\frac{1}{3}\cdot\frac{7}{3}=-\frac{1}{6}.
  \label{eq:cvac}
\end{equation}
The large positive index of the trace-anomaly part is almost exactly compensated by the negative
index of the Weyl-type part. Other combinations of field strengths come out differently: the whole
magnetic energy $B^{2}$ has no Weyl-type part and $c=11/6$, and $\Theta_{\tau\tau}$ has no logarithm at
all. The diagrams agree with \eqref{eq:cvac}: in Feynman gauge the self-energy gives $5/3$
(Section~\ref{sec:sun-B}), the commutator-vertex diagrams $-3$ and the kite $7/6$
(Appendix~\ref{app:sun-diagrams}). We have also checked the
indices of the irreducible parts by computing their one-loop mixing in a background field
(Appendix~\ref{app:sun-vac}).

At first order the logarithm changes the short-distance singularity from $\tau^{-8}$ to
$\tau^{-8+\epsilon}$, with $\epsilon=cg^{2}N/4\pi^{2}$, and the tail of the spectral density from
$\omega^{7}e^{-\beta\omega/2}$ to $\omega^{7-\epsilon}e^{-\beta\omega/2}$. By \eqref{eq:tail} the intercept
moves by $-\pi\epsilon/2$, so the first-order correction to the coefficients tends to a constant,
\begin{equation}
  \beta\bigl(b_{n}-b_{n}^{(0)}\bigr)\;\longrightarrow\;-\frac{c\,g^{2}N}{8\pi}=\frac{g^{2}N}{48\pi},
  \qquad n\to\infty,
  \label{eq:vacshift}
\end{equation}
where $b_{n}^{(0)}$ are the leading-order coefficients. The shift is small and upwards, and the slope,
with it $\lambda_{K}$, is untouched.

This is a statement about first order, not the large-$n$ limit at fixed coupling, because the
cancellation behind the small value of $c$ does not survive at the next order. At
leading-logarithmic order each irreducible part runs with its own power of the coupling,
\begin{equation}
  \mathfrak{G}=\mathfrak{G}_{0}\sum_{i}w_{i}\Bigl[\frac{g^{2}(1/\tau)}{g^{2}(\mu)}\Bigr]^{2Nc_{i}/b_{0}},\qquad
  w_{i}=\Bigl(\frac{1}{6},\frac{1}{2},\frac{1}{3}\Bigr),\quad c_{i}=\Bigl(\frac{11}{3},0,-\frac{7}{3}\Bigr),
  \label{eq:vacLL}
\end{equation}
with exponents $2$, $0$ and $-14/11$. In units of $y=(b_{0}g^{2}/8\pi^{2})\ln\mu\tau$ the
first-order coefficient is $-1/11$, but the coefficient of $y^{2}$ is about six times larger. The
$n$-th coefficient probes frequencies of order $2\pi n/\beta$, so the second-order term takes over
once $(b_{0}g^{2}/8\pi^{2})\ln n$ exceeds about a sixth: within the first ten coefficients for
$g^{2}N\approx2$, and only far beyond the computed range for $g^{2}N\approx0.5$. Within that range
the Weyl-type part gains weight as $n$ grows, the effective index moves from $-1/6$ towards $-7/3$,
and the upward shift of the deep coefficients grows (right panel of Fig.~\ref{fig:sunsmall-lanczos}).
As $n\to\infty$ at fixed coupling the tail of the density becomes a power of $\omega$ times powers
of $\ln\omega$, and \eqref{eq:tail}, applied to the slowly varying local exponent, gives an intercept
shift proportional to $g^{2}(2\pi n/\beta)$, which vanishes logarithmically. The slope, and
$\lambda_{K}$, are unaffected at every order.

\subsection{The self-energy and diagram E}
\label{sec:sun-B}

The self-energy B is the one diagram of order $g^{6}$ that the gluon two-point function determines,
and the most familiar one. We work it out in full. The calculation is short, and it shows the three
kinds of term that every diagram produces: a vacuum logarithm, a thermal term of order $T^{2}$ at short
distance, and a remainder that falls off faster. We then evaluate E, the simplest of the diagrams that
do not reduce to the two-point function.

Only one of the two exchanged gluons is dressed, and it may be either, so that
\begin{equation}
  \mathfrak{G}_{1}^{\rm B}=4d_{A}\,G_{F}\,\delta G_{F},
  \label{eq:Bfactor}
\end{equation}
where $g^{2}\delta G_{F}$ is the first-order change of the magnetic correlator $G_{F}$ of a single
gluon; a multiple of $G_{F}$ in $\delta G_{F}$ is leading-order shape. The polarisation of $F_{xy}$,
$p_{x}\delta_{iy}-p_{y}\delta_{ix}$, is orthogonal both to the momentum and to the time direction, so
that of the self-energy $g^{2}\Pi_{\mu\nu}$ only its magnetic part $\Pi_{T}$ contributes,
\begin{equation}
  \delta G_{F}(\tau)=-T\sum_{m}\int\!\frac{d^{3}p}{(2\pi)^{3}}\;e^{i\omega_{m}\tau}\,
  \frac{p_{x}^{2}+p_{y}^{2}}{P^{4}}\,\Pi_{T}(P),\qquad P=(\omega_{m},\vec{p}).
  \label{eq:dGFmom}
\end{equation}
At one loop, with $Q=(\omega_{l},\vec{q})$,
\begin{equation}
  \Pi_{T}(P)=-2N\,T\sum_{l}\int\!\frac{d^{3}q}{(2\pi)^{3}}
  \biggl[\frac{|\hat{p}\times\vec{q}|^{2}+P^{2}}{Q^{2}(Q+P)^{2}}-\frac{1}{Q^{2}}\biggr].
  \label{eq:PiT}
\end{equation}
It is the sum of the gluon loop, the ghost loop and the tadpole, projected on a transverse
polarisation; the last term collects the contributions with a single propagator. Three properties
check the normalisation: the ultraviolet divergence of
the vacuum part has the coefficient $5/3$ of the gluon field renormalisation in Feynman gauge, the
static magnetic self-energy $\Pi_{T}(0,\vec{p}\to0)$ vanishes, and the electric component of the same
loops gives the Debye mass $m_{D}^{2}=g^{2}NT^{2}/3$.

After renormalisation the vacuum part of \eqref{eq:PiT} is
$\Pi_{T}^{\rm vac}=\frac{5}{3}\,(N/16\pi^{2})\,P^{2}\ln(P^{2}/\mu^{2})$, up to a multiple of $P^{2}$ that
only adds leading-order shape. In \eqref{eq:dGFmom} the logarithm of the momentum becomes a logarithm
of the distance, and the sum over Matsubara modes a sum over thermal images:
\begin{equation}
  \delta G_{F}^{\rm vac}(\tau)=\frac{5}{3}\,\frac{N}{16\pi^{4}}\sum_{n\in\mathbb{Z}}
  \frac{\ln\bigl[(\tau+n\beta)^{2}\bigr]}{(\tau+n\beta)^{4}}\qquad\bigl(\mathrm{mod}\ G_{F}\bigr).
  \label{eq:Bvac}
\end{equation}
At short distance $G_{F}\to1/\pi^{2}\tau^{4}$, and the ratio \eqref{eq:rdef} becomes
$r^{\rm B}=2\,\delta G_{F}/G_{F}\to\frac{5}{3}\,(N/4\pi^{2})\ln\mu\tau$: the self-energy contributes
$c_{B}=5/3$ to the index of \eqref{eq:vaclog}. This is the familiar coefficient of the one-loop gluon
self-energy in Feynman gauge.

The thermal part of \eqref{eq:PiT} does not fall off at large momentum. Where the line with momentum
$Q+P$ is soft, the other line carries the large momentum, its propagator cancels the factor $P^{2}$ in
the numerator, and what is left is the thermal part of $\int1/(Q+P)^{2}$; where the line with
momentum $Q$ is soft, the first term cancels against the last. Hence, in every direction,
\begin{equation}
  \Pi_{T}^{\rm th}(P)\;\longrightarrow\;\hat{m}^{2}=-2N\!\int\!\frac{d^{3}q}{(2\pi)^{3}}\,\frac{n_{B}(q)}{q}
  =-\frac{NT^{2}}{6},\qquad P^{2}\gg T^{2},
  \label{eq:mhat}
\end{equation}
with $n_{B}(q)=1/(e^{\beta q}-1)$. On the light cone the same expression gives the asymptotic mass of
hard gluons, $m_{\infty}^{2}=g^{2}NT^{2}/6$; at large Euclidean momentum the constant has the same size
and the opposite sign. A constant self-energy changes the magnetic correlator by $-\hat{m}^{2}D_{0}$,
because $(p_{x}^{2}+p_{y}^{2})/P^{4}$ in \eqref{eq:dGFmom} is the transform of a function that equals
$D_{0}$ at zero spatial separation. The thermal-mass term of the self-energy is therefore
\begin{equation}
  \mathfrak{G}_{1}^{{\rm B},\hat{m}}=\frac{2}{3}\,Nd_{A}T^{2}\,G_{F}D_{0},
  \label{eq:Bmhat}
\end{equation}
which at short distance is $\frac{1}{6}Nd_{A}T^{2}/\pi^{4}\tau^{6}$.

What remains, $\Pi_{T}^{\rm th}-\hat{m}^{2}$, falls off at large momentum but has no simple closed
form, and it is easier to handle in position space, where the thermal propagator is elementary. There
the two free propagators on either side of the self-energy combine into $E_{\beta}=D_{\beta}*D_{\beta}$,
the function with $-\partial^{2}E_{\beta}=D_{\beta}$, on which the two field strengths act through the
derivatives $R=(-\partial_{y},\partial_{x})$ in the plane of the loop, and the loop becomes a product of
two propagators between the same pair of points. Its term proportional to
$\partial_{i}\partial_{j}D_{\beta}^{2}$ does not contribute, since $R\cdot\partial=0$, and
\begin{equation}
  \frac{\delta G_{F}}{N}=\frac{4}{3}\,\mathcal{V}-2D_{\beta}(0)\,D_{0}+(d),\qquad
  \mathcal{V}=D_{0}^{2}+\mathcal{F}'',\qquad
  \mathcal{F}(\tau)=\int d^{4}u\,D_{\beta}(u-x)^{2}D_{\beta}(u).
  \label{eq:Bpos}
\end{equation}
The first term comes from the part of the loop proportional to $\delta_{ij}$, after
$-\nabla_{3}^{2}D_{\beta}=\delta^{4}+\partial_{\tau}^{2}D_{\beta}$ and isotropy. The function
$\mathcal{F}$ is a convolution of three propagators that can be evaluated in closed form
(Appendix~\ref{app:sun-HI}), and $\mathcal{V}$ will appear again in diagrams H and I. The second term
comes from the single-propagator term of \eqref{eq:PiT}, and the third is the rest of the loop,
\begin{equation*}
  (d)=4\int d^{4}w\;D_{\beta}(w)\,\bigl[\partial_{i}\partial_{j}D_{\beta}\bigr](w)\,
  \bigl[R_{i}R_{j}E_{\beta}\bigr](x-w),
\end{equation*}
which after the angular integrations is a two-dimensional integral. Removing the vacuum part and the
thermal-mass term, both accounted for above, leaves
\begin{equation}
  \mathfrak{G}_{1}^{{\rm B},\Delta}=4Nd_{A}\,G_{F}\,\Delta_{B},\qquad
  \Delta_{B}=\frac{4}{3}\,\mathcal{V}_{\rm th}+\frac{G_{F}}{8\pi^{2}}-\frac{T^{2}D_{0}}{3}+(d)_{\rm th},
  \label{eq:BDelta}
\end{equation}
where the subscript denotes the thermal parts. The constant $G_{F}/8\pi^{2}$ is the one subtle point.
Naively the integral of $\nabla_{\perp}^{2}D_{\beta}$ over a period and over all space vanishes, being
the integral of a total derivative. It does not, because the static Matsubara mode decays only as
$1/r$ and its gradient leaves a flux at infinity; in fact
$\int_{0}^{\beta}d\tau\int d^{3}r\,\nabla_{\perp}^{2}D_{\beta}=-2/3$, two thirds of the flux of
$\nabla_{3}^{2}$. We found this by comparing \eqref{eq:BDelta} with a direct numerical evaluation,
which agrees to eight digits once the term is included. The $T^{2}$ parts of the first three terms
cancel analytically, and the numerical evaluation of $(d)_{\rm th}$ shows no $T^{2}$ term either, so
that the thermal-mass term is the only part of the self-energy of order $T^{2}$; the zero entry for
the remainder in the $T^{2}$ balance of Section~\ref{sec:sun-thermal} is the only entry there that
rests on a numerical evaluation. The moments of $(d)_{\rm th}$, the one part of B that is not known in
closed form, are computed directly (Appendix~\ref{app:sun-num-B}).

The simplest diagram that does not reduce to the two-point function is E, the correlator
$\langle O_{1}O_{1}\rangle$ of the commutator terms. It has no vertex of the action, and three gluons
run between the operators. Of the possible contractions only one survives: $F_{0}$ with $F_{0}$,
$A_{x}$ with $A_{x}$ and $A_{y}$ with $A_{y}$. The others vanish on $\delta_{xy}$, by the parity
argument of Section~\ref{sec:sun-g6}, or on $f^{abb}=0$. Hence, with the second form of $G_{F}$ in
\eqref{eq:D0GF},
\begin{equation}
  \mathfrak{G}_{1}^{\rm E}=4Nd_{A}\,G_{F}D_{0}^{2}
  =\mathfrak{G}_{1}^{{\rm B},\hat{m}}+\frac{N}{8\pi^{2}}\,\mathfrak{G}_{0}.
  \label{eq:Ediag}
\end{equation}
Up to leading-order shape, E is the same function as the thermal-mass term of the self-energy, and the
two give identical Lanczos coefficients, although they have nothing in common as diagrams: one is the
correlator of a composite of three gauge fields, the other the effect of the plasma on a single gluon.
In Section~\ref{sec:sun-thermal} both are cancelled by a contact term of H and I.

Both diagrams depend on the gauge. In a covariant gauge the lines $A_{x}$-$A_{x}$ and $A_{y}$-$A_{y}$
of E become $D_{0}(1+\xi)/2$ at zero spatial separation, so that $\mathfrak{G}_{1}^{\rm E}$ is
multiplied by $(1+\xi)^{2}/4$, and the index of the self-energy becomes $13/6-\xi/2$, the textbook
gauge dependence of the one-loop gluon self-energy. Neither change is of leading-order shape, and
both cancel only against the other diagrams (Appendix~\ref{app:sun-gauge}).

\subsection{The thermal correction}
\label{sec:sun-thermal}

At finite temperature the correction depends on $\tau/\beta$. Two cancellations make it simpler than
the list of diagrams suggests.

The first concerns the thermal mass. Diagram E and the thermal-mass term of the self-energy are the
same function up to a multiple of $\mathfrak{G}_{0}$, \eqref{eq:Ediag}, and the commutator-vertex
diagrams contain a contact term $-8Nd_{A}\,G_{F}D_{0}^{2}$, twice E with the opposite sign
(Appendix~\ref{app:sun-HI}). Therefore
\begin{equation}
  \mathfrak{G}_{1}^{\rm E}+\mathfrak{G}_{1}^{{\rm B},\hat{m}}+\mathfrak{G}_{1}^{\rm H+I,\,contact}=0
  \qquad\bigl(\mathrm{mod}\ \mathfrak{G}_{0}\bigr).
  \label{eq:mcancel}
\end{equation}
For the scalar line operator the thermal mass was the dominant effect of the interaction and the
origin of the staggering found in Section~\ref{sec:scalar-lanczos}. Here the commutator term of the
field strength removes what the self-energy adds: diagrams that do not reduce to the gluon two-point
function cancel the part of it that a thermal mass describes. The statement concerns the thermal-mass
term in this correlator at this order; the rest of the self-energy is kept, and the physics of the
soft scale, which would need resummation, is beyond a fixed-order calculation.

The second cancellation is required by the operator product expansion. At short distance the
thermal part of a correlator of local operators is governed by the lowest-dimension operators with
a thermal expectation value \cite{Caron-Huot:2009ypo}. Pure gauge theory has no gauge-invariant
operator of dimension two, so $\mathfrak{G}_{1}$ cannot contain a term of relative order
$T^{2}\tau^{2}$; the first thermal correction is of order $T^{4}\tau^{4}$. The individual diagrams
do have $T^{2}$ terms. In Feynman gauge and in units of $Nd_{A}T^{2}/\pi^{4}\tau^{6}$ they are
$1/6$ from E, $1/6$ from the thermal mass, $-1/2$ from H and I, $1/6$ from the kite and $0$ from the
rest of the self-energy, and they add up to zero. Since each was computed separately, this is a check
on their relative normalisation.

What remains are three pieces. After their contact term, H and I give
\begin{equation}
  \mathfrak{G}_{1}^{\rm H+I}\Big|_{\rm rest}=-8Nd_{A}\,G_{F}\,\mathcal{F}''(\tau),
  \label{eq:HIbody}
\end{equation}
with the convolution $\mathcal{F}$ of \eqref{eq:Bpos}, which we have evaluated in closed form
(Appendix~\ref{app:sun-HI}). The remainder of the self-energy is \eqref{eq:BDelta}. The kite is the
largest piece and by far the hardest to evaluate; Appendix~\ref{app:sun-kite} is devoted to it.
Because the two operators sit at the same point of space, the legs that meet at each of its cubic
vertices are parallel, and the pair of vertices reduces to a single current, conserved away from the
operators. Its gradient part is precisely the gauge-dependent part of the kite and is elementary, and
the ultraviolet divergence can be isolated in closed form in the same way. The rest reduces to two
radial integrals, in which the sum over the Matsubara modes of the exchanged gluon can be done in
closed form, and at the midpoint every factor has an explicit Taylor series, so that the moments of
the kite, and with them the chain, follow without a fit and without a cut-off. Thermal
correlators of $F^{2}$ and of the energy-momentum tensor have been computed at the same order in
connection with transport coefficients \cite{Laine:2011xm,Zhu:2012be}; the operator here is a
different combination of the parts in \eqref{eq:irreps}.

\begin{figure}[htbp]
  \centering
  \includegraphics[width=\linewidth]{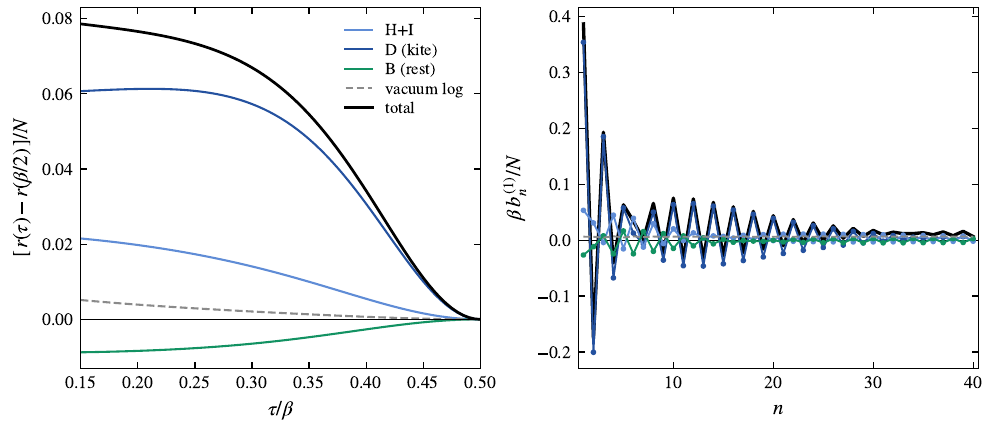}
  \caption{The order-$g^{6}$ correction of the small $SU(3)$ loop, by diagram in Feynman
  gauge: H and I without their contact term, the thermal part of the kite D, the remainder of the
  self-energy B,
  the vacuum logarithm \eqref{eq:vaclog} with $c=-1/6$ (dashed), and the sum. Left: the ratio
  $r=\mathfrak{G}_{1}/\mathfrak{G}_{0}$ relative to its value at the midpoint, per unit $g^{2}N$, in
  imaginary time. Right: the resulting first-order correction to the Lanczos coefficients,
  $\beta b^{(1)}_{n}/N$ of \eqref{eq:b1def}, by diagram and in total (black), for the forty
  coefficients that the computed moments determine; the numerical uncertainty is smaller than the
  line width (Appendix~\ref{app:sun-num-range}).}
  \label{fig:sunsmall-sectors}
\end{figure}

The result is shown in the left panel of Fig.~\ref{fig:sunsmall-sectors}. Relative to the leading
term the correction is smallest at $\tau=\beta/2$ and grows towards short distances, where it levels
off once the thermal part has fallen to order $T^{4}\tau^{4}$; the vacuum logarithm is a small effect
on this scale. Most of it comes from the kite; H and I add to it and the rest of the self-energy
takes a little back. This division into diagrams, here and below, is that of Feynman gauge; only the
sum does not depend on the gauge (Appendix~\ref{app:sun-gauge}). One consequence can be stated
exactly. The first Lanczos coefficient is the mean squared frequency, $b_{1}^{2}=\mu_{2}/\mu_{0}$, and
at this order its change is the curvature of
$r$ at the midpoint,
\begin{equation}
  \delta\bigl(b_{1}^{2}\bigr)=g^{2}\,r''(\beta/2),
  \label{eq:b1curv}
\end{equation}
with the derivative taken with respect to $\tau$. It is positive: the interaction lowers the
correlator at the largest separation relative to short ones, and the normalised spectral density
acquires a larger second moment. Numerically $r''(\beta/2)=9.711\,N/\beta^{2}$, so that to first order
in the coupling $\beta\,\delta b_{1}=0.3864\,g^{2}N$, a weak-coupling coefficient: the first coefficient,
$4\pi/\beta$ at leading order, grows by 3.1 per cent per unit of $g^{2}N$, and $b_{1}^{2}$, the
curvature itself, by 6.1 per cent. By whole diagrams in Feynman gauge the kite contributes $0.310$, H and I
$0.284$, E $-0.060$ and the self-energy $-0.148$, in units of $g^{2}N/\beta$; within these, E, the
thermal-mass term of the self-energy and the contact term of H and I add up to zero, as in
\eqref{eq:mcancel}. The numerical uncertainty of the total, $0.3864$ in these units, is below
$10^{-10}$.

\subsection{Lanczos coefficients and Krylov complexity}
\label{sec:sun-method}
\label{sec:sun-small-lanczos}
\label{sec:sun-small-krylov}

The moments of the spectral density are the derivatives of the correlator at the midpoint of the
thermal circle (Section~\ref{sec:norm}), and with $\mathfrak{G}=\mathfrak{G}_{0}+g^{2}\mathfrak{G}_{1}$
they are $\mu_{2m}=\mu^{(0)}_{2m}+g^{2}\mu^{(1)}_{2m}$. The Lanczos coefficients depend on them only
through the ratios $\mu_{2m}/\mu_{0}$, which must be expanded to the same order as the correlator.
We therefore use
\begin{equation}
  \hat{\mu}_{2m}=\frac{\mu^{(0)}_{2m}}{\mu^{(0)}_{0}}\Bigl[1+g^{2}\bigl(r_{m}-r_{0}\bigr)\Bigr],\qquad
  r_{m}=\frac{\mu^{(1)}_{2m}}{\mu^{(0)}_{2m}},
  \label{eq:linmom}
\end{equation}
and run the Lanczos recursion on $\hat{\mu}_{2m}$. Adding $\lambda\,\mathfrak{G}_{0}$ to
$\mathfrak{G}_{1}$ shifts every $r_{m}$ by $\lambda$ and leaves \eqref{eq:linmom} unchanged. This is
what makes the coefficients finite and, at this order, independent of the renormalisation scale and
of how the divergences of the individual diagrams are subtracted. Adding the moments first and
normalising afterwards would keep spurious terms of order $g^{4}$ that spoil this invariance.

The recursion is nonlinear in the moments, so the coefficients obtained from \eqref{eq:linmom}
contain all orders in $g^{2}$. They are the coefficients of the density $f_{0}+g^{2}f_{1}$, a perfectly
good chain as long as that density is positive, but only their first-order part is fixed by the
calculation. We therefore also compute the first-order coefficients themselves,
\begin{equation}
  b_{n}=b_{n}^{(0)}+g^{2}\,b_{n}^{(1)}+\dots,
  \label{eq:b1def}
\end{equation}
by running the recursion with an infinitesimal coupling. The difference between the chain of
\eqref{eq:linmom} and $b^{(0)}_{n}+g^{2}b^{(1)}_{n}$, and the known leading logarithms
\eqref{eq:vacLL}, indicate where first order can be trusted; neither is a bound. The expansion has no
power-like enhancement in $n$, since every term of $\mathfrak{G}_{1}$ has the short-distance power of
$\mathfrak{G}_{0}$ up to logarithms and $r_{m}$ grows at most like $\ln m$. Because of the logarithms
it is not uniform in $n$ either, and the deep coefficients require $(b_{0}g^{2}/8\pi^{2})\ln n\ll1$.

Most moments are known exactly. Those of the leading order, of E, of the thermal mass, of H and I
and of the vacuum logarithms are finite sums of Hurwitz zeta functions and their derivatives. The
kite and the integral in the remainder of the self-energy are not known in closed form, and for them
a fit to values at a set of points in imaginary time would not be good enough: the high Taylor
coefficients at the midpoint describe the behaviour close to $\tau=0$, which values at finite
separation constrain only weakly, and the map from moments to Lanczos coefficients amplifies small
differences enormously. We therefore compute the Taylor coefficients themselves, as integrals, up to
order $80$ (Appendices~\ref{app:sun-kite} and~\ref{app:sun-num-moments}). This fixes $b^{(1)}_{n}$
for $n\le40$ to an absolute accuracy of about $10^{-8}$ in $\beta b^{(1)}_{n}$ for $SU(3)$, six
significant digits or more. Beyond $n=40$
we continue the chain with a fitted representation,
which reproduces the computed coefficients to about one per cent of the correction; as we show below,
Krylov complexity does not depend on this part of the chain.

We compute the first hundred and sixty coefficients for $SU(3)$ at high working precision, the first
forty from the computed moments and the rest from the continued chain, for
$g^{2}N$ between about $0.1$ and $4$, that is $g(2\pi T)$ between $0.2$ and $1.2$, and obtain $K(t)$ by
integrating the recursion on a chain continued beyond that point by its asymptotic form
(Appendix~\ref{app:sun-numerics}).

\begin{figure}[htbp]
  \centering
  \includegraphics[width=\linewidth]{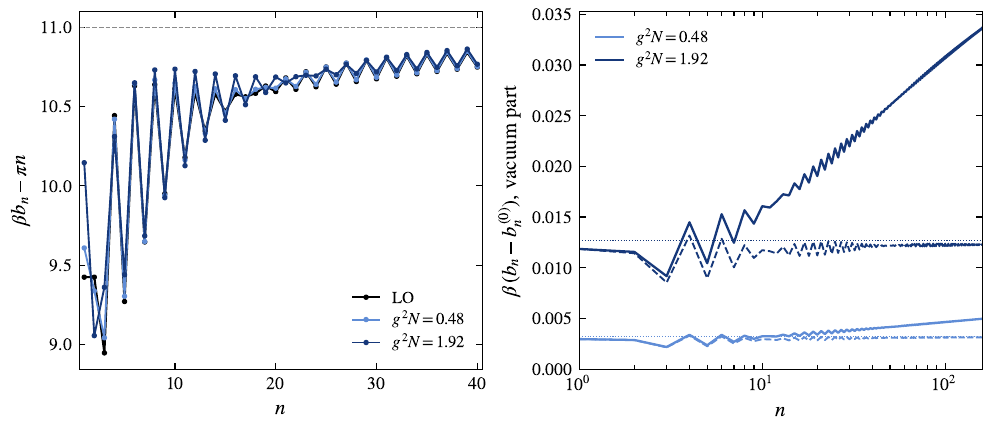}
  \caption{Lanczos coefficients of the small $SU(3)$ loop through order $g^{6}$. Left:
  $\beta b_{n}-\pi n$ for the first forty coefficients at leading order (black) and from
  \eqref{eq:linmom}, the chain of the density $f_{0}+g^{2}f_{1}$, at $g^{2}N=0.48$ and $1.92$; the dashed
  line is the intercept $7\pi/2$. Right:
  the part of the correction due to the vacuum logarithm, which is known to all depths, at the
  same two couplings: first order (dashed), which tends to \eqref{eq:vacshift} (dotted), and with
  the leading logarithms \eqref{eq:vacLL} (solid).}
  \label{fig:sunsmall-lanczos}
\end{figure}

Figure~\ref{fig:sunsmall-sectors} (right) shows the first-order correction $b^{(1)}_{n}$ diagram by
diagram, and Fig.~\ref{fig:sunsmall-lanczos} the chain at two couplings. The kite accounts for nearly
all of the correction. The first coefficient grows, as it must by \eqref{eq:b1curv}.

The correction has a sizeable period-two component. At leading order the even coefficients lie above
their neighbours over the first fifteen or so, most strongly within the first five. The correction
opposes this over the first half-dozen coefficients and reinforces it from $n\approx7$ on, most
strongly around $n\approx11$, where the coefficients $b^{(1)}_{n}$ still alternate with magnitudes up to
a fifth of $b^{(1)}_{1}$. The reinforcement then decreases steadily, to a third of its maximum by
$n\approx24$, and changes sign once more near $n\approx34$. This is not what a change of weight confined
to zero frequency would do. Features of the spectral density at the origin, a gap being the familiar
example, make Lanczos coefficients stagger \cite{Avdoshkin:2022xuw,Camargo:2022rnt}, but the simplest of
them, a point mass at $\omega=0$, adds an alternation of fixed sign that decays only slowly, and does not
describe the change in the first coefficients.

Nor does anything like the persistent staggering of the massive scalar appear. The reason is not that
the thermal mass cancels in \eqref{eq:mcancel}, but that the Wilson loop, unlike the scalar loop, couples
to two quanta. It can absorb one gluon and emit another of nearly the same energy, so that, as in
\eqref{eq:f0}, its density does not vanish at zero frequency; a mass would raise only the threshold for
creating a pair. The coefficients are consistent with this. Since
$f(0)\propto\lim_{k\to\infty}b_{2k}^{-1}\prod_{j\le k}(b_{2j}/b_{2j-1})^{2}$, the normalised density at
zero frequency changes to first order by
\begin{equation*}
  \delta\ln f(0)=2g^{2}\sum_{n\ge1}(-1)^{n}\,\frac{b^{(1)}_{n}}{b^{(0)}_{n}},
\end{equation*}
provided that the density stays regular there; a gap would make the sum diverge. The forty coefficients
computed here give $-0.085\,g^{2}N$, almost all of it from the kite, and the fitted continuation of the
chain $-0.088\,g^{2}N$. These are estimates, since the sum runs over the whole chain, and both are
consistent with a plasma without a gap. The thermal-mass term \eqref{eq:Bmhat}, had it not cancelled,
would have contributed only $-3g^{2}N/40\pi^{2}=-0.008\,g^{2}N$.
Over the first half-dozen coefficients the correction does look like the opening of a gap, the odd ones
rising relative to the even ones, before the pattern reverses: what marks a gap is an alternation that
persists down the chain.

Beneath the alternation, the thermal part has a smooth component that falls off slowly. Averaged over
neighbouring sites, $(b_{n-1}+2b_{n}+b_{n+1})/4$, it is positive throughout and decreases roughly as
$n^{-0.9}$, from $\beta b^{(1)}_{n}/N\approx0.027$ at $n=6$ to $0.005$ at $n=40$. It must eventually
vanish: a correction suppressed by powers of $T\tau$ at short distance changes the tail of the density
only by a factor that tends to one, and by \eqref{eq:tail} it cannot move the intercept. Whether it
falls off as fast as the short-distance behaviour suggests, or more slowly because of the structure of
the density at low frequency, cannot be decided from forty coefficients.

Deeper in the chain the vacuum part takes over, and the coefficients approach the leading-order
straight line. At first order the vacuum part comes close to the constant \eqref{eq:vacshift} within the
first few coefficients, and the smooth thermal part falls below it near $n\approx30$. With the leading
logarithms \eqref{eq:vacLL} it keeps growing over the computed range, slowly at $g^{2}N\approx0.5$ and to
several times the first-order value at $g^{2}N\approx2$ (right panel of Fig.~\ref{fig:sunsmall-lanczos}).

\begin{figure}[!tb]
  \centering
  \includegraphics[width=\linewidth]{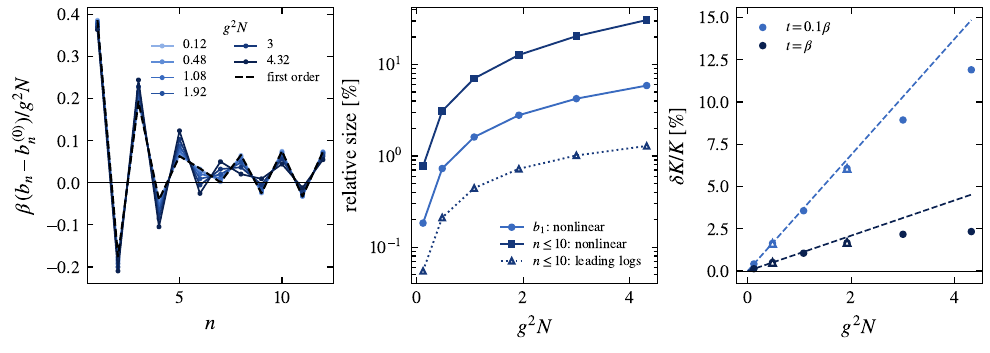}
  \caption{Dependence on the coupling, for $g^{2}N$ from $0.12$ to $4.32$. Left:
  $\beta(b_{n}-b_{n}^{(0)})/g^{2}N$ from \eqref{eq:linmom} for six couplings, and the first-order
  coefficients $\beta b^{(1)}_{n}/N$ (dashed). Middle: size of terms beyond first order relative to
  the first-order correction: the difference between the chain of \eqref{eq:linmom} and
  $b^{(0)}_{n}+g^{2}b^{(1)}_{n}$ for $b_{1}$ (circles) and for the first ten coefficients (squares,
  root mean square), and the effect of the leading logarithms \eqref{eq:vacLL} on the first ten
  (triangles). Right: relative change of $K$ at $t=0.1\beta$ and $t=\beta$ from \eqref{eq:linmom}
  (dots), the first-order slope (dashed), and with the leading logarithms included (open
  triangles).}
  \label{fig:sunsmall-coupling}
\end{figure}

At first order the correction is proportional to $g^{2}N$, and the question is up to which coupling first
order is adequate. The left panel of Fig.~\ref{fig:sunsmall-coupling} compares the chain of
\eqref{eq:linmom}, divided by $g^{2}N$, with $b^{(1)}_{n}$ for six couplings. For the first coefficient the
two agree within a few per cent up to $g^{2}N\approx4$: $b_{1}$ is fixed by the curvature \eqref{eq:b1curv},
and the chain responds to it almost linearly. The next coefficients depart from first order sooner. Over
the first ten the difference, which is of order $g^{4}$, is a few per cent of the correction at
$g^{2}N\approx0.5$ and more than ten per cent at $g^{2}N\approx2$ (middle panel). The leading logarithms are
smaller there, but as we have seen they dominate deeper in the chain at the larger couplings.

There are two reasons for the early breakdown. The relevant expansion parameter is not $g^{2}N/8\pi^{2}$
but the size of the correction itself, $g^{2}$ times the variation of $r$ in
Fig.~\ref{fig:sunsmall-sectors}, which is several times larger. And at $g^{2}N\approx2$ the Debye mass is
a sizeable fraction of $\pi T$, so that effects of the soft scale, which enter only beyond our order,
need not be small. Beyond the first coefficient we therefore take the first-order chain as reliable for
$g^{2}N\lesssim1/2$ and as indicative at $g^{2}N\approx2$. For the first coefficient and for Krylov
complexity, which is dominated by it, the three prescriptions of Fig.~\ref{fig:sunsmall-coupling} (first
order, the chain of \eqref{eq:linmom} and the leading logarithms) agree to larger couplings (right
panel). Krylov complexity is not linear in the coefficients, however: on these chains its relative change
at $t=\beta$ is 5 per cent below the first-order value at $g^{2}N\approx0.5$ and 22 per cent below it at
$g^{2}N\approx2$ (dots against the dashed line), a difference of order $g^{4}$. This measures the stability of the calculation under these prescriptions, not the error of
truncating the correlator, which at $g^{2}N\approx2$ only the next order could estimate.

\begin{figure}[!tb]
  \centering
  \includegraphics[width=\linewidth]{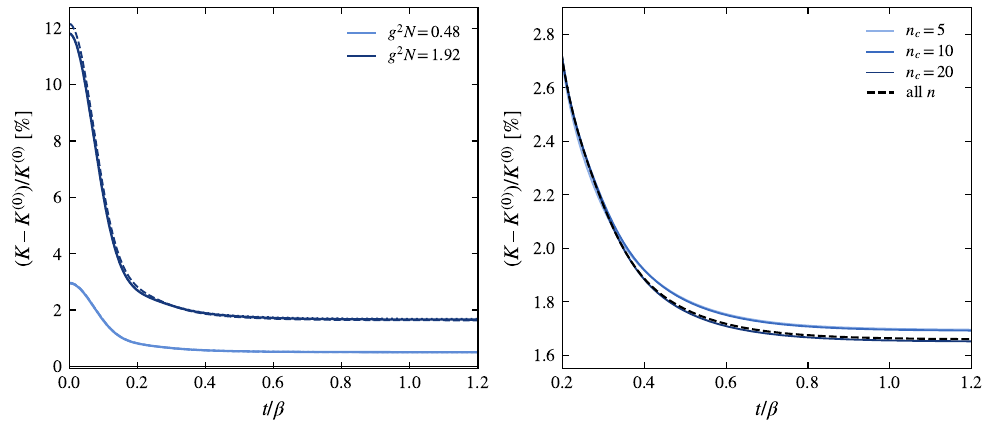}
  \caption{Krylov complexity of the small $SU(3)$ loop through order $g^{6}$, computed on chains
  continued beyond $n=160$ by their asymptotic form. Left: relative change
  of $K$ with respect to leading order at $g^{2}N=0.48$ and $1.92$, from \eqref{eq:linmom} (solid),
  from $b^{(0)}_{n}+g^{2}b^{(1)}_{n}$ (dashed) and with the leading logarithms \eqref{eq:vacLL}
  (dotted). Right: $g^{2}N=1.92$, with the thermal part of the correction kept only for
  $n\le n_{c}$, against the full chain (dashed).}
  \label{fig:sunsmall-krylov}
\end{figure}

Figure~\ref{fig:sunsmall-krylov} shows Krylov complexity relative to its leading-order value. The
interaction makes the operator grow faster at first. For $t\to0$, $K\simeq b_{1}^{2}t^{2}$, so the relative
excess starts at $2\,\delta b_{1}/b_{1}=0.061\,g^{2}N$; it decreases as the wavefunction spreads to deeper sites, where the
coefficients are less affected, and by $t\approx\beta/2$ it has settled to a constant several times smaller.
In the exponential regime the interaction therefore shifts the offset $t_{0}$ in
$K\simeq e^{2\pi(t-t_{0})/\beta}$ to earlier times, by an amount that at first order is proportional to $g^{2}N$. Since the
thermal mass cancels (Section~\ref{sec:sun-thermal}), this is not a mean-field effect: it comes from
the interactions of the gluons that the loop creates, which make the operator begin to spread sooner.

This result depends only on the beginning of the chain. At early times the wavefunction has reached only
the first few sites, about ten by $t\approx0.2\beta$. At late times it is spread over thousands of sites,
but the change of $K$ is still set by the first few coefficients: in chains where the thermal part of the
correction is kept only up to a site $n_{c}$ (right panel), the late-time shift is within a few per cent
of its full value for $n_{c}=5$ and within half a per cent for $n_{c}=20$. The coefficients beyond $n=40$,
taken from a fitted representation, play no role, and neither does the continuation of the chain beyond
the computed range. The first-order chain $b^{(0)}_{n}+g^{2}b^{(1)}_{n}$ and the chain with the leading
logarithms give curves that are hard to tell apart from that of \eqref{eq:linmom} up to $g^{2}N\approx2$
(left panel). The early excess and the late shift are the most robust results of the calculation.

\begin{figure}[htbp]
  \centering
  \includegraphics[width=\linewidth]{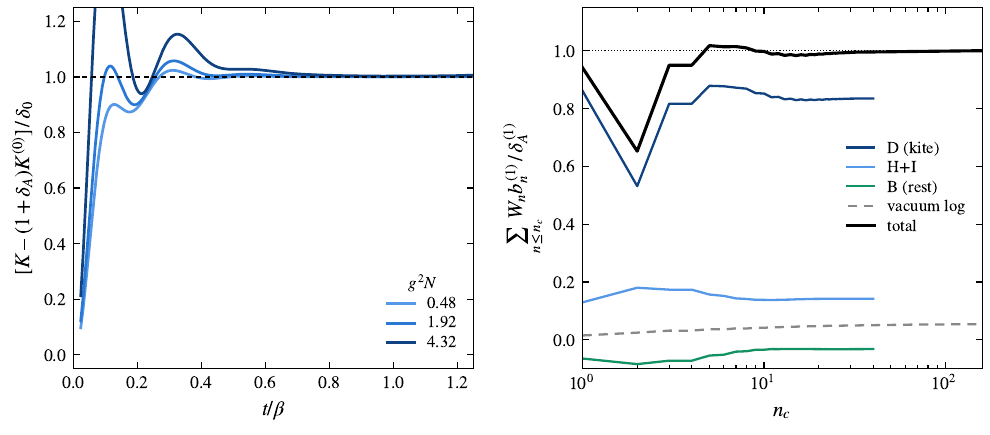}
  \caption{Late times. Left: $[K-(1+\delta_{A})K^{(0)}]/\delta_{0}$ for three couplings, with $\delta_{A}$ fitted at late times
  and $\delta_{0}$ from \eqref{eq:sunKab}; it tends to one. Right: the first-order late-time shift built up site
  by site, $\sum_{n\le n_{c}}W_{n}b^{(1)}_{n}$ relative to its total $\delta_{A}^{(1)}$, in total and by diagram
  in Feynman gauge; the diagrams are shown separately for $n\le40$, where each is determined.}
  \label{fig:sunsmall-latetime}
\end{figure}

The growth rate is slightly below its leading-order value while the excess settles, and returns to it
afterwards. The late-time form is that of Section~\ref{sec:general-late}. Both chains have the slope
$\pi/\beta$, and \eqref{eq:Kab} gives
\begin{equation}
  K=(1+\delta_{A})\,K^{(0)}+\delta_{0},\qquad \delta_{0}=4\delta_{A}-\delta\gamma,
  \label{eq:sunKab}
\end{equation}
with $\gamma_{0}+\tfrac{1}{2}=4$ for the leading order and $\delta\gamma=g^{2}N/48\pi^{2}$ the shift
\eqref{eq:vacshift} of the intercept in units of $\pi/\beta$. On the chains of \eqref{eq:linmom} the
constant $\delta_{0}$ fitted at late times agrees with \eqref{eq:sunKab} to better than half a per cent at every
coupling, and the difference in the rate decays like $\delta_{0}/K^{(0)}\propto e^{-2\pi t/\beta}$ (left panel of
Fig.~\ref{fig:sunsmall-latetime}). The relative late-time shift is $\delta_{A}=\sum_{n}W_{n}\delta b_{n}$, with
the kernel \eqref{eq:kernel} of the leading-order chain. At first order $\delta_{A}=0.0111\,g^{2}N$, of which
the first coefficient alone contributes 94 per cent and the first five 102 per cent (right panel); by
diagram, in Feynman gauge, the kite contributes 83 per cent, H and I 14, the vacuum logarithm 6 and the
remainder of the self-energy $-3$. Only the total is independent of the gauge. With the
$\xi$-dependent parts \eqref{eq:xidep} the shares change linearly in $\xi$: per unit of $\xi$ the kite
and H and I each gain 7 per cent and the remainder of the self-energy loses 14, while the vacuum
logarithm does not change. In Landau gauge the division is 76, 7, 6 and 11 per cent, and in the usual
range $0\le\xi\le3$ the kite remains by far the largest contribution. In time the shift is small,
$\delta t_{0}=-\delta_{A}\beta/2\pi=-0.0018\,g^{2}N\beta$, but it is set almost entirely by $b_{1}$, a Euclidean
quantity. The late-time shift is thus
fixed by the first few coefficients, the most robust part of the calculation, which is why truncating
the thermal correction at small $n_{c}$ changes it so little.

Since the coefficients approach a straight line without a persistent alternation, the rate approaches
$\lambda_{K}=2\pi/\beta$ from above, as at leading order (Section~\ref{sec:general-alt}). For the scalar
the interaction opened a gap and made the approach one from below; here it acts on the onset instead.
In the confined phase, by contrast, the coefficients of the same loop should at large $N$ alternate
without end
(Section~\ref{sec:sun-deconf}).

\subsection{A loop of finite size at leading order}
\label{sec:sun-finite}

\begin{figure}[htbp]
  \centering
  \includegraphics[width=\linewidth]{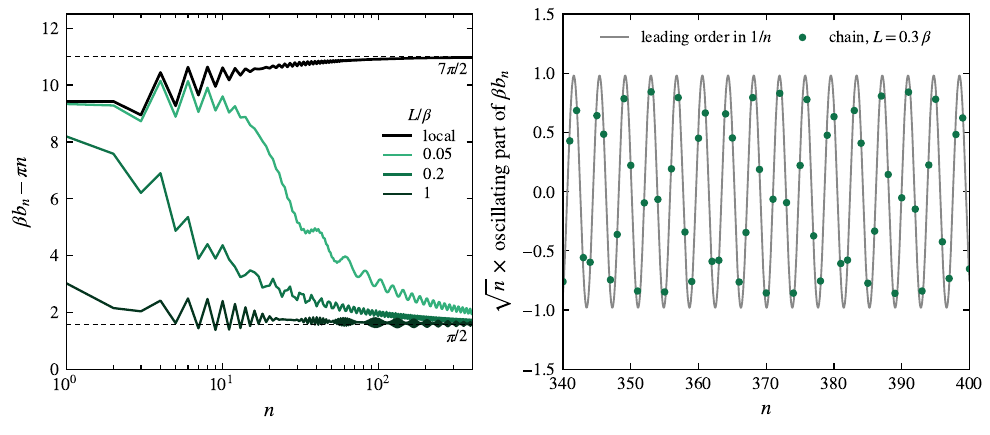}
  \caption{The $SU(N)$ loop of finite size at leading order. Left: $\beta b_{n}-\pi n$ for the local
  operator and three contours; the intercept falls from $7\pi/2$ to $\pi/2$ once $n$ exceeds
  $\beta/L$. Right: the oscillating part at $L=0.3\,\beta$, multiplied by $\sqrt{n}$, against the
  leading term \eqref{eq:sunloop-osc} (grey).}
  \label{fig:sunloop}
\end{figure}

For a loop of finite size the leading order is still simple. By \eqref{eq:W2} the correlator at
order $g^{4}$ is that of $\Phi^{a}\Phi^{a}$, and Wick's theorem gives, for any contour,
\begin{equation}
  \mathcal{C}_{W}(\tau)=2d_{A}\Bigl(\frac{g^{2}C_{R}}{2d_{A}}\Bigr)^{2}\,\mathcal{C}_{A}(\tau)^{2}+O\bigl(g^{6}\bigr),
  \label{eq:CWfinite}
\end{equation}
with $\mathcal{C}_{A}$ the correlator \eqref{eq:CA} of the Maxwell loop. The normalised correlator is
the square of that of the Maxwell loop, exactly in $L$, and the density is the convolution
$f_{A}*f_{A}$; the small loop \eqref{eq:C0sun} is the limit $L\to0$. We have computed the chain to
$n=400$ from the exact moments of the image sum \eqref{eq:CAimage}, with 450 significant digits
(Fig.~\ref{fig:sunloop}).

The intercept is $\pi/2$ for every $L>0$. Tails with powers $a_{1}$ and $a_{2}$ convolve to a power
$a_{1}+a_{2}+1$; the Maxwell loop has $a=0$ and the local magnetic field $a=3$, so the contour lowers
the intercept from $7\pi/2$ to $\pi/2$, by $3\pi$, twice what it removes from the Maxwell loop, and the
crossover sets in at $n$ of order $\beta/L$. The density does not vanish at the origin, since
$f_{A}*f_{A}(0)=\int f_{A}^{2}>0$, and the alternation of the Maxwell loop is absent, as for the small
loop. The contour's oscillation keeps the period \eqref{eq:period}, but its amplitude decays as
$n^{-1/2}$. In the convolution the echo of each factor is smoothed by the other, and what survives at
leading order is the product of the two echoes, a relative ripple $\sin(\omega L)/\omega L$. By
\eqref{eq:rippledb} with $h=1$,
\begin{equation}
  \beta b_{n}-\pi n-\frac{\pi}{2}\simeq\frac{\beta}{2L}\sqrt{\frac{\sinh(\pi L/\beta)}{\pi n}}\,
  \cos\Bigl[(2n+1)\,\mathrm{gd}\Bigl(\frac{\pi L}{\beta}\Bigr)-\frac{\pi}{4}\Bigr].
  \label{eq:sunloop-osc}
\end{equation}
A single echo smoothed by the other factor corrects this at relative order $n^{-1/2}$, and the
correction is sizeable at the depths computed: at $n\approx350$ the amplitude is 82 to 86 per cent
of \eqref{eq:sunloop-osc} for $0.1\le L/\beta\le1$ and increases with $n$, while the period agrees
and the phase to within 0.1 (right panel of Fig.~\ref{fig:sunloop}). Finally $b_{1}^{2}$, the mean
squared frequency, is twice that of the Maxwell loop, since the correlator is squared, and so at early
times is the complexity. It remains at least twice as large at every time. A correlator that is the
square of another is that of two copies of its chain evolving independently, and the Krylov chain of
the pair spreads at least as far as the two copies together (Appendix~\ref{app:chains}), so that for
any contour
\begin{equation}
  K_{W}(t)\ge2K_{A}(t),
  \label{eq:KWbound}
\end{equation}
with $K_{W}$ the complexity of the $SU(N)$ loop at leading order and $K_{A}$ that of the Maxwell loop of
Section~\ref{sec:maxwell}, the magnetic flux through the same contour; this is an instance of the
superadditivity of Krylov complexity under tensor products \cite{Murugan:2026}. It does not extend to the
abelian loop \eqref{eq:Wabelian}: its first coefficient exceeds that of the flux by a factor that tends to
one at small charge, so that at early times, where $K\simeq b_{1}^{2}t^{2}$, its complexity is then less
than twice that of the flux. The bound is an
equality at all times for the chains \eqref{eq:sl2r}, whose square is the same family with $h$ doubled. In
the offset $t_{0}=t-(\beta/2\pi)\ln K$ it puts the $SU(N)$ loop ahead of the flux by at least
$\beta\ln2/2\pi=0.110\,\beta$, at every $t>0$.
The actual lead, read at $t=1.1\,\beta$, is 0.12 to $0.15\,\beta$ for $0.1\le L/\beta\le2$, so that the
bound accounts for 74 to 91 per cent of it.

Beyond leading order a loop of finite size behaves differently from the small loop. The exchanges
between the two loops build up the exponential of \eqref{eq:WC}, and since $\mathcal{C}_{A}$ grows as
$L/\pi\tau$ at separations $\tau\ll L$, each further exchange is enhanced, at the frequencies that the
$n$-th coefficient probes, by roughly $g^{2}N\,nL/\beta$. The expansion in the coupling is therefore
not uniform in $n$: leading order describes the chain up to $n$ of order $\beta/g^{2}NL$, which at
weak coupling lies well beyond the geometric crossover at $n\sim\beta/L$, and deeper coefficients
require a resummation of these exchanges, whose colour structure we leave for future work.

\subsection{A diagnostic of deconfinement}
\label{sec:sun-deconf}

The loops studied so far live in the plasma, far above the deconfinement temperature $T_{c}$; for the small
loop, $T_{c}\ll T\ll1/L$. The rules of Section~\ref{sec:general-alt} suggest how their Lanczos coefficients
would change below it, and with this a diagnostic of deconfinement, which we propose under assumptions that
we state. In the limit of large $N$, which we take only in this section, and in infinite volume, the even-odd
splitting of the coefficients of a local single-trace operator should tend, deep in the chain, to the mass of
the lightest glueball that the operator creates when the theory confines, and to zero in the plasma. The small
Wilson loop is such an operator for the coefficients with $n\ll\beta/L$, for which it reduces to
$\mathrm{tr}\,F_{xy}^{2}$, and the lightest glueball it creates is the scalar.

In the confined phase of a pure gauge theory we assume that at leading order in $1/N$ the system is a gas
of free glueballs, in which a single-trace gauge-invariant operator acts as a sum of free glueball fields:
it creates or annihilates a glueball, while scattering a thermal one, which can transfer an arbitrarily
small energy, is suppressed by $1/N$. Sitting at a point of infinite space, the operator creates glueballs
with every momentum, so that at leading order in $1/N$ the density of its connected correlator vanishes
below the mass $m_{G}$ of the lightest glueball it creates and is continuous above it. By \eqref{eq:sgap}
its coefficients then alternate without end, with $s=\beta m_{G}/2\pi$. With the mass that the scalar
glueball has at zero temperature, lattice determinations of $m_{G}/\sqrt{\sigma}$ and $T_{c}/\sqrt{\sigma}$
give $m_{G}/T_{c}\simeq5.3$ for $SU(3)$ and $5.2$ at large $N$
\cite{Lucini:2003zr,Athenodorou:2020ani,Athenodorou:2021qvs}, and so $s\simeq0.83$ just below the
transition. The two branches are then separated by $m_{G}\simeq1.7\,\pi T$, more than the step between
consecutive coefficients, and the chain is no longer monotonic.

In the plasma the Wilson loop can instead absorb one of the $O(N^{2})$ thermal gluons and emit another of
nearly the same energy, at leading order in $1/N$ and whether or not the gluons have a mass, so that its
density does not vanish at zero frequency. We have seen this at high temperature, at leading order and, for a
small loop, in the estimate of Section~\ref{sec:sun-small-lanczos} at order $g^{6}$: the alternation dies out,
and since the chain is then smooth, \eqref{eq:Klate} makes the rate approach its limit from above. The
criterion thus concerns colour and not only mass: a singlet operator can create a single glueball, itself a
singlet, but must act on at least two gluons, and no gluon mass would then open a gap. The density of another
operator may vanish at zero frequency, as that of a time derivative does, but if it has no gap the splitting
still tends to zero, as for the Maxwell loop.

\begin{figure}[htbp]
  \centering
  \includegraphics[width=\linewidth]{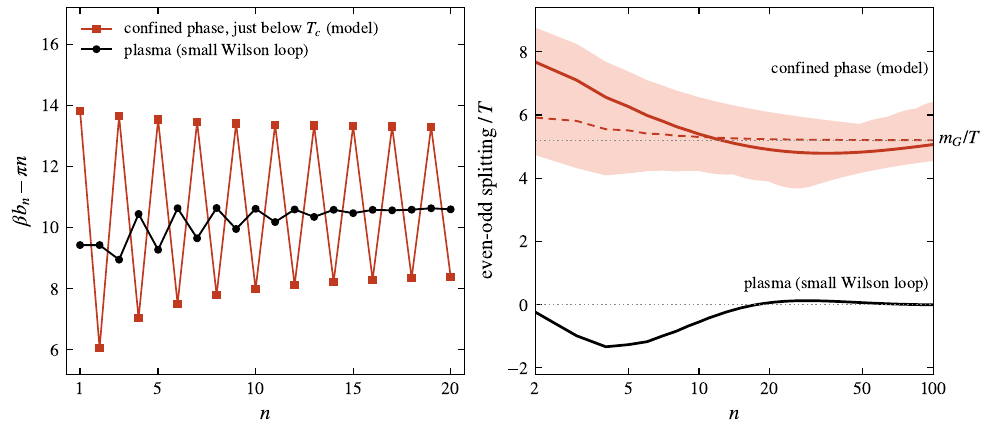}
  \caption{Lanczos coefficients on the two sides of the deconfinement transition. Left: $\beta b_{n}-\pi n$
  in the confined phase just below $T_{c}$, in the model of the text (squares), and in the plasma, for the
  small Wilson loop at leading order (circles). Right: the even-odd splitting
  $(-1)^{n+1}[b_{n}-\tfrac{1}{2}(b_{n-1}+b_{n+1})]$ of the same two chains in units of $T$ (solid), and that
  of the solvable chain \eqref{eq:gapchainh} with $h=4$ and the same gap (dashed). The band shows the
  sensitivity to the parameters of the model, for $m_{1}/m_{G}$ between $1.2$ and $1.9$ and weights of the
  lightest glueball up to three times larger or smaller; the dotted lines mark $m_{G}/T=5.2$ and zero.}
  \label{fig:deconf}
\end{figure}

Figure~\ref{fig:deconf} compares the two phases. For the confined one we use a model in which the operator
creates a whole tower of free glueballs, equally spaced in mass squared from $m_{0}=m_{G}$ upwards,
\begin{equation*}
  f(\omega)\propto\frac{1}{\sinh(\beta|\omega|/2)}\sum_{i\ge0}m_{i}^{4}\,\sqrt{\omega^{2}-m_{i}^{2}}\;
  \theta(|\omega|-m_{i}).
\end{equation*}
Each term is the density of a free field at a point of space, and the weights reproduce the tail
$|\omega|^{7}e^{-\beta|\omega|/2}$ of the small loop. We take $m_{G}=5.2\,T$, and $m_{1}=1.5\,m_{G}$ as for
the tensor glueball on the lattice \cite{Athenodorou:2021qvs}. From the tenth coefficient to the hundredth
the splitting is then within 8 per cent of $m_{G}$, and within 30 per cent when $m_{1}/m_{G}$ is varied
between $1.2$ and $1.9$ and the weight of the lightest glueball by up to a factor of three either way; it
approaches $m_{G}$ slowly, through oscillations that the heavier glueballs produce. In the plasma the
splitting of the small loop at leading order is below $0.6\,T$ in magnitude from the tenth coefficient on,
and below $0.15\,T$ from the twentieth. The first few coefficients would not suffice to tell the phases
apart, since those of the plasma alternate as well; what marks the confined phase is that the alternation
persists.

If these two descriptions hold on their sides of $T_{c}$, a persistent alternation appears abruptly as the
temperature falls through $T_{c}$, and the approach to $2\pi/\beta$ becomes one from below, while the
exponent is $2\pi/\beta$ on both sides; our perturbative calculation does not reach the plasma close to
$T_{c}$, where this remains to be tested. In infinite volume deconfinement would thus be registered by the
Lanczos coefficients, not by the exponent, and only weakly by the complexity. At $\alpha t=2$ and $3$ the
complexity of the tower in Fig.~\ref{fig:deconf} grows at $\lambda/2\alpha=0.97$ and $0.94$, and that of the
chain \eqref{eq:gapchainh} with $s=0.83$ and $h=4$, the intercept $\tfrac{7}{2}$ of the small loop, at $0.95$
and $0.925$, against $1.04$ and $1.005$ without the gap. On the solvable chain $K(t)$ stays monotonic up to
$s\simeq2.1$, $\beta m_{G}\simeq13$, that is down to about $0.4\,T_{c}$. The actual masses of the glueballs
and their overlaps with the operator would change these numbers, though not, we expect, the persistent
alternation.

The proposal has two conditions. One is large $N$: at finite $N$ the scattering of thermal glueballs puts a
weight of order $1/N^{2}$ below $m_{G}$, and the criterion then concerns the first many coefficients rather
than the infinitely deep chain. The other is a single-trace operator. If $X$ is one, with its thermal
average subtracted, the connected correlator of $X^{2}$ is at leading order in $1/N$ proportional to the
square of that of $X$, and its density $f*f$ does not vanish at zero frequency even in the confined phase,
since $f*f(0)=\int f^{2}>0$: $X^{2}$ can absorb one thermal glueball and emit another of nearly the same
energy, the mechanism by which two gluons fill the origin for the Wilson loop at leading order
(Section~\ref{sec:sun-finite}).

The alternation itself has been seen in two confined systems, although not proposed as a criterion. In
the confining holographic background of \cite{Anegawa:2024} the even and the odd coefficients form two
branches that become parallel deep in the chain, the sooner the larger the compact space (Fig.~6 there).
In an Ising chain whose long-range interactions bind domain walls into mesons, the lightest meson leaves
a gap and the coefficients stagger at low temperature; as the temperature rises, transitions between
thermally excited states fill the gap and the staggering fades \cite{Jiang:2026} (Fig.~4 there), an
effect that large $N$ suppresses in a gauge theory. The bounded complexity that marks the confined phase
on a compact space
\cite{Anegawa:2024} rests on a different mechanism, the discreteness of the spectrum there. As noted in
\cite{Anegawa:2024}, in infinite space the continuum of momenta keeps the growth exponential even with a
gap, and in their deconfined phase the complexity grows with the exponent $2\pi/\beta$ at strong
coupling, as ours does at weak coupling. The oscillations of complexity found in confining holographic
backgrounds at zero temperature \cite{Fatemiabhari:2026,Chatzis:2026} lie at the other end,
$s\to\infty$.

\section{Summary and discussion}
\label{sec:summary}

We have studied Krylov complexity of Wilson loops at finite temperature, together with two simpler operators
on the same contour. The scalar loop is a scalar field integrated round a square, free or with a quartic
self-interaction. The Maxwell loop is the magnetic flux through that square in free Maxwell theory, which is
the abelian Wilson loop at leading order in its charge. We have treated the Wilson loop of $SU(N)$ Yang-Mills
theory through order $g^{6}$ when it is small, and at leading order for any size. To our knowledge this is the first
direct computation of Krylov complexity in Yang-Mills field theory, for any operator, and the first direct
study of loop operators, Wilson loops among them.

The central result is that the dimension and the size of an operator, and the interactions of the theory, can
be read off from the Lanczos coefficients and from Krylov complexity, some of them exactly. The dimension of a local operator
sets the intercept of the coefficients. The size of a nonlocal operator sets the period of an oscillation
of the coefficients, erases the local intercept and delays the onset of the exponential growth. A
mean-field interaction opens a gap, which the coefficients record exactly and which changes how the growth
rate approaches $2\pi/\beta$, while interactions between the quanta that the operator creates move the
onset, in Yang-Mills theory to earlier times. In the complexity these effects
appear in two features: the onset of the exponential growth, a Euclidean
quantity set by the first coefficients, and the approach of the growth rate to $2\pi/\beta$, a spectral
quantity set by the density at low frequency. Table~\ref{tab:summary} collects these effects
theory by theory; the local operator to which the loop reduces when it is small is the reference
that isolates the effect of nonlocality.

\begin{table}[!t]
  \centering
  \small
  \renewcommand{\arraystretch}{1.2}
  \setlength{\tabcolsep}{4pt}
  \caption{The imprint of each ingredient on the Lanczos coefficients ($b_{n}$) and on Krylov complexity
  ($K$), theory by theory. Intercepts are in units of $\pi/\beta$, $\beta b_{n}\simeq\pi(n+\text{intercept})$,
  $f(\omega)$ is the spectral density, $\mathrm{gd}(x)=2\arctan\tanh(x/2)$, and ``onset'' is that of the exponential growth of $K$. In every case the slope is $\pi/\beta$ and
  $\lambda_{K}=2\pi/\beta$.}
  \label{tab:summary}
  \vspace{6pt}
  \begin{tabular}{p{0.15\linewidth}p{0.25\linewidth}p{0.25\linewidth}p{0.25\linewidth}}
  \hline
  & \raggedright Scalar loop & \raggedright Maxwell loop & \raggedright $SU(N)$ loop \tabularnewline
  \hline
  \raggedright Extent of the operator &
  \raggedright $b_{n}$: intercept $\tfrac{1}{2}\to0$; an oscillation of period $\pi/\mathrm{gd}(\pi L/\beta)$.
  $K$: later onset, through a smaller $b_{1}$. &
  \raggedright $b_{n}$: intercept $\tfrac{3}{2}\to0$; the scalar oscillation with opposite sign; a weaker
  alternation. $K$: later onset, but ahead of the scalar loop. &
  \raggedright At leading order. $b_{n}$: intercept $\tfrac{7}{2}\to\tfrac{1}{2}$; an oscillation decaying as
  $n^{-1/2}$. $K$: ahead of the Maxwell loop. \tabularnewline
  \raggedright Interaction &
  \raggedright A thermal mass, which opens a gap. $b_{n}$: an alternation equal to the gap. $K$: onset
  nearly unchanged; rate approached from below, after a plateau. &
  \raggedright None. &
  \raggedright The thermal mass cancels at this order; the rest is mainly gluon exchange (the kite). $b_{n}$: $b_{1}$
  larger by 3 per cent per unit $g^{2}N$, the first
  coefficients reshaped. $K$: faster early growth, earlier onset; rate approached from above.
  \tabularnewline
  \raggedright Local operator &
  \raggedright $\phi$, $\Delta=1$: intercept $\tfrac{1}{2}$. $f(0)>0$. $K$: rate approached from above. &
  \raggedright $B_{z}$, $\Delta=2$: intercept $\tfrac{3}{2}$. $f\propto\omega^{2}$ at small $\omega$, as a
  uniform potential has no circulation. $b_{n}$: an alternation $\propto1/\ln n$ of fixed sign. $K$: rate approached
  from below, as $t^{-2}$. &
  \raggedright $F^{a}_{xy}F^{a}_{xy}$, $\Delta=4$: intercept $\tfrac{7}{2}$. Two gluons, so $f(0)>0$ and no
  persistent alternation. $K$: rate approached from above. \tabularnewline
  \raggedright Anomalous dimension &
  \raggedright None at this order. &
  \raggedright None. &
  \raggedright Short-distance logarithm with coefficient $-1/6$ ($11/3$ for $F^{2}$), for a mixture of
  $F^{2}$, $\Theta_{\mu\nu}$ and a Weyl-type operator. $b_{n}$: a
  small upward shift of the deep coefficients. $K$: a few per cent of its change. \tabularnewline
  \hline
  \end{tabular}
\end{table}

\paragraph{The scalar loop.}
In the scalar loop the size of the operator and the interaction leave separate imprints. The size acts on
the beginning of the chain and on when the growth sets in. Integrating the field over a contour, however
small, softens the short-distance singularity of the correlator and removes the intercept of the local
field. Pairs of points on opposite sides of the loop produce an echo at $t\simeq L$, which the chain turns
into an oscillation whose period measures $L$ in units of the thermal wavelength. And by averaging out
wavelengths shorter than $L$ the contour lowers the first Lanczos coefficient, and so delays the onset. The
interaction acts at this order through the thermal mass, because the operator is linear in the field. The
mass opens a gap in the spectral density, and the coefficients alternate between two branches separated deep in
the chain by exactly the gap, for any contour and without disturbing its oscillation. It hardly moves the onset;
instead the growth rate approaches $2\pi/\beta$ from below, after a plateau whose deficit grows as the
square of the mass.

\paragraph{The Maxwell loop.}
The Maxwell loop shows that the structure of the operator, and not only the dynamics, can decide how
$2\pi/\beta$ is approached. The flux is the circulation of the gauge potential round the loop. A potential
of long wavelength is nearly uniform across the loop, so that what it adds along one side it takes back
along the opposite one, and the spectral density of the flux vanishes at zero frequency for every size of
the loop. The coefficients then alternate with a fixed sign, and the rate approaches $2\pi/\beta$ from
below: the effect that the interaction had on the scalar loop, produced here in a free theory. The chain
still tells the two apart, since the alternation produced by a zero decays, as $1/\ln n$, while that of a
gap persists. For the local limit, the magnetic field, the chain and the late-time complexity are known in
closed form, and the complexity tends to twice that of the local scalar field. The contour acts as for the
scalar, with its oscillation reversed, because pairs of points on opposite sides of a closed loop have
opposite tangent vectors. The Maxwell loop stays ahead of the scalar loop of the same size by a nearly
constant margin, since by suppressing long wavelengths it has a larger first coefficient.

\paragraph{The $SU(N)$ loop.}
In the Yang-Mills loop the interaction leaves its imprint on the onset of the growth rather than on the
approach to its rate, the reverse of the scalar theory. At leading order the loop is the square of the
magnetic flux. Being made of two gluons, which can carry an arbitrarily small net energy, it has a density
that does not vanish at zero frequency, as the square of the flux has in free Maxwell theory: the
alternation of the Maxwell loop disappears, and the rate is approached from above. Being a square, it also
has at least twice the complexity of the flux at every time, which puts its growth ahead by at least
$\beta\ln2/2\pi$, most of the lead we find. The size of the loop lowers the intercept from $\tfrac{7}{2}$
to $\tfrac{1}{2}$, the largest reduction of the three theories, and the oscillation of the contour now
decays, as $n^{-1/2}$, because the echoes of the two gluon lines partly average out.

At order $g^{6}$, for a small loop, the thermal mass, which produced the alternation of the scalar, cancels
in the correlator: the commutator term of the field strength removes what the self-energy adds. A mass
would in any case open no gap here, since two gluons fill the density at zero frequency whether or not they
are massive; we estimate that the interactions lower that density by about nine per cent per unit of
$g^{2}N$, consistent with no gap. What remains, mainly the exchange of a gluon between the two gluons that
the loop emits, raises the first Lanczos coefficient, by 3.1 per cent per unit of $g^{2}N$, and reshapes
the first twenty or so. The complexity grows faster at early times, and its exponential growth begins
earlier, at first order by $0.0018\,g^{2}N\beta$, an amount set almost entirely by the first coefficient. In the deep
chain, finally, even a small loop remembers its plane: it reduces to one component of
$F_{\mu\nu}F_{\rho\sigma}$, not to the scalar $F^{2}$, and so to a fixed mixture of $F^{2}$ (the trace anomaly), the traceless
energy-momentum tensor and an operator with the symmetries of the Weyl tensor, which flips the helicity of
a gluon; their anomalous dimensions differ. At first order the coefficients register their weighted
average, $-1/6$ in units in which the scalar $F^{2}$ has $11/3$, small because the trace anomaly and the
third operator nearly cancel.

\paragraph{General conclusions.}
Nonlocality, and with it the size of the operator, acts in the same way in all three theories. Once $n$
exceeds about $\beta/L$, the intercept of the local operator gives way to a value fixed by the geometry and by
the number of field lines, and the coefficients oscillate with a period that depends only on $L/\beta$ and so
records the size of the operator. The sign of the oscillation reflects how the operator weighs pairs of points
on opposite sides, and its decay the number of field lines. The larger the operator, the later its complexity
begins to grow, through a smaller first coefficient.

Interactions act in two ways in the theories studied here. A mean field, such as the thermal mass of the
scalar, opens a gap. The coefficients record it exactly, as the splitting of their two branches, and the growth
rate as a slow approach to $2\pi/\beta$ from below.
Interactions between the quanta that the operator creates act on the first coefficients and so on the onset,
which in Yang-Mills theory they bring forward. The dimension of a local operator fixes the intercept,
$\Delta-\tfrac{1}{2}$ by \eqref{eq:tail}, and with it the additive constant of the complexity at late times; an
anomalous dimension shifts the intercept logarithmically and governs the deep chain, with a small effect on the
complexity. Nonlocality, interactions and dimensions thus act on largely separate features of the chain, and
each can be read off on its own.

The exponent is $2\pi/\beta$ in every case we study, as the universal slope of the
coefficients implies for a smooth chain \cite{Dymarsky:2021bjq,Avdoshkin:2022xuw}; for a gap, where earlier
numerical work found a smaller growth rate at the times it reached
\cite{Avdoshkin:2022xuw,Camargo:2022rnt}, we have shown this in the
continuum description of the chain. Our results add nonlocal operators, gauge-invariant operators and
interacting theories to the evidence.

\paragraph{Krylov complexity and chaos.}
Krylov complexity is used as a probe of chaos because its exponent bounds the Lyapunov exponent, as shown
at infinite temperature and conjectured at finite temperature \cite{Parker2019}. In a thermal field theory
the exponent measures the spreading of an operator over a continuum of frequencies, which takes place even
in a free theory, where an operator linear in the fields never grows in the number of quanta it involves;
this is why it is the same for local and nonlocal operators, free or interacting, and why the information
on the dynamics must be sought in the two quantities beneath it, the onset and the approach.

The offset $t_{0}$, the analogue of a scrambling time (Section~\ref{sec:general-late}), records when the
growth sets in. A loop averages out the wavelengths shorter than its size, and with them the high
frequencies that drive the first steps along the chain, so that its complexity begins to grow later than
that of a local operator. Since this happens already in the free theories, it characterises the probe: an
extended operator begins to spread later, while the system is no less chaotic for it. Comparing an operator with itself in the free theory, as we have done
throughout, removes this dependence and isolates the dynamics, and the two kinds of interaction then acquire
a clear meaning for chaos. A reduced slope of $\ln K$ in a gapped theory reflects missing low frequencies
rather than weaker chaos, as the free Maxwell loop, which approaches $2\pi/\beta$ from below with no
interaction at all, confirms; and in Yang-Mills theory the interactions of the gluons that the loop creates
make the operator begin to spread sooner.

These dynamical signals are of first order in the coupling and come from the hard thermal scale, whereas at
weak coupling the Lyapunov exponent follows from collisions between quasiparticles and from the soft scales:
it is of order $\lambda^{3/2}T$ in a large-$N$ scalar theory \cite{Stanford:2016}, and of order $g^{2}T$ for
the soft, classical modes of a gauge field \cite{Muller:1992iw}. The offset has, moreover, a practical
advantage: in the cases we have quantified it is set almost entirely by $b_{1}$, and $b_{1}^{2}$ is the
curvature of the normalised Euclidean correlator at the midpoint of the thermal circle, accessible to
non-perturbative Euclidean methods, such as lattice simulations, without analytic continuation.

\paragraph{Krylov complexity and deconfinement.}
The general rules suggest a diagnostic of deconfinement in infinite volume, which we propose in
Section~\ref{sec:sun-deconf}: the persistent even-odd alternation of the Lanczos coefficients of a local
single-trace operator at large $N$. In the confined phase, described at leading order in $1/N$ by free
glueballs, the density of such an operator has a gap at the mass $m_{G}$ of the lightest glueball it
creates, so that its coefficients alternate without end, with branches separated by $m_{G}$, and the growth
rate approaches $2\pi/\beta$ from below. In the plasma our Wilson loops can instead absorb one gluon and
emit another of nearly the same energy; their density does not vanish at zero frequency, the alternation
dies out and the rate is approached from above. Unlike the bounded complexity of the confined phase on a
compact space \cite{Anegawa:2024}, which rests on the discreteness of the spectrum, the alternation survives
in infinite volume, where the exponent is $2\pi/\beta$ in both phases. In a model of the confined phase with
a whole tower of glueballs the splitting is within 30 per cent of $m_{G}$ from the tenth coefficient to the
hundredth. The complexity itself responds only weakly near the transition; in a solvable model of the
gapped chain it oscillates, as in confining holographic backgrounds \cite{Fatemiabhari:2026}, only far below
it. The proposal remains to be tested on the
actual chain of the confined phase and on the plasma close to the deconfinement temperature, which our
perturbative calculation does not reach; both require spectral densities from lattice simulations or
holography.

\paragraph{Scope.}
The general results of Section~\ref{sec:general} follow from the analyticity of the thermal correlator and
from the shape of its spectral density, under hypotheses stated there, among them the smoothness of the
chain for the late-time form and the tail of the growing modes for the law of approach under a gap; they
hold well beyond the theories studied here. The results for the three theories are exact for the Maxwell
loop, exact in the size of the loop and in the thermal mass for the scalar loop, whose gap is that of the
quasiparticle and is filled at order $\lambda^{2}$, and perturbative for the $SU(N)$ loop, where they are
first-order coefficients in $g^{2}N$, stable under the prescriptions we compare for $g^{2}N\lesssim1/2$ and,
for the first coefficient and the complexity, up to $g^{2}N\approx2$; an estimate of the truncation error at
such couplings would require the next order. The deep chain at larger couplings depends on higher orders,
the soft scales $gT$ and $g^{2}T$ are not resolved, and the loop of finite size is treated at leading order.
The division of the $SU(N)$ correction among the diagrams is that of Feynman gauge; every conclusion about
the total is gauge independent.

\paragraph{Outlook.}
The most direct extension is the $SU(N)$ loop of finite size beyond leading order, where the exchanges
between the two loops build up the exponential of the holonomy and the coefficients beyond $n$ of order
$\beta/g^{2}NL$ require their resummation; this would show how nonlocality and interactions combine when
neither is small. For the small loop, the running of the three parts of the operator beyond leading
logarithms, together with the thermal correction of the next order, would make the deep chain quantitative
at larger couplings. The soft scales $gT$ and $g^{2}T$, at which perturbation theory has to be reorganised
and the magnetic sector becomes non-perturbative \cite{Linde:1980ts,Laine:2016hma}, act on the spectral
density at low frequency, and so on the approach to $2\pi/\beta$. They are also the scales of damping and of
the chaos of the soft gauge fields, so it is there that the chain could begin to register chaos; for loops
larger than the magnetic length they bring in the area law of spatial Wilson loops, and dimensionally
reduced effective theories \cite{Laine:2016hma} are the natural framework for all of these.

Non-perturbatively, the small loop is, up to normalisation, a spatial plaquette. Euclidean correlators of
plaquettes in the plasma are measured in lattice simulations \cite{Meyer:2007ic}, though summed over space;
that of two parallel plaquettes at the same point would need a dedicated measurement, and its curvature at
the midpoint, $b_{1}^{2}$, could be compared with the free value $(4\pi/\beta)^{2}$ and with the first-order
increase found here, 6.1 per cent per unit of $g^{2}N$. At strong coupling, where the Lyapunov exponent
itself reaches $2\pi/\beta$ \cite{Shenker:2013pqa,MSS2015}, Wilson loops are computed holographically
\cite{Maldacena:1998im,Brandhuber:1998bs}, and a small loop is again a sum of local operators, with
coefficients fixed by the exchange of supergravity modes \cite{Berenstein:1998ij}; its chain would test
whether the separation of roles found here survives when the dynamics is maximally chaotic.

Deconfinement suggests two sharper tests. A Wilson loop that winds around a compact spatial direction
creates electric flux, whose energy is close to $\sigma L$ in the confined phase, and its chain might then
measure the string tension; whether the gap closes in the plasma needs an argument of its own, since the
loop is charged under the spatial centre symmetry rather than the temporal one that deconfinement breaks,
and spatial loops keep an area law above $T_{c}$ \cite{Bali:1993tz}. And free Yang-Mills theory on a
three-sphere deconfines at large $N$ at a Hagedorn temperature \cite{Sundborg:1999ue,Aharony:2003sx}, where
the chain of $F^{2}$ can be computed exactly on both sides of the transition, with a gap of $4/R$ below it;
since the spectrum is discrete in both phases at zero coupling, the complexity is periodic on either side,
and the transition is visible only in the coefficients. Finally, the general results apply equally to other
nonlocal operators, such as 't~Hooft loops, surface operators and light-ray operators.

\acknowledgments
I would like to thank Michael Smolkin for guidance, extensive discussions, useful insights and comments on the manuscript. I would also like to thank Barel Skuratovsky for discussions. This work was supported in part by BSF Grant No.~2022113, ISF Grant No.~2526/25, NSF-BSF Grant No.~2022726, and Israel's Council for Higher Education.

\appendix

\section{Krylov chains: derivations}
\label{app:chains}
\label{app:chains-late}
\label{app:chains-alt}

This appendix derives the general results of Section~\ref{sec:general}, and the bound
\eqref{eq:KWbound} of Section~\ref{sec:sun-finite}, and describes how they were checked. Throughout, $\alpha=\pi/\beta$.

\paragraph{The late-time form.}
Differentiating \eqref{eq:Kdef} with \eqref{eq:chain} gives
$\dot{K}=2\sum_{n}b_{n+1}\varphi_{n}\varphi_{n+1}$, and differentiating once more,
\begin{equation*}
  \ddot{K}=2\sum_{n}b_{n+1}^{2}\bigl(\varphi_{n}^{2}-\varphi_{n+1}^{2}\bigr)
  +2\sum_{n}\bigl(b_{n}b_{n+1}\varphi_{n-1}\varphi_{n+1}-b_{n+1}b_{n+2}\varphi_{n}\varphi_{n+2}\bigr).
\end{equation*}
The second sum telescopes to zero, since $b_{0}=0$, and the first is \eqref{eq:Kddot}. For a smooth
chain, $b_{n}=\alpha(n+\gamma)+c/n+r_{n}$ with $r_{n}=O(n^{-2})$, one has
$b_{n+1}^{2}-b_{n}^{2}=\alpha^{2}(2n+2\gamma+1)+\epsilon_{n}$, where
$\epsilon_{n}=2\alpha[(n+1)r_{n+1}-nr_{n}]+O(n^{-2})$ tends to zero: it is $O(1/n)$ in general and
$O(n^{-2})$ if also $r_{n+1}-r_{n}=O(n^{-3})$. Hence
$\ddot{K}=4\alpha^{2}(K+\gamma+\tfrac{1}{2})+R(t)$, with $R=2\sum_{n}\epsilon_{n}\varphi_{n}^{2}$. An alternating remainder, $c(-1)^{n}/n$, would instead leave a bounded oscillating term in
the difference of squares, which is why alternating chains are treated separately below. $R$ tends to
zero if the wave packet leaves every finite set of sites, which it does when $f$ is absolutely
continuous, since $\varphi_{n}(t)$ at fixed $n$ then decays by the Riemann-Lebesgue lemma; the
solution is then \eqref{eq:Klate}, with an amplitude $A$ that depends on the whole chain.

The kernel $W_{n}=\partial\ln A/\partial b_{n}$ of \eqref{eq:kernel} follows from first-order
perturbation theory of \eqref{eq:chain}. For the reference chain with $h=1$ it is
$b_{n}W_{n}=8n(n+1)/(2n-1)(2n+1)(2n+3)$, which tends to $1/n$. For the leading-order chain of the
small $SU(N)$ loop, whose kernel enters Section~\ref{sec:sun-small-krylov}, we have computed $W_{n}$
for $n\le160$ by finite differences of the evolution, with relative steps $2\times10^{-5}$ in $b_{n}$
and the amplitude read off at $t=1.2\,\beta$; the same procedure reproduces the closed form for $h=1$
to $10^{-3}$, the accuracy of the differences.

The chains are evolved with a Chebyshev expansion of the propagator of \eqref{eq:chain} on a window
of $N$ sites that grows with the wave packet, $N\propto e^{2\alpha t}$, to $N=5.4\times10^{5}$ at
$\alpha t=5.5$. For $b_{n}=\alpha\sqrt{n(n+1)}$ the result reproduces $K=2\sinh^{2}\alpha t$ to
$2\times10^{-11}$, and the probability on the last two per cent of the window stays below $10^{-9}$.

\paragraph{Alternating chains.}
On an even site, \eqref{eq:chain} with \eqref{eq:altchain} reads
$\partial_{t}\varphi_{n}=\alpha(n+\gamma)(\varphi_{n-1}-\varphi_{n+1})-\alpha\varphi_{n+1}
-\alpha s(\varphi_{n-1}+\varphi_{n+1})$, and on an odd site the same with $s\to-s$. If the amplitudes on
the odd sites are a smooth function $\varphi_{\rm o}(n)$, then $\varphi_{n\pm1}=\varphi_{\rm o}\pm
\partial_{n}\varphi_{\rm o}+\dots$, and up to terms of relative order $1/n^{2}$
\begin{equation*}
  \partial_{t}\varphi_{\rm e}=-2\alpha\Bigl[\Bigl(n+\gamma+\frac{1}{2}\Bigr)\partial_{n}+\frac{1}{2}+s\Bigr]\varphi_{\rm o}.
\end{equation*}
In $y=\ln(n+\gamma+\tfrac{1}{2})$, and with $u=e^{y/2}\varphi_{\rm e}$, $v=e^{y/2}\varphi_{\rm o}$, this is
the first equation of \eqref{eq:dirac}; the odd sites give the second. Each sublattice carries half of
the sites, which gives the expression for $K$. A slowly varying $s(y)$ adds no further terms at this
order.

\paragraph{Constant alternation.}
With $\xi=e^{y/2}(u,v)$ the equations have constant coefficients, and a mode $e^{iky}$ of $\xi$ evolves
with the matrix $\alpha\bigl(\begin{smallmatrix}0&1-2ik-2s\\1-2ik+2s&0\end{smallmatrix}\bigr)$, whose
eigenvalues are $\pm\Omega(k)$ of \eqref{eq:Omega}. Since
$K+\gamma+\tfrac{1}{2}=\int dy\,(\xi_{u}^{2}+\xi_{v}^{2})/2$, Parseval's theorem gives \eqref{eq:Kgap} once
the decaying modes have died out, with $S(k)$ the weight of the growing mode in the data. Without
alternation the packet at late times is rigid: from \eqref{eq:sl2r},
$(n+h)\varphi_{n}^{2}\propto e^{2hz}\exp(-2e^{z})$ with $z=y-2\alpha t+\mathrm{const}$, and the Fourier
transform of the corresponding $\xi$ gives $S(k)\propto|\Gamma(h+\tfrac{1}{2}+ik)|^{2}$, which decays as
$|k|^{2h}e^{-\pi|k|}$. Expanding $\mathrm{Re}\,\Omega$ to first order in $s^{2}$ under this weight gives
\eqref{eq:plateau}. At late times the integral \eqref{eq:Kgap} is dominated by large $|k|$, where
$\mathrm{Re}\,\Omega\simeq\alpha(1-s^{2}/2k^{2})$, and the saddle of
$-\pi k-\alpha ts^{2}/k^{2}$ at $k=(2\alpha ts^{2}/\pi)^{1/3}$ gives \eqref{eq:stretched}. With a tail $e^{-c|k|}$ the saddle is at
$k=(2\alpha ts^{2}/c)^{1/3}$ and the deficit of the rate is $(2c^{2}s^{2})^{1/3}/4(\alpha t)^{2/3}$, while
a tail $e^{-c|k|^{\nu}}$ gives a deficit that falls as $t^{-2/(\nu+2)}$.

We have checked these statements on the chain \eqref{eq:gapchain}. The polynomials orthogonal with
respect to \eqref{eq:gapdensity} are, as functions of $p^{2}=\omega^{2}-m^{2}$, the continuous dual Hahn
polynomials with parameters $(m/2\alpha,\tfrac{1}{2},1)$ \cite{KLS}, whose recurrence gives
\eqref{eq:gapchain}; the discretised Lanczos procedure applied to \eqref{eq:gapdensity} reproduces
\eqref{eq:gapchain} to $2\times10^{-15}$ for $n\le300$. We evolved this chain exactly to $\alpha t=5.5$
for $s=m/2\alpha=\tfrac{1}{4},\tfrac{1}{2},1,2$ and stored the wave function at several times. From a
snapshot at $\alpha t_{1}$ the continuum equations predict $K$ at later times; from $\alpha t_{1}\ge4.5$
the prediction agrees with the exact evolution to a few parts in $10^{5}$. For the chain without
alternation the weight extracted from a snapshot reproduces $|\Gamma(\tfrac{3}{2}+ik)|^{2}$ to $10^{-5}$
for $|k|\le6$. With alternation the extracted weight is resolved up to $|k|\approx6$; a fit of
$k^{P}e^{-ck}$ with both $P$ and $c$ free on $3\le k\le5$ gives $c/\pi=1.00$ and $1.02$ for
$s=\tfrac{1}{4}$ and $\tfrac{1}{2}$, and $1.08$ and $1.17$ for $s=1$ and $2$, for which that range is
not yet asymptotic. The continuation shown in Fig.~\ref{fig:rate} uses the weight extracted at
$\alpha t=5.5$, with its tail beyond $|k|=4.5$ replaced by a fit of the form $k^{P}e^{-\pi k}$ on
$3\le k\le5$; the power $P$ comes out close to $2h$ for $s\le\tfrac{1}{2}$, and the asymptotic law
\eqref{eq:stretched} does not depend on it. The continuation is fixed by the measured weight until the
mean $|k|$ of the evolved weight passes $4.5$, at $\alpha t\approx1800$, $400$, $100$ and $25$ for the
four gaps. Beyond, it depends on the tail. With its rate changed to $0.8\pi$ or $1.2\pi$, with rate and
power both fitted, or with the form $e^{-ck^{\nu}}$, $\nu=0.85$ or $1.15$, fitted on the same range,
the deficit of the rate at $\alpha t=10^{5}$ moves by up to 15, 20, 25 and 32 per cent for the four
gaps; these are the bands of Fig.~\ref{fig:rate}. The decay of the deficit survives every choice.

\paragraph{A zero at the origin.}
For $s=q/Y$ with $Y=y+y_{0}$, applying the two equations of \eqref{eq:dirac} in turn gives
\eqref{eq:susy}. For $q=1$ the even sites obey the free wave equation, $u=F(y-2\alpha t)$, and the
first equation of \eqref{eq:dirac} then fixes $v=F-Y^{-1}\mathcal{F}$, with
$\mathcal{F}(y)=-\int_{y}^{\infty}F$; inserting this in the expression for $K$ and expanding in $1/Y$
gives \eqref{eq:Kzero}, with $C_{0}=\int dz\,e^{z}F^{2}$ and $C_{1}=-\int dz\,e^{z}F\mathcal{F}$.

For the local magnetic operator the even sites are known exactly. Since $f=\omega^{2}g$ with $g$ the
density of the local field, the even orthonormal polynomials of $f$ are, up to normalisation, the
kernel polynomials $\sum_{i\le j}P^{g}_{2i}(0)P^{g}_{2i}(\omega)$ of $g$ at the origin. Hence
$\varphi^{f}_{2j}\propto\partial_{t}^{2}\sum_{i\le j}(-1)^{i}P^{g}_{2i}(0)\varphi^{g}_{2i}$. For the local
field, $P^{g}_{2i}(0)=(-1)^{i}/\sqrt{2i+1}$ and
$\varphi^{g}_{2i}=\sqrt{2i+1}\,\tanh^{2i}\alpha t\,\mathrm{sech}^{2}\alpha t$, so the sum is
$1-\tanh^{2j+2}\alpha t$, and normalisation gives \eqref{eq:phiB}. It agrees with the exact evolution
to $10^{-14}$. At late times it gives the pulse $F\propto x(x-1)e^{-x}$ with $x\propto e^{y-2\alpha t}$,
whose integrals give $C_{1}/C_{0}=\tfrac{1}{2}$; with the offset $y_{0}=\ln2+\gamma_{E}$ of
\eqref{eq:localB-asym} the result is \eqref{eq:KB}. Against the exact evolution of \eqref{eq:localB},
$(K+2)e^{-2\alpha t}$ differs from the bracket of \eqref{eq:KB} by $3\times10^{-4}$ at $\alpha t=4$ and
by $1.3\times10^{-4}$ at $\alpha t=5.5$, within the neglected terms of order $(2\alpha t)^{-3}$.

\paragraph{The response to a ripple.}
Let $f=f_{\rm s}(1+\eta)$, and let $\pi_{n}$ be the monic orthogonal polynomials of $f$ with norms
$h_{n}=\int f\pi_{n}^{2}$, so that $b_{n}^{2}=h_{n}/h_{n-1}$. To first order in $\eta$,
$\delta h_{n}=\int f_{\rm s}\eta\,\pi_{n}^{2}+2\int f_{\rm s}\pi_{n}\delta\pi_{n}$, and the second term
vanishes because $\delta\pi_{n}$ has degree below $n$. Hence
\begin{equation*}
  \delta\ln b_{n}^{2}=\langle\eta\rangle_{n}-\langle\eta\rangle_{n-1},\qquad
  \langle\eta\rangle_{n}=\frac{\int f_{\rm s}\,\eta\,\pi_{n}^{2}}{\int f_{\rm s}\,\pi_{n}^{2}}.
\end{equation*}
For the reference chain the averages of $\cos\omega\ell$ are matrix elements of the time evolution of
\eqref{eq:chain}; for $h=\tfrac{1}{2}$, for instance,
$\langle\cos\omega\ell\rangle_{n}=\mathrm{sech}(\alpha\ell)\,P_{n}(1-2\tanh^{2}\alpha\ell)$, a Legendre
polynomial whose argument is $\cos(2\,\mathrm{gd}(\alpha\ell))$. At large $n$ the polynomial oscillates
with phase $(n+\tfrac{1}{2})\,2\,\mathrm{gd}(\alpha\ell)$, which is the origin of the wavenumber in
\eqref{eq:rippledb}. For a ripple with slowly varying amplitude $\eta_{0}(\omega)$ the average is
dominated by the frequency \eqref{eq:omegastar}, at which the phase of $\pi_{n}^{2}$ in the WKB
approximation is stationary against $e^{i\omega\ell}$, and evaluating it there gives
\eqref{eq:rippledb}.

We have checked \eqref{eq:rippledb} on synthetic densities, multiplying the reference densities with
$h=\tfrac{1}{2}$ and $h=1$ by $1+\kappa\,(\omega\ell)^{-\nu}\sin(\omega\ell+\theta)$ and computing
$\partial b_{n}/\partial\kappa$ for $n\le380$. For $\nu=\tfrac{1}{2}$ the amplitude agrees with
\eqref{eq:rippledb} to $0.3$ per cent and the phase to $0.01$; for $\nu=1$, where the response is
smaller by $n^{-1/2}$ and corrections are relatively larger, the agreement is within 4 per cent and
$0.1$. The applications to the loops are described in Sections~\ref{sec:scalar-lanczos},
\ref{sec:maxwell-lanczos} and~\ref{sec:sun-finite}.

\paragraph{Products of correlators.}
If the normalised correlator is a product, $C=C_{1}C_{2}$, then at every time
\begin{equation*}
  K(t)\ge K_{1}(t)+K_{2}(t),
\end{equation*}
which, when both factors are the normalised correlator of the flux \eqref{eq:CA}, is \eqref{eq:KWbound}. Write
\eqref{eq:chain} as $\partial_{t}\varphi=M\varphi$, with $M$ real, antisymmetric and tridiagonal, and
$M_{1}$, $M_{2}$ for the chains of $C_{1}$ and $C_{2}$. On the product of their half-lines, with sites
$(i,j)$, the operator $M_{1}\otimes1+1\otimes M_{2}$ carries the site $(0,0)$ into
$\varphi^{(1)}_{i}(t)\varphi^{(2)}_{j}(t)$, whose overlap with the initial site is $C_{1}C_{2}=C$. Since
the Lanczos coefficients follow from this overlap alone, the Krylov chain of this operator from $(0,0)$
is the chain of $C$, and $K$ is the mean position on it. Each application of the operator changes
$i+j$ by one, so the first $n+1$ vectors of the Krylov basis lie in the span of the sites with
$i+j\le n$. The probability beyond site $n$ of the chain, the weight of the evolved state outside the
span of these vectors, is therefore at least its weight outside the larger span,
$\sum_{i+j>n}p^{(1)}_{i}p^{(2)}_{j}$ with $p_{i}=\varphi_{i}^{2}$. Summing over $n\ge0$, since
$K=\sum_{n\ge0}\sum_{k>n}\varphi_{k}^{2}$, gives $K\ge\sum_{i,j}(i+j)\,p^{(1)}_{i}p^{(2)}_{j}=K_{1}+K_{2}$.
This is an instance of the superadditivity of Krylov complexity under tensor products
\cite{Murugan:2026}; the argument above holds for half-infinite chains. At small $t$ both sides are
$\bigl[(b^{(1)}_{1})^{2}+(b^{(2)}_{1})^{2}\bigr]t^{2}$, and for the chains \eqref{eq:sl2r} equality holds at
all times, since $\mathrm{sech}^{2h_{1}}\alpha t\;\mathrm{sech}^{2h_{2}}\alpha t
=\mathrm{sech}^{2(h_{1}+h_{2})}\alpha t$ and $K$ is linear in $h$. On the chains of
Fig.~\ref{fig:sunloop}, evolved to $t=1.2\,\beta$, $K_{W}/2K_{A}$ exceeds one at every time; at
$t=\beta$ it is 1.06 to 1.26 for $0.1\le L/\beta\le2$.

\section{The other diagrams of order $g^{6}$}
\label{app:sun-diagrams}
\label{app:sun-simple}

This appendix collects the evaluation of the diagrams of Fig.~\ref{fig:sunsmall-diagrams} other than
the self-energy and E, which are worked out in Section~\ref{sec:sun-B}: the classes that vanish, H and
I, and the kite. It then compares the vacuum indices of the diagrams with the mixing of the operators
and, at the end, shows that the sum of the diagrams does not depend on the gauge
(Appendix~\ref{app:sun-gauge}). Except there we work in Feynman gauge, with the conventions of
Section~\ref{sec:sun}: we set $\beta=1$ where convenient, write $x=(\tau,\vec{0})$ for
the position of the later operator, quote $\mathfrak{G}_{1}$ in the normalisation of \eqref{eq:Gsmall},
and mark by ``mod $\mathfrak{G}_{0}$'' where multiples of the leading order have been dropped. Every
class carries the colour factor $f^{abc}f^{abc}=Nd_{A}$. The classes exhaust the connected
contributions at this order: expanding the operator as in \eqref{eq:O012} and the action to second
order in $g$, every Wick contraction of $\langle O_{0}O_{0}S_{3}S_{3}\rangle$,
$\langle O_{0}O_{0}S_{4}\rangle$, $\langle O_{1}O_{1}\rangle$, $\langle O_{1}O_{0}S_{3}\rangle$ and
$\langle O_{2}O_{0}\rangle$ (and mirror images) falls into one of them, as we have confirmed by an
explicit enumeration.

All diagrams are built from the contractions \eqref{eq:Kvec} of $F_{0,xy}$ at one of the operators
with a gauge field elsewhere, in which both operators enter with the same vector $\varepsilon(u)$.
This is the origin of the simplifications mentioned in Section~\ref{sec:sun-g6}. In the contact
diagram C the colour-stripped quartic vertex,
contracted with four legs that are all proportional to $\varepsilon$, gives
$(P\!\cdot\!P)(Q\!\cdot\!Q)-(P\!\cdot\!Q)^{2}=0$ for $P\parallel Q$. In F and G two of the
fields of $O_{2}$ contract with each other and the other two with the abelian operator at the
same spatial point; the latter contraction is $\partial_{x}D_{\beta}$ or $\partial_{y}D_{\beta}$
at $\vec{u}=0$, which vanishes by parity.

\subsection{Diagrams H and I}
\label{app:sun-HI}

In diagram H the operator at $\tau$ supplies $F_{0}$ and the two fields of $F_{1}$, the operator
at $0$ supplies two factors of $F_{0}$, and one cubic vertex of the action joins three of the
five legs; I is the mirror image, and on the thermal circle the two are equal. Two of the legs
must run directly between the operators, and by parity this line must join $F_{0}$ to $F_{0}$.
It supplies an overall factor $G_{F}(\tau)$, and the remaining three legs meet at the vertex.

The rest is easiest in momentum space. The two fields of $F_{1}$ sit at the same point and
carry identical propagators, so that the loop momenta $P$ and $Q$ of these two lines may be
exchanged. Doing so symmetrises the numerator of the vertex, and after the contraction with
the polarisations of $F_{0,xy}$ it collapses to $-\frac{3}{2}R_{\perp}^{2}$, with $R$ the momentum
of the third line and $R_{\perp}$ its component in the plane of the loop; no integration by
parts is needed. The two lines with momenta $P$ and $Q$ then form an ordinary thermal bubble,
and $R_{\perp}^{2}/R^{2}$ is the transform of the distribution $-\nabla_{\perp}^{2}D_{\beta}$,
including its contact term. Using $-\nabla_{3}^{2}D_{\beta}=\delta^{4}+\partial_{s}^{2}D_{\beta}$ and
isotropy, one arrives at
\begin{equation}
  \mathfrak{G}_{1}^{\rm H+I}=-8Nd_{A}\,G_{F}\,\mathcal{V},
  \label{eq:HIW}
\end{equation}
with the function $\mathcal{V}=D_{0}^{2}+\mathcal{F}''$ of \eqref{eq:Bpos} that also appears in the
self-energy. The first term of $\mathcal{V}$ comes from the contact term of the distribution and is
the one that enters \eqref{eq:mcancel}.

The convolution $\mathcal{F}$ can be done in closed form. We expand the three propagators in
Matsubara modes, $D_{\beta}(s,r)=T\sum_{m}e^{i\omega_{m}s}e^{-|\omega_{m}|r}/4\pi r$. The time
integral conserves frequency, and the spatial integral of three such factors depends only on
$|\omega_{m}|+|\omega_{l}|+|\omega_{m+l}|=4\pi T\max(|m|,|l|,|m+l|)$; it is logarithmically
divergent at short distance and gives $a_{0}-\ln\max(|m|,|l|,|m+l|)$, with $a_{0}$ a constant
that depends on the regulator. Summing over the ways of splitting a frequency $2\pi n$ between
two lines gives the Fourier coefficients of $\mathcal{F}$, which are elementary for $n\ge1$,
$s_{n}=a_{0}(1-n)-(n+1)\ln n+2\ln n!$. The coefficient with $n=0$ is infrared divergent: when
all three propagators are in their static mode the integrand of $\mathcal{F}$ falls off only as
$1/r^{3}$ at large distance, and the radial integral diverges logarithmically. This divergence
is independent of $\tau$, and since only $\mathcal{F}''$ enters \eqref{eq:HIW} it drops out; we
define $\mathcal{F}$ modulo a constant. The sum over $n\ge1$ can be carried out with Hurwitz's
formula for the Fourier series of $\zeta(s,a)$, and the result is
\begin{equation}
  \mathcal{F}(\tau)=\frac{\cot(\pi\tau)\,\mathcal{L}_{1}(\tau)}{16\pi^{3}}-\frac{\mathcal{L}_{2}(\tau)}{32\pi^{4}}
  +\alpha_{\mathcal{F}}D_{0}+\mathrm{const},\qquad
  \mathcal{L}_{k}(\tau)=\sum_{n\in\mathbb{Z}}\frac{\ln|\tau+n|}{(\tau+n)^{k}},
  \label{eq:Fclosed}
\end{equation}
where $\mathcal{L}_{1}$ is summed symmetrically. The additive constant carries the infrared
divergence just mentioned. The coefficient $\alpha_{\mathcal{F}}$ carries the ultraviolet logarithm, from the
region where the three propagators meet at one point; it enters $\mathcal{V}$ only through
$\alpha_{\mathcal{F}}D_{0}''=\frac{3}{2}\alpha_{\mathcal{F}}G_{F}$, that is as leading-order shape, so it is irrelevant for
the chain.

Equation \eqref{eq:Fclosed} has three properties that we use. First, its derivatives at the
midpoint are finite combinations of $\zeta(p)$, $\zeta'(p)$ and digamma values at $\frac{1}{2}$,
so all moments of \eqref{eq:HIW} are known exactly. Second, as $\tau\to0$ the image $n=0$
dominates and gives $\mathfrak{G}_{1}^{\rm H+I}\propto G_{F}^{2}\ln\tau$ with index $c=-3$, the
value quoted in Section~\ref{sec:sun-vaclog}. Third, the $T^{2}$ terms at short distance are
$-1/3$ from $D_{0}^{2}$ and $-1/6$ from $\mathcal{F}''$, in the units of
Section~\ref{sec:sun-thermal}. We have checked \eqref{eq:Fclosed} against a direct
four-dimensional integration with the coincident region $|u-x|<\epsilon$ removed: the dependence on
$\epsilon$ is $a\,D_{0}+b+O(\epsilon^{4})$, and once $a$ and $b$ are fitted the two agree to fifteen
digits.

\subsection{The kite}
\label{app:sun-kite}

The kite is the largest of the thermal effects and the most difficult diagram to evaluate. Its
structure is what allows us to compute its moments, and with them the chain, without any fit. We
first reduce its two cubic vertices to a single conserved current and identify, in closed form, the
part of the kite that depends on the gauge and the part that diverges. The full kite then reduces to
two radial integrals, the sum over the Matsubara modes of the exchanged gluon can be done in closed
form, and at the midpoint every factor has an explicit Taylor series, which gives the moments
without a cut-off.

\paragraph{The current.}
Each of the two cubic vertices, at $u$ and $v$, receives one leg from each operator; when both legs
come from the same operator the colour factor is $f^{abb}=0$. By \eqref{eq:Kvec} the two legs are
parallel. This removes the term of the vertex in which the derivative acts on the exchanged gluon,
and the identity $\varepsilon\cdot\nabla\phi=0$ removes most of what is left. The vertex reduces to
a single vector field, bilinear in the propagators from the two operators,
\begin{equation}
  X(u)=u_{\perp}^{2}\bigl(\phi_{A}\nabla\phi_{B}-\phi_{B}\nabla\phi_{A}\bigr),
  \label{eq:Xcurrent}
\end{equation}
with $u_{\perp}^{2}=u_{x}^{2}+u_{y}^{2}$, $\phi_{A}=\phi(s-\tau,\rho)$, $\phi_{B}=\phi(s,\rho)$ and
$\nabla$ the four-dimensional gradient, and the kite is the self-interaction of this current,
\begin{equation}
  \frac{\mathfrak{G}^{\rm D}_{1}}{Nd_{A}}=2\iint d^{4}u\,d^{4}v\;X_{\mu}(u)\,D_{\beta}(u-v)\,X_{\mu}(v),\qquad
  \nabla\!\cdot\!X=G_{F}(\tau)\bigl[\delta^{4}(u-x)-\delta^{4}(u)\bigr].
  \label{eq:kite}
\end{equation}
The prefactor $2$ collects the two assignments of the legs at each operator and the $1/2!$ of the
expanded action. The current is conserved away from the operators, because $\phi$ is, up to a
factor, the propagator of a free field in six dimensions, and at the two operators it has point
charges of opposite sign. In components, $X_{\tau}=(u_{\perp}^{2}/\rho^{2})A$ and
$X_{i}=(u_{\perp}^{2}/\rho^{2})\hat{u}_{i}B$, with
\begin{equation}
  A=p\,\partial_{s}q-q\,\partial_{s}p,\qquad B=p\,\partial_{\rho}q-q\,\partial_{\rho}p,\qquad
  p=\partial_{\rho}D_{\beta}(\tau-s,\rho),\quad q=\partial_{\rho}D_{\beta}(s,\rho);
  \label{eq:kiteAB}
\end{equation}
the terms in $\partial_{\rho}(1/\rho)$ cancel in the antisymmetric combinations. Both are odd under
the exchange of the two operators, $p\leftrightarrow q$, and vanish identically at $\tau=0$.

\paragraph{The gauge-dependent part and the divergent part.}
Conservation separates the gauge dependence. The gradient part of the current,
$X_{L}=\nabla\Psi$ with $\Psi=-G_{F}[D_{\beta}(u-x)-D_{\beta}(u)]$, has the divergence of $X$, so
that $X-X_{L}$ is transverse. The two parts do not mix in \eqref{eq:kite}, as one sees by moving the
derivative onto the transverse part, and the gradient part reduces to
$2G_{F}^{2}\int d^{4}u\,[D_{\beta}(u-x)-D_{\beta}(u)]^{2}$. With
$(D_{\beta}*D_{\beta})(\tau,\vec{0})=-\ln(2\sin\pi\tau/\beta)/8\pi^{2}+\mathrm{const}$ this is
elementary,
\begin{equation}
  \frac{\mathfrak{G}^{\rm D,long}_{1}}{Nd_{A}}=\frac{G_{F}^{2}}{2\pi^{2}}\,\ln\bigl(2\sin\pi\tau/\beta\bigr)
  \qquad\bigl(\mathrm{mod}\ \mathfrak{G}_{0}\bigr).
  \label{eq:kitelong}
\end{equation}
In a covariant gauge with parameter $\xi$ the propagator acquires a term
$(1-\xi)\partial_{\mu}\partial_{\nu}E_{\beta}$, with $E_{\beta}=D_{\beta}*D_{\beta}$. Contracted with
the current it gives $-2(1-\xi)\iint(\nabla\!\cdot\!X)\,E_{\beta}\,(\nabla\!\cdot\!X)$, which by the
divergence in \eqref{eq:kite} is $-(1-\xi)$ times the gradient part, so that the kite becomes
$D_{T}+\xi D_{\rm long}$. The gradient part \eqref{eq:kitelong} is therefore precisely the
gauge-dependent part of the kite. It is not a multiple of $\mathfrak{G}_{0}$, and it must cancel
against the other diagrams, as the Slavnov-Taylor identities require. The same term of the
propagator does not couple to $F_{0}$, so only lines ending on a field of $F_{1}$ or on a vertex of
the action depend on $\xi$. Diagram E is multiplied by $(1+\xi)^{2}/4$ (Section~\ref{sec:sun-B}),
which does not cancel the $\xi$-dependence of the kite either; the remainder must come from the
self-energy and from H and I. In Appendix~\ref{app:sun-gauge} we carry the
calculation through in a general covariant gauge: the dependence on $\xi$ cancels between the
diagrams identically, and with it that of the individual vacuum indices and $T^{2}$ terms. The
$T^{2}$ term of the kite is easy to extract: at short distance only the thermal constant $T^{2}/12$ of
the exchanged propagator
contributes at this order, and since $\int d^{4}u\,X_{\tau}=-1/\pi^{2}\tau^{3}$ in vacuum, it gives
the $+1/6$ quoted in Section~\ref{sec:sun-thermal}.

The ultraviolet divergence can be isolated in the same spirit. With
$\Lambda_{\mu}(u)=u_{\perp}^{2}\,\partial_{\mu}\phi(u)$, the current
\begin{equation}
  X^{\rm s}(u)=-\tfrac{1}{2}G_{F}(\tau)\bigl[\Lambda(u)-\Lambda(u-x)\bigr]
  \label{eq:Xs}
\end{equation}
has exactly the divergence of $X$, so that $X-X^{\rm s}$ is transverse, including at the operators.
Near either operator $X^{\rm s}$ falls off as the inverse cube of the distance and $X-X^{\rm s}$
only as the inverse square, and the kite splits into the self-interaction of $X^{\rm s}$ and the
remainder $4\langle X^{\rm s},D_{\beta}(X-X^{\rm s})\rangle+2\langle X-X^{\rm s},D_{\beta}(X-X^{\rm s})\rangle$,
which is ultraviolet finite. The self-interaction of $X^{\rm s}$ is simple in momentum space. Since
$\partial_{i}D_{\beta}=u_{i}\phi$, the Fourier transform of $\phi$ is $\frac{1}{2}\ln P^{2}$ up to a
constant that the derivatives in $\Lambda$ remove, with $P=(\omega_{r},\vec{p})$ and
$\omega_{r}=2\pi r/\beta$ (here and in the rest of this subsection the integer $r$ labels the
Matsubara modes of the exchanged gluon; it has nothing to do with the ratio \eqref{eq:rdef}), and
\begin{equation*}
  \tilde{X}^{\rm s}_{\mu}(P)=iG_{F}\bigl(1-e^{-i\omega_{r}\tau}\bigr)\biggl[\frac{P_{\mu}+P_{\perp\mu}}{P^{2}}-\frac{P_{\mu}\,p_{\perp}^{2}}{P^{4}}\biggr],
\end{equation*}
with $P_{\perp}=(0,p_{x},p_{y},0)$. The spatial momentum integral of the square of the bracket over
$P^{2}$ is $7/48\pi|\omega_{r}|$, so that
\begin{equation}
  \begin{aligned}
  \frac{\mathfrak{G}^{\rm D,s}_{1}}{Nd_{A}}&=\frac{7G_{F}^{2}}{12\pi^{2}}\sum_{r\ge1}\frac{1-\cos(2\pi r\tau/\beta)}{r}\\
  &=\frac{7G_{F}^{2}}{12\pi^{2}}\,\ln\bigl(2\sin\pi\tau/\beta\bigr)
  \qquad\bigl(\mathrm{mod}\ \mathfrak{G}_{0}\bigr),
  \end{aligned}
  \label{eq:kitetemplate}
\end{equation}
the divergent constant being leading-order shape. This carries the whole ultraviolet index of the
kite, $c_{D}=7/6$, of which $1$ is the gradient part \eqref{eq:kitelong} and $1/6$ transverse, in
agreement with the direct evaluation of the region near the operators, \eqref{eq:I8}. It also
carries all of the gauge dependence: in a covariant gauge the kite is
$(\xi+\frac{1}{6})(G_{F}^{2}/2\pi^{2})\ln(2\sin\pi\tau/\beta)$ plus a gauge-independent, finite
remainder.

\paragraph{Reduction to two radial integrals.}
From here to the end of this subsection we set $\beta=1$. For the full current, in Feynman gauge, we
expand only the exchanged propagator in Matsubara modes, the mode $r$ being
$e^{-|\omega_{r}|R}/4\pi R$ with $R$ the spatial distance between the vertices.
The time integrals over the two vertices then become Fourier coefficients of
the functions \eqref{eq:kiteAB}, $\hat{A}_{r}(\rho)=\int_{0}^{\beta}ds\,e^{-i\omega_{r}s}A(s,\rho)$ and
likewise $\hat{B}_{r}$, and the dependence on the plane of the loop enters only through
$u_{\perp}^{2}v_{\perp}^{2}$, whose rotational average at fixed $\rho=|\vec{u}|$, $\sigma=|\vec{v}|$
and $c=\hat{u}\cdot\hat{v}$ is $\frac{2}{15}\rho^{2}\sigma^{2}(3+c^{2})$. All angular integrations
but one are then trivial, and
\begin{equation}
  \begin{aligned}
  \frac{\mathfrak{G}^{\rm D}_{1}}{Nd_{A}}&=\frac{32\pi^{2}}{15}\sum_{r}\iint\rho^{2}d\rho\,\sigma^{2}d\sigma\,
  \Bigl[\mathcal{K}^{0}_{r}\,\hat{A}_{r}(\rho)\hat{A}^{*}_{r}(\sigma)+\mathcal{K}^{1}_{r}\,\hat{B}_{r}(\rho)\hat{B}^{*}_{r}(\sigma)\Bigr],\\
  \mathcal{K}^{j}_{r}&=\frac{1}{4\pi\rho\sigma}\int_{|\rho-\sigma|}^{\rho+\sigma}\!dR\,(3+c^{2})\,c^{j}\,e^{-|\omega_{r}|R},
  \end{aligned}
  \label{eq:kitereduced}
\end{equation}
where $c=(\rho^{2}+\sigma^{2}-R^{2})/2\rho\sigma$ and the prefactor collects the Wick weight $2$,
the two solid angles and the rotational average. The remaining angular integral terminates. With the
multipole expansion $e^{-kR}/4\pi R=\sum_{\ell}(2\ell+1)\,g_{\ell}(k;\rho,\sigma)\,P_{\ell}(c)/4\pi$,
\begin{equation*}
  g_{\ell}(k;\rho,\sigma)=k\,i_{\ell}(k\rho_{<})\,\kappa_{\ell}(k\rho_{>}),\qquad
  \kappa_{\ell}(u)=\frac{e^{-u}}{u}\sum_{a=0}^{\ell}\frac{p_{\ell a}}{u^{a}},\qquad
  p_{\ell a}=\frac{(\ell+a)!}{2^{a}a!\,(\ell-a)!},
\end{equation*}
and $i_{\ell}$ the modified spherical Bessel function, the identities
$3+c^{2}=\frac{2}{3}(5P_{0}+P_{2})$ and $c(3+c^{2})=\frac{2}{5}(9P_{1}+P_{3})$ give
$\mathcal{K}^{0}_{r}=(5g_{0}+g_{2})/3\pi$ and $\mathcal{K}^{1}_{r}=(9g_{1}+g_{3})/5\pi$ at
$k=|\omega_{r}|$, and
\begin{equation}
  \begin{aligned}
  \frac{\mathfrak{G}^{\rm D}_{1}}{Nd_{A}}&=32\pi\iint\rho^{2}d\rho\,\sigma^{2}d\sigma
  \Bigl[\frac{5M^{A}_{0}+M^{A}_{2}}{45}+\frac{9M^{B}_{1}+M^{B}_{3}}{75}\Bigr],\\
  M^{C}_{\ell}&=\sum_{r}g_{\ell}(|\omega_{r}|;\rho,\sigma)\,\hat{C}_{r}(\rho)\hat{C}_{-r}(\sigma).
  \end{aligned}
  \label{eq:kitemultipole}
\end{equation}
The term $r=0$, present only for $C=A$, has $g_{\ell}(0)=\rho_{<}^{\ell}/(2\ell+1)\rho_{>}^{\ell+1}$.
Of the eight integrations in \eqref{eq:kite}, only those over $\rho$ and $\sigma$ are left, together
with the sum over $r$, once the Fourier coefficients are known, and these are elementary, as we show
next.

\paragraph{The Matsubara sum in closed form.}
We write $\Omega=2\pi$, $\bar{\rho}=\Omega\rho$,
$\bar{\sigma}=\Omega\sigma$ and $\zeta=e^{-i\Omega\tau}$. We use the rational functions
\begin{equation*}
  \mathcal{P}_{0}(w)=\frac{w}{1-w},\quad \mathcal{P}_{1}(w)=\frac{w}{(1-w)^{2}},\quad
  \mathcal{P}_{2}(w)=\frac{w(1+w)}{(1-w)^{3}},\quad \mathcal{P}_{3}(w)=\frac{w(1+4w+w^{2})}{(1-w)^{4}},
\end{equation*}
that is $\mathcal{P}_{j}=\mathrm{Li}_{-j}$. The Fourier coefficients are convolutions of two image
sums. Splitting the inner sum into the modes below $0$, between $0$ and $r$, and above $r$, the two
tails are geometric and the finite range can be written in terms of its endpoints. For $r\ge0$ this
gives
\begin{equation}
  \begin{aligned}
  \hat{A}_{r}(\rho)&=i\,c_{A}(\rho)\,e^{-r\bar{\rho}}\bigl[U_{A}(r;\bar{\rho},\zeta)-\zeta^{r}U_{A}(r;\bar{\rho},\zeta^{-1})\bigr],\\
  \hat{B}_{r}(\rho)&=c_{B}(\rho)\,e^{-r\bar{\rho}}\bigl[U_{B}(r;\bar{\rho},\zeta)-\zeta^{r}U_{B}(r;\bar{\rho},\zeta^{-1})\bigr],
  \end{aligned}
  \label{eq:AhatU}
\end{equation}
with $c_{A}=\Omega/16\pi^{2}\rho^{4}$, $c_{B}=\Omega^{2}/16\pi^{2}\rho^{3}$, and
$\hat{A}_{-r}=\zeta^{-r}\hat{A}_{r}$, $\hat{B}_{-r}=-\zeta^{-r}\hat{B}_{r}$, $\hat{B}_{0}=0$. The
functions $U_{C}(r;\bar{\rho},w)=\sum_{d=0}^{2}u^{C}_{d}(\bar{\rho},w)\,r^{d}$ are quadratic in $r$.
With $\mathcal{P}_{j}\equiv\mathcal{P}_{j}(w)$ and $\bar{\mathcal{P}}_{j}\equiv\mathcal{P}_{j}(e^{-2\bar{\rho}}/w)$,
\begin{equation}
  \begin{aligned}
  u^{A}_{0}&=-2\mathcal{P}_{1}+2\bar{\rho}^{2}\mathcal{P}_{3}+2\bar{\mathcal{P}}_{1}+4\bar{\rho}\bar{\mathcal{P}}_{2}+2\bar{\rho}^{2}\bar{\mathcal{P}}_{3},\\
  u^{A}_{1}&=\tfrac{1}{1-w}-2\bar{\rho}\mathcal{P}_{1}-3\bar{\rho}^{2}\mathcal{P}_{2}+\bar{\mathcal{P}}_{0}+4\bar{\rho}\bar{\mathcal{P}}_{1}+3\bar{\rho}^{2}\bar{\mathcal{P}}_{2},\\
  u^{A}_{2}&=\tfrac{\bar{\rho}}{1-w}+\bar{\rho}^{2}\mathcal{P}_{1}+\bar{\rho}\bar{\mathcal{P}}_{0}+\bar{\rho}^{2}\bar{\mathcal{P}}_{1},\\
  u^{B}_{0}&=-2\bar{\rho}\mathcal{P}_{3},\qquad
  u^{B}_{1}=2\mathcal{P}_{1}+3\bar{\rho}\mathcal{P}_{2}-2\bar{\mathcal{P}}_{1}-\bar{\rho}\bar{\mathcal{P}}_{2},\\
  u^{B}_{2}&=-\tfrac{1}{1-w}-\bar{\rho}\mathcal{P}_{1}-\bar{\mathcal{P}}_{0}-\bar{\rho}\bar{\mathcal{P}}_{1}.
  \end{aligned}
  \label{eq:Ucoef}
\end{equation}
That the dependence on $r$ is only quadratic is what makes the sum over the exchanged mode
tractable. For $r\ne0$ we insert into \eqref{eq:kitemultipole}
\begin{equation*}
  g_{\ell}(r\Omega;\rho,\sigma)=\frac{\Omega}{2\bar{\rho}\bar{\sigma}}\sum_{a,b=0}^{\ell}
  \frac{p_{\ell a}p_{\ell b}}{r^{1+a+b}\,\bar{\rho}_{<}^{a}\,\bar{\rho}_{>}^{b}}
  \Bigl[(-1)^{a}e^{-r|\bar{\rho}-\bar{\sigma}|}+(-1)^{\ell+1}e^{-r(\bar{\rho}+\bar{\sigma})}\Bigr].
\end{equation*}
Together with the factor $e^{-r(\bar{\rho}+\bar{\sigma})}$ of \eqref{eq:AhatU}, every term of the
sum is then of the form $r^{d-\nu}\theta^{r}$ times a phase $1$ or $\zeta^{\pm r}$, with
$\theta_{1}=e^{-2\bar{\rho}_{>}}$ or $\theta_{2}=e^{-2(\bar{\rho}+\bar{\sigma})}$, and
$\sum_{r\ge1}r^{d}\theta^{r}/r^{\nu}=\mathrm{Li}_{\nu-d}(\theta)$. With
\begin{equation*}
  W_{d}(\zeta)=\sum_{i+j=d}u^{C}_{i}(\bar{\rho},\zeta)\,u^{C}_{j}(\bar{\sigma},\zeta^{-1}),\qquad
  V_{d}(\zeta)=\sum_{i+j=d}u^{C}_{i}(\bar{\rho},\zeta)\,u^{C}_{j}(\bar{\sigma},\zeta),\qquad d=0,\dots,4,
\end{equation*}
the sum over $r\ne0$ is
\begin{equation}
  \begin{aligned}
  M^{C}_{\ell}\big|_{r\ne0}&=\frac{2\Omega\,c_{C}(\rho)\,c_{C}(\sigma)}{\bar{\rho}\bar{\sigma}}
  \sum_{a,b=0}^{\ell}\frac{p_{\ell a}p_{\ell b}}{\bar{\rho}_{<}^{a}\bar{\rho}_{>}^{b}}
  \Bigl[(-1)^{a}\mathcal{L}^{C}_{1+a+b}(\theta_{1})+(-1)^{\ell+1}\mathcal{L}^{C}_{1+a+b}(\theta_{2})\Bigr],\\
  \mathcal{L}^{C}_{\nu}(\theta)&=\frac{1}{2}\sum_{d=0}^{4}\Bigl[\bigl(W_{d}(\zeta)+W_{d}(\zeta^{-1})\bigr)\mathrm{Li}_{\nu-d}(\theta)
  -V_{d}(\zeta)\,\mathrm{Li}_{\nu-d}(\theta/\zeta)-V_{d}(\zeta^{-1})\,\mathrm{Li}_{\nu-d}(\theta\zeta)\Bigr].
  \end{aligned}
  \label{eq:Msum}
\end{equation}
Only polylogarithms of orders $-3$ to $7$ appear, all at arguments of modulus below one for
positive radii, and the kite becomes a two-dimensional integral with no sum left. At real $\tau$,
$\zeta^{-1}=\zeta^{*}$ and $\mathcal{L}^{C}_{\nu}$ is simply the real part of
$\sum_{d}[W_{d}(\zeta)\mathrm{Li}_{\nu-d}(\theta)-V_{d}(\zeta)\mathrm{Li}_{\nu-d}(\theta/\zeta)]$; the
symmetric form \eqref{eq:Msum} is its continuation in $\tau$, which is what differentiation
requires. The same reduction can also be carried out in momentum space. There the Hankel
transforms of the Fourier coefficients are finite combinations of Lerch transcendents, and one
momentum integral and one Matsubara sum remain; we have not needed that form.

\paragraph{Regularisation and moments.}
At fixed $\tau$ the only divergence of \eqref{eq:kitereduced} is the corner where both vertices
approach one of the operators. We regulate it by $\rho,\sigma>\epsilon$. The coefficient of
$\ln\epsilon$ is proportional to $G_{F}^{2}$ and reproduces $c_{D}=7/6$, as it must by
\eqref{eq:kitetemplate}. The cut-off also leaves a non-logarithmic artefact of order $\epsilon$,
which we remove by extrapolation (Appendix~\ref{app:sun-num-kite}). Evaluated with the gradient
current $\nabla\Psi$ in place of $X$, the same reduction reproduces the closed form
\eqref{eq:kitelong} to eight digits, which tests every step of the reduction, including the
normalisation. The kite in the left panel of Fig.~\ref{fig:sunsmall-sectors} is obtained in this
way.

For the moments no cut-off is needed. At the midpoint $\zeta=-1$, and with $h=\tau-\frac{1}{2}$,
$\zeta=-e^{-i\Omega h}$, the Taylor series of every factor of \eqref{eq:AhatU}-\eqref{eq:Msum} is
explicit:
\begin{equation}
  \begin{aligned}
  \mathcal{P}_{j}(\zeta)&=\sum_{n\ge0}\frac{(-i\Omega h)^{n}}{n!}\,\mathcal{P}_{j+n}(-1),&
  \mathcal{P}_{j}(e^{-2\bar{\rho}}/\zeta)&=\sum_{n\ge0}\frac{(i\Omega h)^{n}}{n!}\,\mathcal{P}_{j+n}(-e^{-2\bar{\rho}}),\\
  \mathrm{Li}_{s}(\theta/\zeta)&=\sum_{n\ge0}\frac{(i\Omega h)^{n}}{n!}\,\mathrm{Li}_{s-n}(-\theta),&
  \mathrm{Li}_{s}(\theta\zeta)&=\sum_{n\ge0}\frac{(-i\Omega h)^{n}}{n!}\,\mathrm{Li}_{s-n}(-\theta),
  \end{aligned}
  \label{eq:midTaylor}
\end{equation}
and $1/(1-\zeta)=1+\mathcal{P}_{0}(\zeta)$. Polylogarithms of negative order at negative argument
are derivatives of the Fermi function,
$\mathrm{Li}_{-k}(-e^{-u})=-(-1)^{k}\partial_{u}^{k}(e^{u}+1)^{-1}$, and at the midpoint itself
$\mathcal{P}_{0}(-1)=-\frac{1}{2}$, $\mathcal{P}_{k}(-1)=(1-2^{k+1})B_{k+1}/(k+1)$ for $k\ge1$, with
$B_{k}$ the Bernoulli numbers. Products of these series are finite convolutions, so every Taylor
coefficient of the integrand of \eqref{eq:kitemultipole} at $\tau=\frac{1}{2}$ is an explicit
function of $\rho$ and $\sigma$. The integral of each coefficient diverges at $\rho,\sigma\to0$,
but by \eqref{eq:kitetemplate} the divergence is leading-order shape at every order. Writing
$I(\rho,\sigma;\tau)$ for the integrand of \eqref{eq:kitemultipole}, including the radial measure,
the moments modulo $\mathfrak{G}_{0}$ are
\begin{equation}
  N_{2m}=\iint d\rho\,d\sigma\,\Bigl[\partial_{\tau}^{2m}I-c_{m}\,I\Bigr]_{\tau=1/2},\qquad
  c_{m}=\frac{(G_{F}^{2})^{(2m)}}{G_{F}^{2}}\Big|_{\tau=1/2},
  \label{eq:N2m}
\end{equation}
which converge without a cut-off, the bracket being finite at the corner and vanishing linearly in
$\sigma/\rho$. The constants $c_{m}$ are the derivatives of order $2m$ at $h=0$ of
$G_{F}^{2}(\frac{1}{2}+h)/G_{F}^{2}(\frac{1}{2})=9\sec^{8}\pi h-12\sec^{6}\pi h+4\sec^{4}\pi h$, so that
$c_{1}=16\pi^{2}$, $c_{2}=656\pi^{4}$. The moments of the kite are thus two-dimensional integrals of
explicit functions, with no fit, no Matsubara sum and no cut-off. We evaluate them up to order $80$,
and an independent Monte Carlo evaluation of the original eight-dimensional integral confirms the
reduction (Appendix~\ref{app:sun-num-moments}).

\subsection{Vacuum indices and gauge independence}
\label{app:sun-vac}
\label{app:sun-gauge}

The vacuum indices of the individual diagrams come from the regions where the internal
vertices approach one of the operators. For the kite this region gives
\begin{equation}
  c_{D}=\frac{2I_{8}}{\pi^{4}},\qquad
  I_{8}=\int_{\rm shell}d^{4}a\,d^{4}b\;\frac{a_{\perp}^{2}\,b_{\perp}^{2}\,(a\cdot b)}{|a-b|^{2}\,|a|^{6}\,|b|^{6}},
  \label{eq:I8}
\end{equation}
with the radial integral taken over one $e$-fold. Expanding the exchanged propagator in
Gegenbauer polynomials,
$|a-b|^{-2}=r_{>}^{-2}\sum_{n}(r_{<}/r_{>})^{n}C^{1}_{n}(\hat{a}\cdot\hat{b})$, the radial
integral gives $2/(n+1)$, and the angular integrals over $S^{3}\times S^{3}$ are integrals of
polynomials. Only $n=1$ and $n=3$ contribute, and $I_{8}=7\pi^{4}/12$, so $c_{D}=7/6$. The same
treatment of H and I gives $-3$. Together with $5/3$ from the self-energy this is \eqref{eq:cvac}.

Since the individual indices depend on the gauge, we have checked the total independently,
by computing the one-loop mixing of the operators
$O_{S}=S_{\mu\nu\rho\sigma}F^{a}_{\mu\nu}F^{a}_{\rho\sigma}$ in the background-field method
\cite{Abbott:1980hw}. There $gA$ is not renormalised, so the renormalisation of $g_{0}^{2}O_{S}$
is entirely in the expectation value of its part quadratic in the quantum field. A covariantly
constant abelian background is on shell, which removes the mixing with operators that vanish
by the equations of motion or are BRST exact, and it is sufficient, because operators of
dimension four bilinear in $F$ contain no derivatives. Schwinger's proper-time representation
of the propagator in such a background \cite{Schwinger:1951nm,Vassilevich:2003xt} then gives the
divergent part
\begin{equation}
  \bigl\langle O^{(2)}_{S}\bigr\rangle_{\rm div}=\frac{g^{2}N\ell}{4\pi^{2}}\Bigl[-O_{S}
  +S_{\mu\nu\rho\sigma}\Bigl(F_{\rho\mu}F_{\nu\sigma}-\delta_{\mu\rho}(F^{2})_{\nu\sigma}
  -\tfrac{1}{6}\delta_{\nu\sigma}(F^{2})_{\rho\mu}-\tfrac{1}{24}\delta_{\mu\rho}\delta_{\nu\sigma}F^{a}_{\alpha\beta}F^{a}_{\alpha\beta}\Bigr)\Bigr],
  \label{eq:bfm}
\end{equation}
with $\ell$ the logarithm of the cut-off and $(F^{2})_{\nu\sigma}=F^{a}_{\nu\lambda}F^{a}_{\lambda\sigma}$.
The bracket is diagonal on the irreducible parts of \eqref{eq:irreps}, with eigenvalues
$\tilde{\gamma}\,O_{S}$, $\tilde{\gamma}=0,0,-11/12,-3/2$ for $F^{2}$, $F\tilde{F}$, $\Theta$ and
$\mathcal{W}$, and the indices are $c=b_{0}/N+4\tilde{\gamma}$, that is $11/3$, $11/3$, $0$ and
$-7/3$. The first three are fixed by symmetry and by the trace anomaly and serve as a check; the
fourth is the helicity-flip value. For the single component $F_{xy}F_{xy}$ the same formula
gives $-1/6$ directly. The weights in \eqref{eq:cvac} follow from the free correlator
$\langle F_{\mu\nu}(y)F_{\rho\sigma}(0)\rangle=J_{\mu\nu,\rho\sigma}(y)/\pi^{2}y^{4}$, where $J$ is the
inversion tensor acting on two-forms; it is a multiple of the identity on each irreducible part.

The dependence on the gauge can also be followed diagram by diagram. In a covariant gauge with
parameter $\xi$ the free gluon propagator is
$\delta^{ab}[\delta_{\mu\nu}D_{\beta}+\epsilon\,\partial_{\mu}\partial_{\nu}E_{\beta}]$, with
$\epsilon=1-\xi$ and $E_{\beta}=D_{\beta}*D_{\beta}$, so that $-\partial^{2}E_{\beta}=D_{\beta}$. We carry
the calculation through for general $\epsilon$. The longitudinal term does not couple to the abelian
field strength $F_{0}$, so only lines that end on a field of $F_{1}$, on a vertex of the action or on
the self-energy depend on $\epsilon$; the leading order does not, and neither does the ghost loop. On
a line that ends on a cubic vertex the longitudinal term turns the vertex into a total derivative, up
to terms in which the derivative acts on the free correlators \eqref{eq:Kvec}. These obey the free
equation of motion away from the operators, so that only contact terms at the operators survive.
The resulting integrals are of three kinds: $D_{0}^{2}$, the function $\mathcal{V}$ of
\eqref{eq:Bpos}, and $G_{F}[E_{\beta}(0)-E_{\beta}(x)]$, with
$E_{\beta}(\tau,\vec{0})=-\ln(2\sin\pi\tau/\beta)/8\pi^{2}+\mathrm{const}$. The one further input is
\begin{equation}
  \partial_{x}^{2}E_{\beta}\big|_{\vec{x}=0}=-\frac{1}{2}D_{0},
  \label{eq:Exx}
\end{equation}
which follows from $\nabla^{2}E_{\beta}=-D_{\beta}-\partial_{\tau}^{2}E_{\beta}$ and isotropy.
Collecting, the parts of the four classes that depend on $\epsilon$ are, in units of $Nd_{A}G_{F}$,
\begin{equation}
  \begin{aligned}
  \text{E}:&\quad -4\epsilon D_{0}^{2}+\epsilon^{2}D_{0}^{2},\\
  \text{H+I}:&\quad 8\epsilon D_{0}^{2}-2\epsilon^{2}D_{0}^{2}+\tfrac{4}{3}\epsilon\,\mathcal{V},\\
  \text{D}:&\quad -4\epsilon\,G_{F}\,[E_{\beta}(0)-E_{\beta}(x)],\\
  \text{B}:&\quad -4\epsilon D_{0}^{2}+\epsilon^{2}D_{0}^{2}-\tfrac{4}{3}\epsilon\,\mathcal{V}
  +4\epsilon\,G_{F}\,[E_{\beta}(0)-E_{\beta}(x)],
  \end{aligned}
  \label{eq:xidep}
\end{equation}
where in the self-energy the $\epsilon$-dependent tadpole cancels against the same term of the gluon
loop. Equivalently, $\mathfrak{G}^{\rm E}_{1}$ is multiplied by $(1-\epsilon/2)^{2}=(1+\xi)^{2}/4$, as
stated in Section~\ref{sec:sun-B}, $\mathcal{V}$ in \eqref{eq:HIW} by $1-\epsilon/6$, and
the kite becomes $D_{T}+\xi D_{\rm long}$. The four lines of \eqref{eq:xidep} add up to zero, term by
term: the correlator does not depend on $\xi$ at this order, as it must not. The gauge-dependent
quantities of the main text are redistributed accordingly. The vacuum indices become
$c_{D}=\tfrac{7}{6}-\epsilon$, $c_{\rm H+I}=-3+\tfrac{\epsilon}{2}$ and
$c_{B}=\tfrac{5}{3}+\tfrac{\epsilon}{2}=\tfrac{13}{6}-\tfrac{\xi}{2}$, the last being the familiar gauge
dependence of the one-loop gluon self-energy, and their sum stays $-1/6$. The $T^{2}$ terms of the
individual classes depend on $\epsilon$, and their sum does not; the same holds for the shares of the
diagrams in the late-time shift of Section~\ref{sec:sun-small-krylov}. We have checked the first three
lines of \eqref{eq:xidep} numerically at finite temperature without using the Ward identity:
\eqref{eq:Exx} holds, $X$ is conserved away from the operators with point charges $\pm G_{F}$, and the
vertex integral of H, evaluated directly in position space with the propagator above, has parts of
order $\epsilon^{0}$, $\epsilon$ and $\epsilon^{2}$ equal to $\mathcal{V}$, $-\mathcal{V}/6-D_{0}^{2}$ and
$D_{0}^{2}/4$ times a common factor, up to multiples of $G_{F}$, to a few parts in $10^{6}$ for
$0.2\le\tau/\beta\le0.8$. The fourth line, that of the self-energy, we have not computed independently
at finite temperature: it is the one that gauge independence requires, and its vacuum part, the index
$\tfrac{13}{6}-\tfrac{\xi}{2}$, agrees with the known gauge dependence of the one-loop gluon
self-energy. The cancellation in \eqref{eq:xidep} is in this sense a consistency check of the other
three lines against the Ward identity, rather than an independent verification of all four.

\section{Numerical methods for the small $SU(N)$ loop}
\label{app:sun-numerics}

\subsection{Moments}
\label{app:sun-num-moments}
\label{app:sun-num-kite}
\label{app:sun-num-B}

All Lanczos coefficients of Section~\ref{sec:sun} are computed from the moments \eqref{eq:linmom},
the Taylor coefficients of $\mathfrak{G}_{0}$ and $\mathfrak{G}_{1}$ at $\tau=\beta/2$. Most are exact.
The leading order, diagram E, the thermal mass and the vacuum logarithms are image sums of powers of
$\tau+n\beta$, possibly weighted by $\ln|\tau+n\beta|$, whose derivatives at the midpoint are Hurwitz zeta
functions and their derivatives with respect to the first argument. Products follow from Leibniz's
rule, since all functions involved are even about the midpoint, and H and I follow from
\eqref{eq:Fclosed}. The kite and the integral $(d)_{\rm th}$ in the remainder of the self-energy are
computed as described below, up to order $80$, which fixes the first forty coefficients.

The map from moments to Lanczos coefficients is notoriously ill conditioned. For the first $160$
coefficients we use the moments up to $\mu_{324}$, and we carry them with $720$ significant digits,
which removes rounding errors from the recursion; what limits the chain is the accuracy of the two
numerical pieces (Appendix~\ref{app:sun-num-range}). Two identities check the assembly of the moments:
adding a multiple of $\mathfrak{G}_{0}$ to $\mathfrak{G}_{1}$ leaves all coefficients unchanged to the
working precision, and the first coefficient obeys \eqref{eq:b1curv}, with $r''(\beta/2)$ computed
independently from the Taylor series of $r$.

For the kite at fixed $\tau$, for the curves of Fig.~\ref{fig:sunsmall-sectors} and for the Monte
Carlo check below, we evaluate \eqref{eq:kitereduced} with Gauss-Legendre quadrature in
$\rho$ and $\sigma/\rho$ and the Fourier coefficients by fast Fourier transform. The cut-off $\epsilon$ is
removed by evaluating at four values between $2.5\times10^{-4}\beta$ and $2\times10^{-3}\beta$,
subtracting the exact logarithm and removing a quadratic polynomial in $\epsilon$. A fit to $14$ such
values in $0.15\le\tau/\beta\le\frac{1}{2}$,
\begin{equation}
  \frac{\mathfrak{G}^{\rm D}_{1}}{Nd_{A}}\Big|_{\rm thermal}
  =D_{0}^{4}\Bigl[\alpha_{D}\,\mathcal{L}(z)+\sum_{k=0}^{k_{\max}}a_{k}T_{2k}(z/\delta)\Bigr],\qquad
  \mathcal{L}=\frac{G_{F}^{2}}{D_{0}^{4}}=256\pi^{4}\Bigl(1-\frac{2}{3}\sin^{2}\frac{\pi\tau}{\beta}\Bigr)^{2},
  \label{eq:kiterep}
\end{equation}
with $z=\tau-\beta/2$, $\delta=0.35\beta$, $T_{2k}$ Chebyshev polynomials and $k_{\max}=9$, is used only to
continue the chain beyond the computed moments and as a point of comparison.

The moments follow from \eqref{eq:Msum}-\eqref{eq:N2m}. Their Taylor coefficients are built by
series multiplication in fixed-point arithmetic with $420$ bits, which absorbs the cancellations
between the inverse powers of the radii at small $\rho$ and $\sigma$. We integrate over
$\rho,\sigma\ge10^{-6}\beta$ and add the region left out from the linear behaviour of the integrand;
this changes the moments by $3\times10^{-10}$ in relative terms at order two and by about $10^{-7}$ at
orders $40$ and $80$. The coefficient of order $k$ has poles of order $k$ at $\rho,\sigma=\pm i\beta/4$,
where the Fermi function is singular, and hence structure on the scale $\beta/4\sqrt{k}$ near the
origin, about $0.03\beta$ at $k=80$. We therefore use Gauss-Legendre panels of width $0.02\beta$ for
$0.02\beta\le\rho,\sigma\le0.4\beta$, logarithmically spaced panels below and wider ones above, with $8$
or $10$ nodes per panel ($6.7\times10^{4}$ and $1.05\times10^{5}$ points). The two agree to $10^{-17}$ in
relative terms for the second moment, $5\times10^{-13}$ for the fortieth and $10^{-10}$ for the
eightieth; logarithmic panels alone, adequate at low order, give the fortieth only to $2\times10^{-8}$.
The second derivative agrees with the evaluation at fixed $\tau$ to $2\times10^{-6}$, which is the
residual bias of the extrapolation in $\epsilon$; that extrapolation is quadratic only up to terms in
$\epsilon^{2}\ln\epsilon$.

Both our evaluations of the kite rest on the reduced form \eqref{eq:kitereduced}. We have checked it
by a calculation that shares as little as possible with it: a Monte Carlo evaluation of the original
eight-dimensional integral over the two vertices, with the closed form of the thermal propagator for
the exchanged gluon instead of its Matsubara modes, no rotational average, no Fourier transforms, a
cut-off on the four-dimensional distance to the operators instead of the one on $\rho$ and $\sigma$, and
sampling adapted to the singularity of the exchanged propagator. The two regulators may differ by a
multiple of $G_{F}^{2}$, so the test is whether the difference of the two results, divided by
$G_{F}^{2}$, is independent of $\tau$. At seven values of $\tau$ between $0.1\beta$ and $\beta/2$, with
$3\times10^{8}$ samples each, it is constant to within a fraction of a per cent of the variation of the
thermal part over the same range, close to the statistical accuracy of the Monte Carlo.

The integral $(d)_{\rm th}$ in \eqref{eq:BDelta} is a convolution in imaginary time of a loop function
of $(s,r)$, with $s$ the time and $r$ the spatial distance of the vertex, and the radial derivatives
of the bubble. Summing the vacuum images in closed form avoids the cancellations between the thermal
propagator and its vacuum part near the coincident point, and makes both factors polynomials in
$y=[\cosh(2\pi r/\beta)-\cos(2\pi s/\beta)]^{-1}$ with coefficients elementary in $r$; their Taylor
series in $s$ then follow from that of $y$. The derivatives at the midpoint cannot be taken under the
integral directly, since the series of each factor converges only up to its singularity at $s=0$,
$r\to0$. We therefore split the integral over $s$ at $|s|=\beta/4$ and in the outer part change
variables to the argument of the bubble. Taking $N$ derivatives then gives two integrals, in each of
which all derivatives act on the factor that is at least $\beta/4$ from its singularity, and boundary
terms at $s=\beta/4$. Each of the three is larger than their sum by about $2^{N}$, a cancellation we
absorb with $448$-bit fixed-point arithmetic. Near the corners where the undifferentiated factor is
singular a Duffy substitution makes the integrand analytic. With $24$ and $32$ nodes per panel the
results agree to $10^{-31}$ for the value, $3\times10^{-20}$ at order $40$ and $2\times10^{-11}$ at order
$80$, and moving the split to $|s|=\beta/5$, which changes each of the three parts, changes their sum by
less than $10^{-29}$ at order two and $3\times10^{-20}$ at order $40$. The value at the midpoint agrees
with a direct quadrature at fixed $\tau$ to the accuracy of the latter, a few parts in $10^{7}$.

\subsection{The chain and Krylov complexity}
\label{app:sun-num-range}

From the moments \eqref{eq:linmom} we obtain the Lanczos coefficients by the modified Chebyshev
algorithm \cite{Gautschi:2004} in $720$-digit arithmetic, for $g=0.2,0.4,\dots,1.2$, that is $g^{2}N=0.12$ to $4.32$ for
$SU(3)$. The first-order coefficients \eqref{eq:b1def} come from the same algorithm with
$g^{2}=10^{-200}$, as $(b_{n}-b^{(0)}_{n})/g^{2}$, which is exact to well over a hundred digits and
additive over the diagrams; the chains at finite coupling are computed from the moments of the joined
first-order chain described below. The leading logarithms \eqref{eq:vacLL} are
evaluated with the scale $\mu(\tau)=\pi T\bigl(1+1/\sin(\pi\tau/\beta)\bigr)$, which equals $2\pi T$ at the
midpoint, tends to $1/\tau$ at short distance and is nowhere below $2\pi T$, so that the running coupling
never exceeds its value at the midpoint.
Their Taylor series at the midpoint follows from that of $\sec(\pi z/\beta)$ by exact series operations,
and only their terms of order $g^{4}$ and higher are added to \eqref{eq:linmom}. Another choice of scale
changes the result at next-to-leading logarithmic order.

We estimate the uncertainty of $b^{(1)}_{n}$ from the two quadratures of each piece, adding the
correction for the corner of the kite with a fifth of its size. In $\beta b^{(1)}_{n}$ for $SU(3)$ it is
$2.5\times10^{-10}$ at $n=10$, $7\times10^{-10}$ at $n=20$, $1.6\times10^{-9}$ at $n=30$ and
$1.5\times10^{-8}$ at $n=40$, where $|\beta b^{(1)}_{n}|$ is of order $10^{-2}$ to $10^{-1}$; even the smooth part of the thermal correction, the
smallest quantity we discuss, is determined to about one part in $10^{6}$. The leading-order
coefficients to $n=160$ and the first forty first-order coefficients, in total, by diagram and with
these uncertainties, are given in an ancillary file; it lists $\beta b^{(1)}_{n}/N$, whose
uncertainties are those above divided by $N=3$.

Beyond $n=40$ we continue $b^{(1)}_{n}$ with the coefficients obtained from \eqref{eq:kiterep}, which the
ancillary file lists separately. We join
chains rather than moments: exact moments up to order $80$ followed by fitted ones do not form a
consistent sequence, and the recursion amplifies their mismatch, of order $10^{-5}$, into coefficients
of order $10^{4}$ within a few sites. The first-order moments of the joined chain are reconstructed as
$\langle0|J^{2m}|0\rangle$, with $J$ the tridiagonal Lanczos matrix, which reproduces the computed
moments up to order $80$ exactly.

The fitted representations, constrained only by values at finite $\tau$, can now be judged. With
\eqref{eq:kiterep} the first-order coefficients are off by $3\times10^{-4}$ at $n=10$ and by $1.2$ to
$1.5\times10^{-3}$ from $n=20$ to $40$, about one per cent of the correction, and $k_{\max}$ from $8$ to $11$
does no worse than $3\times10^{-3}$. Fitting alone could not have established this: representations with
additional functions that are smooth on the interval of the data fit it equally well, yet differ from
the direct result by up to $0.4$ at $n=20$. For $(d)_{\rm th}$ the fitted representation reproduces the
direct derivatives to $5\times10^{-6}$, $10^{-5}$ and $3\times10^{-4}$ at orders two, four and eight, and
replacing it by the direct result moves $b^{(1)}_{n}$ by at most $5\times10^{-5}$ up to $n=40$.

The chains of \eqref{eq:linmom} have $b_{n}^{2}>0$ for all $n\le160$ and every coupling we consider, so
that the truncated moment problem has a positive solution.

The chains are continued beyond $n=160$ by $\beta b_{n}=\pi n+\gamma+\delta/n$, with the slope fixed by
\eqref{eq:lambdaK} and $\gamma$, $\delta$ fitted to $80\le n\le160$. On the continued chain of
$3\times10^{4}$ to $4\times10^{4}$ sites we integrate the equations of the Krylov wavefunction with a
fourth-order Runge-Kutta method and step $8\times10^{-6}\beta$, as for the other operators of this
paper, up to $t=1.2\beta$ or beyond. The probability on the last three per cent of the chain stays below
$10^{-6}$ throughout, and as $t\to0$ the relative change of $K$ approaches $2\,\delta b_{1}/b_{1}$. At
leading order 99 per cent of the probability lies below site $5$ at $t=0.1\beta$, $12$ at $0.2\beta$, $50$ at
$0.4\beta$ and $200$ at $0.6\beta$.

The relative change of $K$ does not depend on the deep part of the chain. Fitting the continuation on
$60\le n\le120$, discarding the computed coefficients beyond $n=120$, or fitting on $100\le n\le160$ with
an additional term in $1/n^{2}$, changes $K$ by less than $10^{-5}$ in relative terms. Keeping the
thermal part of the correction only up to a site $n_{c}$, and using the vacuum part alone beyond, changes
the late-time shift by a few per cent of itself for $n_{c}=5$ or $10$, by half a per cent for $n_{c}=20$
and by less than 0.1 per cent for $n_{c}\ge40$ (Fig.~\ref{fig:sunsmall-krylov}). Replacing the chain of
\eqref{eq:linmom} by $b^{(0)}_{n}+g^{2}b^{(1)}_{n}$, or adding the leading logarithms, changes the late-time
shift by one to two per cent of itself at $g^{2}N=1.92$ and by less at weaker coupling. Using the fitted
representations of the kite and of $(d)_{\rm th}$ instead of the computed moments changes the relative
change of $K$ by at most $2\times10^{-4}$ of itself.


\newpage

\begin{thebibliography}{999}
\bibitem{Bohigas:1983er} O.~Bohigas, M.~J.~Giannoni and C.~Schmit, \emph{Characterization of Chaotic
Quantum Spectra and Universality of Level Fluctuation Laws}, Phys.\ Rev.\ Lett.\ \textbf{52} (1984)
1.

\bibitem{Deutsch:1991} J.~M.~Deutsch, \emph{Quantum Statistical Mechanics in a Closed System},
Phys.\ Rev.\ A \textbf{43} (1991) 2046.

\bibitem{Srednicki:1994} M.~Srednicki, \emph{Chaos and Quantum Thermalization}, Phys.\ Rev.\ E
\textbf{50} (1994) 888, arXiv:cond-mat/9403051.

\bibitem{DAlessio:2016} L.~D'Alessio, Y.~Kafri, A.~Polkovnikov and M.~Rigol, \emph{From Quantum
Chaos and Eigenstate Thermalization to Statistical Mechanics and Thermodynamics}, Adv.\ Phys.\
\textbf{65} (2016) 239, arXiv:1509.06411.

\bibitem{Hayden:2007cs} P.~Hayden and J.~Preskill, \emph{Black Holes as Mirrors: Quantum Information
in Random Subsystems}, JHEP \textbf{09} (2007) 120, arXiv:0708.4025.

\bibitem{Sekino:2008he} Y.~Sekino and L.~Susskind, \emph{Fast Scramblers}, JHEP \textbf{10} (2008)
065, arXiv:0808.2096.

\bibitem{Larkin:1969} A.~I.~Larkin and Yu.~N.~Ovchinnikov, \emph{Quasiclassical Method in the Theory
of Superconductivity}, Sov.\ Phys.\ JETP \textbf{28} (1969) 1200.

\bibitem{Kitaev:2014} A.~Kitaev, \emph{Hidden Correlations in the Hawking Radiation and Thermal
Noise}, talk at the Fundamental Physics Prize Symposium, 10 November 2014.

\bibitem{Shenker:2013pqa} S.~H.~Shenker and D.~Stanford, \emph{Black Holes and the Butterfly
Effect}, JHEP \textbf{03} (2014) 067, arXiv:1306.0622.

\bibitem{Roberts:2014isa} D.~A.~Roberts, D.~Stanford and L.~Susskind, \emph{Localized Shocks}, JHEP
\textbf{03} (2015) 051, arXiv:1409.8180.

\bibitem{MSS2015} J. Maldacena, S. H. Shenker and D. Stanford, \emph{A Bound on Chaos}, JHEP
\textbf{08} (2016) 106, arXiv:1503.01409.

\bibitem{Sachdev:1992fk} S.~Sachdev and J.~Ye, \emph{Gapless Spin Fluid Ground State in a Random,
Quantum Heisenberg Magnet}, Phys.\ Rev.\ Lett.\ \textbf{70} (1993) 3339, arXiv:cond-mat/9212030.

\bibitem{Kitaev:2015} A.~Kitaev, \emph{A Simple Model of Quantum Holography}, talks at KITP, 7 April
and 27 May 2015.

\bibitem{Maldacena:2016hyu} J.~Maldacena and D.~Stanford, \emph{Remarks on the Sachdev-Ye-Kitaev
Model}, Phys.\ Rev.\ D \textbf{94} (2016) 106002, arXiv:1604.07818.

\bibitem{Cotler:2016fpe} J.~S.~Cotler, G.~Gur-Ari, M.~Hanada, J.~Polchinski, P.~Saad, S.~H.~Shenker,
D.~Stanford, A.~Streicher and M.~Tezuka, \emph{Black Holes and Random Matrices}, JHEP \textbf{05}
(2017) 118 [Erratum ibid.\ \textbf{09} (2018) 002], arXiv:1611.04650.

\bibitem{Xu:2019lhc} T.~Xu, T.~Scaffidi and X.~Cao, \emph{Does Scrambling Equal Chaos?}, Phys.\
Rev.\ Lett.\ \textbf{124} (2020) 140602, arXiv:1912.11063.

\bibitem{Hashimoto:2020xfr} K.~Hashimoto, K.-B.~Huh, K.-Y.~Kim and R.~Watanabe, \emph{Exponential
Growth of Out-of-Time-Order Correlator without Chaos: Inverted Harmonic Oscillator}, JHEP
\textbf{11} (2020) 068, arXiv:2007.04746.

\bibitem{Stanford:2016} D.~Stanford, \emph{Many-Body Chaos at Weak Coupling}, JHEP \textbf{10}
(2016) 009, arXiv:1512.07687.

\bibitem{Roberts:2018mnp} D.~A.~Roberts, D.~Stanford and A.~Streicher, \emph{Operator Growth in the
SYK Model}, JHEP \textbf{06} (2018) 122, arXiv:1802.02633.

\bibitem{Qi:2018bje} X.-L.~Qi and A.~Streicher, \emph{Quantum Epidemiology: Operator Growth, Thermal
Effects, and SYK}, JHEP \textbf{08} (2019) 012, arXiv:1810.11958.

\bibitem{Susskind:2014rva} L.~Susskind, \emph{Computational Complexity and Black Hole Horizons},
Fortsch.\ Phys.\ \textbf{64} (2016) 24, arXiv:1402.5674.

\bibitem{Stanford:2014jda} D.~Stanford and L.~Susskind, \emph{Complexity and Shock Wave Geometries},
Phys.\ Rev.\ D \textbf{90} (2014) 126007, arXiv:1406.2678.

\bibitem{Brown:2015bva} A.~R.~Brown, D.~A.~Roberts, L.~Susskind, B.~Swingle and Y.~Zhao,
\emph{Holographic Complexity Equals Bulk Action?}, Phys.\ Rev.\ Lett.\ \textbf{116} (2016) 191301,
arXiv:1509.07876.

\bibitem{Lanczos:1950} C.~Lanczos, \emph{An Iteration Method for the Solution of the Eigenvalue
Problem of Linear Differential and Integral Operators}, J.\ Res.\ Natl.\ Bur.\ Stand.\ \textbf{45}
(1950) 255.

\bibitem{Mori:1965} H.~Mori, \emph{A Continued-Fraction Representation of the Time-Correlation
Functions}, Prog.\ Theor.\ Phys.\ \textbf{34} (1965) 399.

\bibitem{Viswanath:1994} V.~S.~Viswanath and G.~M\"uller, \emph{The Recursion Method: Application to
Many-Body Dynamics}, Lecture Notes in Physics Monographs \textbf{23}, Springer (1994).

\bibitem{Parker2019} D. E. Parker, X. Cao, A. Avdoshkin, T. Scaffidi and E. Altman, \emph{A
Universal Operator Growth Hypothesis}, Phys. Rev. X \textbf{9} (2019) 041017, arXiv:1812.08657.

\bibitem{Barbon2019} J. L. F. Barb\'on, E. Rabinovici, R. Shir and R. Sinha, \emph{On the Evolution
of Operator Complexity Beyond Scrambling}, JHEP \textbf{10} (2019) 264, arXiv:1907.05393.

\bibitem{Rabinovici2020} E. Rabinovici, A. S\'anchez-Garrido, R. Shir and J. Sonner, \emph{Operator
Complexity: A Journey to the Edge of Krylov Space}, JHEP \textbf{06} (2021) 062, arXiv:2009.01862.

\bibitem{Rabinovici:2021qqt} E.~Rabinovici, A.~S\'anchez-Garrido, R.~Shir and J.~Sonner,
\emph{Krylov Localization and Suppression of Complexity}, JHEP \textbf{03} (2022) 211,
arXiv:2112.12128.

\bibitem{Rabinovici:2022beu} E.~Rabinovici, A.~S\'anchez-Garrido, R.~Shir and J.~Sonner,
\emph{Krylov Complexity from Integrability to Chaos}, JHEP \textbf{07} (2022) 151, arXiv:2207.07701.

\bibitem{Dymarsky2019} A. Dymarsky and A. Gorsky, \emph{Quantum Chaos as Delocalization in Krylov
Space}, Phys. Rev. B \textbf{102} (2020) 085137, arXiv:1912.12227.

\bibitem{Avdoshkin2019} A. Avdoshkin and A. Dymarsky, \emph{Euclidean Operator Growth and Quantum
Chaos}, Phys. Rev. Research \textbf{2} (2020) 043234, arXiv:1911.09672.

\bibitem{Caputa2021} P. Caputa, J. M. Magan and D. Patramanis, \emph{Geometry of Krylov Complexity},
Phys. Rev. Research \textbf{4} (2022) 013041, arXiv:2109.03824.

\bibitem{Balasubramanian:2022tpr} V.~Balasubramanian, P.~Caputa, J.~M.~Magan and Q.~Wu,
\emph{Quantum Chaos and the Complexity of Spread of States}, Phys.\ Rev.\ D \textbf{106} (2022)
046007, arXiv:2202.06957.

\bibitem{Muck:2022xfc} W.~M\"uck and Y.~Yang, \emph{Krylov Complexity and Orthogonal Polynomials},
Nucl.\ Phys.\ B \textbf{984} (2022) 115948, arXiv:2205.12815.

\bibitem{Craps:2023ivc} B.~Craps, O.~Evnin and G.~Pascuzzi, \emph{A Relation between Krylov and
Nielsen Complexity}, Phys.\ Rev.\ Lett.\ \textbf{132} (2024) 160402, arXiv:2311.18401.

\bibitem{Erdmenger:2023wjg} J.~Erdmenger, S.-K.~Jian and Z.-Y.~Xian, \emph{Universal Chaotic
Dynamics from Krylov Space}, JHEP \textbf{08} (2023) 176, arXiv:2303.12151.

\bibitem{Hashimoto:2023swv} K.~Hashimoto, K.~Murata, N.~Tanahashi and R.~Watanabe, \emph{Krylov
Complexity and Chaos in Quantum Mechanics}, JHEP \textbf{11} (2023) 040, arXiv:2305.16669.

\bibitem{Jian:2020qpp} S.-K.~Jian, B.~Swingle and Z.-Y.~Xian, \emph{Complexity Growth of Operators
in the SYK Model and in JT Gravity}, JHEP \textbf{03} (2021) 014, arXiv:2008.12274.

\bibitem{Rabinovici:2023yex} E.~Rabinovici, A.~S\'anchez-Garrido, R.~Shir and J.~Sonner, \emph{A
Bulk Manifestation of Krylov Complexity}, JHEP \textbf{08} (2023) 213, arXiv:2305.04355.

\bibitem{Heller:2024ldz} M.~P.~Heller, J.~Papalini and T.~Schuhmann, \emph{Krylov Spread Complexity
as Holographic Complexity beyond Jackiw-Teitelboim Gravity}, Phys.\ Rev.\ Lett.\ \textbf{135}
(2025) 151602, arXiv:2412.17785.

\bibitem{Ambrosini:2024sre} M.~Ambrosini, E.~Rabinovici, A.~S\'anchez-Garrido, R.~Shir and
J.~Sonner, \emph{Operator K-Complexity in DSSYK: Krylov Complexity Equals Bulk Length}, JHEP
\textbf{08} (2025) 059, arXiv:2412.15318.

\bibitem{Bhattacharjee:2022vlt} B.~Bhattacharjee, X.~Cao, P.~Nandy and T.~Pathak, \emph{Krylov
Complexity in Saddle-Dominated Scrambling}, JHEP \textbf{05} (2022) 174, arXiv:2203.03534.

\bibitem{Nandy:2024htc} P.~Nandy, A.~S.~Matsoukas-Roubeas, P.~Mart\'inez-Azcona, A.~Dymarsky and
A.~del~Campo, \emph{Quantum Dynamics in Krylov Space: Methods and Applications}, Phys.\ Rept.\
\textbf{1125-1128} (2025) 1, arXiv:2405.09628.

\bibitem{Rabinovici:2025kc} E.~Rabinovici, A.~S\'anchez-Garrido, R.~Shir and J.~Sonner, \emph{Krylov
Complexity}, arXiv:2507.06286.

\bibitem{Baiguera:2025dkc} S.~Baiguera, V.~Balasubramanian, P.~Caputa, S.~Chapman, J.~Haferkamp,
M.~P.~Heller and N.~Yunger~Halpern, \emph{Quantum Complexity in Gravity, Quantum Field Theory, and
Quantum Information Science}, Phys.\ Rept.\ \textbf{1159} (2026) 1, arXiv:2503.10753.

\bibitem{Magan:2020} J.~M.~Mag\'an and J.~Sim\'on, \emph{On Operator Growth and Emergent Poincar\'e
Symmetries}, JHEP \textbf{05} (2020) 071, arXiv:2002.03865.

\bibitem{Dymarsky:2021bjq} A. Dymarsky and M. Smolkin, \emph{Krylov Complexity in Conformal Field
Theory}, Phys. Rev. D \textbf{104} (2021) L081702, arXiv:2104.09514.

\bibitem{Avdoshkin:2022xuw} A. Avdoshkin, A. Dymarsky and M. Smolkin, \emph{Krylov Complexity in
Quantum Field Theory, and Beyond}, JHEP \textbf{06} (2024) 066, arXiv:2212.14429.

\bibitem{Camargo:2022rnt} H.~A.~Camargo, V.~Jahnke, K.-Y.~Kim and M.~Nishida, \emph{Krylov
Complexity in Free and Interacting Scalar Field Theories with Bounded Power Spectrum}, JHEP
\textbf{05} (2023) 226, arXiv:2212.14702.

\bibitem{Caputa:2021ori} P.~Caputa and S.~Datta, \emph{Operator Growth in 2d CFT}, JHEP \textbf{12}
(2021) 188 [Erratum ibid.\ \textbf{09} (2022) 113], arXiv:2110.10519.

\bibitem{Khetrapal:2022dzy} S.~Khetrapal, \emph{Chaos and Operator Growth in 2d CFT}, JHEP
\textbf{03} (2023) 176, arXiv:2210.15860.

\bibitem{Kundu:2023hbk} A.~Kundu, V.~Malvimat and R.~Sinha, \emph{State Dependence of Krylov
Complexity in 2d CFTs}, JHEP \textbf{09} (2023) 011, arXiv:2303.03426.

\bibitem{Chattopadhyay:2024pdj} A.~Chattopadhyay, V.~Malvimat and A.~Mitra, \emph{Krylov Complexity
of Deformed Conformal Field Theories}, JHEP \textbf{08} (2024) 053, arXiv:2405.03630.

\bibitem{Jatkar:2025} D.~P.~Jatkar, S.~Mahato, S.~Mondkar and P.~Thalore, \emph{Violation of
Universal Operator Growth Hypothesis in $W_{3}$ Conformal Field Theories}, Phys.\ Rev.\ D
\textbf{114} (2026) L081903, arXiv:2506.01957.

\bibitem{Adhikari:2022oxr} K.~Adhikari, S.~Choudhury and A.~Roy, \emph{Krylov Complexity in Quantum
Field Theory}, Nucl.\ Phys.\ B \textbf{993} (2023) 116263, arXiv:2204.02250.

\bibitem{He:2024} P.-Z.~He and H.-Q.~Zhang, \emph{Probing Krylov Complexity in Scalar Field Theory
with General Temperatures}, JHEP \textbf{11} (2024) 014, arXiv:2407.02756.

\bibitem{Angelinos:2025} N.~Angelinos, D.~Chakraborty and A.~Dymarsky, \emph{Temperature Dependence
in Krylov Space}, J.\ Phys.\ A \textbf{59} (2026) 235204, arXiv:2508.19233.

\bibitem{Vasli:2023syq} M.~J.~Vasli, K.~Babaei~Velni, M.~R.~Mohammadi~Mozaffar, A.~Mollabashi and
M.~Alishahiha, \emph{Krylov Complexity in Lifshitz-Type Scalar Field Theories}, Eur.\ Phys.\ J.\ C
\textbf{84} (2024) 235, arXiv:2307.08307.

\bibitem{Imani:2025} H.~R.~Imani, K.~Babaei~Velni and M.~R.~Mohammadi~Mozaffar, \emph{Krylov
Complexity in Lifshitz-Type Dirac Field Theories}, Eur.\ Phys.\ J.\ C \textbf{85} (2025) 958,
arXiv:2506.08765.

\bibitem{He:2024hkw} P.-Z.~He and H.-Q.~Zhang, \emph{Krylov Complexity in the Schr\"odinger Field
Theory}, JHEP \textbf{03} (2025) 142, arXiv:2411.16302.

\bibitem{He:2025} P.-Z.~He, L.-H.~Liu, H.-Q.~Zhang and Q.-Q.~Jiang, \emph{Krylov Complexity and
Wightman Power Spectrum with Positive Chemical Potential in Schr\"odinger Field Theory}, JHEP
\textbf{02} (2026) 259, arXiv:2509.14742.

\bibitem{Adhikari:2022whf} K.~Adhikari and S.~Choudhury, \emph{Cosmological Krylov Complexity},
Fortsch.\ Phys.\ \textbf{70} (2022) 2200126, arXiv:2203.14330.

\bibitem{Li:2026} T.~Li, L.-H.~Liu and H.-B.~Fu, \emph{Krylov Complexity and Oscillatory Quantum
Dynamics in Two-Field Inflation}, arXiv:2610.21574.

\bibitem{Fatemiabhari:2025} A.~Fatemiabhari, H.~Nastase, C.~N\'u\~nez and D.~Roychowdhury,
\emph{Holographic Krylov Complexity in Confining Gauge Theories}, JHEP \textbf{09} (2026) 155,
arXiv:2511.22717.

\bibitem{Fatemiabhari:2025b} A.~Fatemiabhari, H.~Nastase, C.~N\'u\~nez and D.~Roychowdhury,
\emph{Holographic Krylov Complexity for Conformal Quiver Gauge Theories}, Nucl.\ Phys.\ B
\textbf{1025} (2026) 117402, arXiv:2512.14812.

\bibitem{Caputa:2026} P.~Caputa, B.~Creed, R.~N.~Das, S.~Demulder and T.~McLoughlin, \emph{Probing
Weak Chaos in $\mathcal{N}=4$ Super Yang-Mills and Long-Range Spin Chains}, arXiv:2606.18351.

\bibitem{Anegawa:2024} T.~Anegawa, N.~Iizuka and M.~Nishida, \emph{Krylov Complexity as an Order
Parameter for Deconfinement Phase Transitions at Large $N$}, JHEP \textbf{04} (2024) 119,
arXiv:2401.04383.

\bibitem{Fatemiabhari:2026} A.~Fatemiabhari and C.~N\'u\~nez, \emph{Krylov Complexity, Confinement
and Universality}, JHEP \textbf{07} (2026) 035, arXiv:2602.17757.

\bibitem{Chatzis:2026} D.~Chatzis, M.~Hammond, R.~T.~Santamaria and J.~Whittle, \emph{Holographic
Krylov Spread Complexity for a Confining Multi-Charge AdS Soliton}, arXiv:2609.38313.

\bibitem{Nongmaithem:2026} J.~Nongmaithem, D.~K.~Kar, A.~Kumar, S.~R.~Parab, D.~Dudal and
S.~Mahapatra, \emph{Holographic Krylov Complexity in Confining Backgrounds: Particle, String, and
Frames}, arXiv:2610.13555.

\bibitem{Jiang:2025} X.~Jiang, J.~C.~Halimeh and N.~S.~Srivatsa, \emph{Krylov Complexity and
Confinement}, Phys.\ Rev.\ D \textbf{113} (2026) L031503, arXiv:2511.03783.

\bibitem{Jiang:2026} X.~Jiang, J.~C.~Halimeh and N.~S.~Srivatsa, \emph{Mesons, Confinement, and
Complexity: A Krylov Space Perspective on the Long-Range Ising Chain}, arXiv:2610.36054.

\bibitem{AguilarGutierrez:2025} S.~E.~Aguilar-Gutierrez, H.~A.~Camargo, V.~Jahnke, K.-Y.~Kim and
M.~Nishida, \emph{Krylov Operator Complexity in Holographic CFTs: Smeared Boundary Reconstruction
and the Dual Proper Radial Momentum}, Phys.\ Rev.\ D \textbf{112} (2025) 126014, arXiv:2506.03273.

\bibitem{Bhattacharyya:2026} A.~Bhattacharyya, S.~Pal and J.~F.~Pedraza, \emph{Krylov Complexity and
the Growth of the Black Hole Interior in 3D Gravity}, arXiv:2608.19373.

\bibitem{Nastase:2026} H.~Nastase, C.~N\'u\~nez and D.~Roychowdhury, \emph{Holographic Krylov
Complexity for Charged, Composite, and Extended Probes}, Phys.\ Rev.\ D \textbf{114} (2026) 086001,
arXiv:2604.07432.

\bibitem{Bhattacharya:2023} A.~Bhattacharya, P.~P.~Nath and H.~Sahu, \emph{Krylov Complexity for
Nonlocal Spin Chains}, Phys.\ Rev.\ D \textbf{109} (2024) 066010, arXiv:2312.11677.

\bibitem{Wilson1974} K. G. Wilson, \emph{Confinement of Quarks}, Phys. Rev. D \textbf{10} (1974)
2445.

\bibitem{Polyakov:1978vu} A.~M.~Polyakov, \emph{Thermal Properties of Gauge Fields and Quark
Liberation}, Phys.\ Lett.\ B \textbf{72} (1978) 477.

\bibitem{Susskind:1979up} L.~Susskind, \emph{Lattice Models of Quark Confinement at High
Temperature}, Phys.\ Rev.\ D \textbf{20} (1979) 2610.

\bibitem{tHooft:1977hy} G.~'t~Hooft, \emph{On the Phase Transition Towards Permanent Quark
Confinement}, Nucl.\ Phys.\ B \textbf{138} (1978) 1.

\bibitem{Linde:1980ts} A.~D.~Linde, \emph{Infrared Problem in Thermodynamics of the Yang-Mills
Gas}, Phys.\ Lett.\ B \textbf{96} (1980) 289.

\bibitem{Bali:1993tz} G.~S.~Bali, J.~Fingberg, U.~M.~Heller, F.~Karsch and K.~Schilling, \emph{The
Spatial String Tension in the Deconfined Phase of the $(3+1)$-Dimensional $SU(2)$ Gauge Theory},
Phys.\ Rev.\ Lett.\ \textbf{71} (1993) 3059, arXiv:hep-lat/9306024.

\bibitem{Laine:2016hma} M.~Laine and A.~Vuorinen, \emph{Basics of Thermal Field Theory}, Lect.\
Notes Phys.\ \textbf{925}, Springer (2016), arXiv:1701.01554.

\bibitem{Maldacena:1998im} J.~M.~Maldacena, \emph{Wilson Loops in Large $N$ Field Theories}, Phys.\
Rev.\ Lett.\ \textbf{80} (1998) 4859, arXiv:hep-th/9803002.

\bibitem{Rey:1998ik} S.-J.~Rey and J.-T.~Yee, \emph{Macroscopic Strings as Heavy Quarks in Large $N$
Gauge Theory and Anti-de Sitter Supergravity}, Eur.\ Phys.\ J.\ C \textbf{22} (2001) 379,
arXiv:hep-th/9803001.

\bibitem{Brandhuber:1998bs} A.~Brandhuber, N.~Itzhaki, J.~Sonnenschein and S.~Yankielowicz,
\emph{Wilson Loops in the Large $N$ Limit at Finite Temperature}, Phys.\ Lett.\ B \textbf{434}
(1998) 36, arXiv:hep-th/9803137.

\bibitem{Matinyan:1981dj} S.~G.~Matinyan, G.~K.~Savvidy and N.~G.~Ter-Arutunian-Savvidy,
\emph{Classical Yang-Mills Mechanics. Nonlinear Color Oscillations}, Sov.\ Phys.\ JETP \textbf{53}
(1981) 421 [Zh.\ Eksp.\ Teor.\ Fiz.\ \textbf{80} (1981) 830].

\bibitem{Savvidy:1984} G.~K.~Savvidy, \emph{Classical and Quantum Mechanics of Nonabelian Gauge
Fields}, Nucl.\ Phys.\ B \textbf{246} (1984) 302.

\bibitem{Muller:1992iw} B.~M\"uller and A.~Trayanov, \emph{Deterministic Chaos in Non-Abelian
Lattice Gauge Theory}, Phys.\ Rev.\ Lett.\ \textbf{68} (1992) 3387.

\bibitem{Biro:1993qc} T.~S.~Bir\'o, C.~Gong, B.~M\"uller and A.~Trayanov, \emph{Hamiltonian Dynamics
of Yang-Mills Fields on a Lattice}, Int.\ J.\ Mod.\ Phys.\ C \textbf{5} (1994) 113,
arXiv:nucl-th/9306002.

\bibitem{Kunihiro:2010tg} T.~Kunihiro, B.~M\"uller, A.~Ohnishi, A.~Sch\"afer, T.~T.~Takahashi and
A.~Yamamoto, \emph{Chaotic Behavior in Classical Yang-Mills Dynamics}, Phys.\ Rev.\ D \textbf{82}
(2010) 114015, arXiv:1008.1156.

\bibitem{Gur-Ari:2015rcq} G.~Gur-Ari, M.~Hanada and S.~H.~Shenker, \emph{Chaos in Classical D0-Brane
Mechanics}, JHEP \textbf{02} (2016) 091, arXiv:1512.00019.

\bibitem{Ebner:2023ixq} L.~Ebner, B.~M\"uller, A.~Sch\"afer, C.~Seidl and X.~Yao, \emph{Eigenstate
Thermalization in $2+1$ Dimensional $SU(2)$ Lattice Gauge Theory}, Phys.\ Rev.\ D \textbf{109}
(2024) 014504, arXiv:2308.16202.

\bibitem{Muller:2024} B.~M\"uller, L.~Ebner, A.~Sch\"afer, C.~Seidl and X.~Yao, \emph{The Nonabelian
Plasma is Chaotic}, Eur.\ Phys.\ J.\ ST \textbf{234} (2025) 21, arXiv:2409.01311.

\bibitem{Vaia:2026} M.~Vaia, E.~Ballini, A.~Bottarelli, M.~M.~Wauters and P.~Hauke,
\emph{Thermalization and Quantum Chaos in a Pure Gauge Discrete Non-Abelian Lattice Gauge Theory},
arXiv:2611.26695.

\bibitem{Skuratovsky:2026} B.~Skuratovsky, \emph{Chaos in Yang-Mills}, arXiv:2608.25187.

\bibitem{Guo:2022} S.~Guo, \emph{Operator Growth in $SU(2)$ Yang-Mills Theory}, arXiv:2208.13362.

\bibitem{Murugan:2026} J.~Murugan and H.~J.~R.~van~Zyl, \emph{Superadditivity of Krylov Complexity
for Tensor Products}, arXiv:2601.08723.

\bibitem{Chihara} T. S. Chihara, \emph{An Introduction to Orthogonal Polynomials}, Gordon and Breach
(1978).

\bibitem{Gautschi:2004} W.~Gautschi, \emph{Orthogonal Polynomials: Computation and Approximation},
Oxford University Press (2004).

\bibitem{KLS} R. Koekoek, P. A. Lesky and R. F. Swarttouw, \emph{Hypergeometric Orthogonal
Polynomials and Their q-Analogues}, Springer (2010).

\bibitem{Kapusta} J. I. Kapusta and C. Gale, \emph{Finite-Temperature Field Theory: Principles and
Applications}, Cambridge University Press (2006).

\bibitem{Jaffe:1989xy} R.~L.~Jaffe and A.~Manohar, \emph{Nuclear Gluonometry}, Phys.\ Lett.\ B
\textbf{223} (1989) 218.

\bibitem{Hoodbhoy:1998vm} P.~Hoodbhoy and X.~Ji, \emph{Helicity-Flip Off-Forward Parton
Distributions of the Nucleon}, Phys.\ Rev.\ D \textbf{58} (1998) 054006, arXiv:hep-ph/9801369.

\bibitem{Caron-Huot:2009ypo} S.~Caron-Huot, \emph{Asymptotics of Thermal Spectral Functions}, Phys.\
Rev.\ D \textbf{79} (2009) 125009, arXiv:0903.3958.

\bibitem{Laine:2011xm} M.~Laine, A.~Vuorinen and Y.~Zhu, \emph{Next-to-Leading Order Thermal
Spectral Functions in the Perturbative Domain}, JHEP \textbf{09} (2011) 084, arXiv:1108.1259.

\bibitem{Zhu:2012be} Y.~Zhu and A.~Vuorinen, \emph{The Shear Channel Spectral Function in Hot
Yang-Mills Theory}, JHEP \textbf{03} (2013) 002, arXiv:1212.3818.

\bibitem{Lucini:2003zr} B.~Lucini, M.~Teper and U.~Wenger, \emph{The High Temperature Phase
Transition in $SU(N)$ Gauge Theories}, JHEP \textbf{01} (2004) 061, arXiv:hep-lat/0307017.

\bibitem{Athenodorou:2020ani} A.~Athenodorou and M.~Teper, \emph{The Glueball Spectrum of $SU(3)$
Gauge Theory in 3+1 Dimensions}, JHEP \textbf{11} (2020) 172, arXiv:2007.06422.

\bibitem{Athenodorou:2021qvs} A.~Athenodorou and M.~Teper, \emph{$SU(N)$ Gauge Theories in 3+1
Dimensions: Glueball Spectrum, String Tensions and Topology}, JHEP \textbf{12} (2021) 082,
arXiv:2106.00364.

\bibitem{Meyer:2007ic} H.~B.~Meyer, \emph{A Calculation of the Shear Viscosity in $SU(3)$
Gluodynamics}, Phys.\ Rev.\ D \textbf{76} (2007) 101701, arXiv:0704.1801.

\bibitem{Berenstein:1998ij} D.~Berenstein, R.~Corrado, W.~Fischler and J.~M.~Maldacena, \emph{The
Operator Product Expansion for Wilson Loops and Surfaces in the Large $N$ Limit}, Phys.\ Rev.\ D
\textbf{59} (1999) 105023, arXiv:hep-th/9809188.

\bibitem{Sundborg:1999ue} B.~Sundborg, \emph{The Hagedorn Transition, Deconfinement and
$\mathcal{N}=4$ SYM Theory}, Nucl.\ Phys.\ B \textbf{573} (2000) 349, arXiv:hep-th/9908001.

\bibitem{Aharony:2003sx} O.~Aharony, J.~Marsano, S.~Minwalla, K.~Papadodimas and M.~Van~Raamsdonk,
\emph{The Hagedorn/Deconfinement Phase Transition in Weakly Coupled Large $N$ Gauge Theories}, Adv.\
Theor.\ Math.\ Phys.\ \textbf{8} (2004) 603, arXiv:hep-th/0310285.

\bibitem{Abbott:1980hw} L.~F.~Abbott, \emph{The Background Field Method Beyond One Loop}, Nucl.\
Phys.\ B \textbf{185} (1981) 189.

\bibitem{Schwinger:1951nm} J.~S.~Schwinger, \emph{On Gauge Invariance and Vacuum Polarization},
Phys.\ Rev.\ \textbf{82} (1951) 664.

\bibitem{Vassilevich:2003xt} D.~V.~Vassilevich, \emph{Heat Kernel Expansion: User's Manual}, Phys.\
Rept.\ \textbf{388} (2003) 279, arXiv:hep-th/0306138.

\end{thebibliography}
\end{document}